\documentclass[%
 nofootinbib
]{revtex4-2}
\PassOptionsToPackage{hypertexnames=false}{hyperref}
\usepackage{iceberg}

\usepackage[caption=false]{subfig}

\def\bra{\langle}
\def\ket{\rangle}
\def\lr{\leftrightarrow}
\def\backslash{\symbol{92}}
\def\ve{\varepsilon}
\def\weight{\mathfrak{w}}

\DeclareMathAlphabet{\dutchcal}{U}{dutchcal}{m}{n}
\docsvlist{A,B,C,D,E,F,G,H,I,J,K,L,M,N,O,P,Q,R,S,T,U,V,W,X,Y,Z}

\docsvlist{a,b,c,d,e,f,g,h,j,k,l,m,n,o,p,q,r,s,t,u,v,w,x,y,z}

\DeclareMathOperator{\sh}{sh}

\DeclareMathOperator{\desc}{desc}

\DeclareMathOperator{\hull}{hull}
\DeclareMathOperator{\UF}{UF}
\DeclareMathOperator{\MW}{MW}
\DeclareMathOperator{\maj}{maj}
\DeclareMathOperator{\gap}{gap}

\usepackage{accents}

\usepackage{dsfont}
\newcommand{\dnum}[1][1]{\mathds{#1}}

\newtheorem*{qubitcleanremark}{Remark}
\newtheorem{auxiliarylemma}{Lemma}[definition]

\usepackage{tikz-cd} % draw commutative diagram
\usetikzlibrary{matrix,arrows,decorations.pathmorphing}
\usetikzlibrary{fit, shapes.geometric,calc}
\makeatletter

\renewenvironment{algorithm}[1][]{%
  \par\addvspace{\intextsep}%
  \refstepcounter{algorithm}%
  \hrule height.8pt depth0pt \kern2pt%
  \def\caption##1{{\raggedright\textbf{\ALG@name~\thealgorithm}\ ##1\par}%
    \addcontentsline{loa}{algorithm}{\protect\numberline{\thealgorithm}##1}%
    \kern2pt\hrule\kern2pt\nobreak}%
}{%
  \kern2pt\hrule\par\addvspace{\intextsep}%
}
\makeatother

\algdef{SE}[REPEATN]{RepeatN}{EndRepeatN}[1]
{\textbf{repeat} #1 \textbf{times}}
{\textbf{end repeat}}
  
\begin{document}

\title{Optimal Codes in $D\ge 3$ Dimensions}
\author{Andrew C. Yuan}
\email{andrew@iceberg-quantum.com}
% \author{Nouédyn Baspin}
% \author{Penguins}
\affiliation{%
 Iceberg Quantum, Sydney
}%

\begin{abstract}
We extend the Layer Code family to arbitrary dimensions $D$, completing the Layer Code program.
Specifically, from an $[[n,k,d]]$ CSS quantum low-density parity check (QLDPC) code $C$ with energy barrier $\Delta$ and $n=L^{D-2}$, we obtain a $D$ dimensional Layer Code with parameters $[[\Theta(L^D), k, \Omega(L)d]]$ and energy barrier $\Omega(\Delta)$.
Using good QLDPC codes as input, our construction saturates the $D$ dimensional BPT bounds exactly.
Moreover, with suitable inputs, the Layer codes are \textit{partially self-correcting} with a \textit{linear} time decoder and \textit{optimal} adversarial radius $\Omega(L^{D-1})$.
However, the Layer Codes are not self-correcting; in fact, our proof applies uniformly to dense 3D Layer Codes and to Lin--Wills--Hsieh subdivision codes.
It is naturally modular and Cartesian, with finite-size numerics indicating a small ($<10$) overhead, and thus well suited to architectures composed of modular network patches, despite our physical limitation to three dimensions.
% We extend the Layer Code family to arbitrary dimensions $D$, completing the Layer Code program.
% Specifically, from an $[[n,k,d]]$ CSS quantum low-density parity check (QLDPC) code $C$ with energy barrier $\Delta$ and $n=L^{D-2}$, we obtain a $D$ dimensional Layer Code with parameters $[[\Theta(L^D), k, \Omega(L)d]]$ and energy barrier $\Omega(\Delta)$.
% Using good QLDPC codes as input, our construction saturates the $D$ dimensional BPT bounds exactly.
% Moreover, with suitable inputs, the Layer codes are \textit{partially self-correcting} with a \textit{linear} time decoder and \textit{optimal} adversarial radius $\Omega(L^{D-1})$.
% However, the Layer Codes are not self-correcting, even for random dense input codes.
% It is naturally modular and Cartesian, with finite-size numerics indicating a small ($<10$) overhead, and thus well suited to architectures composed of modular network patches, despite our physical limitation to three dimensions.

\end{abstract}

\maketitle

\tableofcontents
\clearpage
\section{Introduction}
\label{sec:intro}

Geometric locality limits both the amount of quantum information that can be stored in a fixed volume and its protection against errors.
For a stabilizer code with $N$ physical qubits, $k$ logical qubits, and distance $d$, bounded-range interactions and bounded qubit density in $D$ dimensions imply the Bravyi--Poulin--Terhal tradeoff $kd^{2/(D-1)}=O(N)$~\cite{bravyi2010tradeoffs}.
The distance and logical energy barrier also obey $d=O(N^{(D-1)/D})$ and $\Delta=O(N^{(D-2)/D})$~\cite{bravyi2009nogo}.
Here $\Delta$ is the minimum, over single-qubit Pauli paths implementing a nontrivial logical operator, of the largest number of violated checks along the path.
A family simultaneously attaining
\begin{equation}
    k=\Theta\!\left(N^{(D-2)/D}\right),\qquad
    d=\Theta\!\left(N^{(D-1)/D}\right),\qquad
    \Delta=\Theta\!\left(N^{(D-2)/D}\right)
    \label{eq:intro-optimal}
\end{equation}
therefore optimizes these three scalings.
Building such a family raises two further questions: can errors approaching its distance be decoded efficiently, and does its growing energy barrier produce a long-lived thermal memory?

Quantum low-density parity-check (QLDPC) codes provide a starting point for this program.
Asymptotically good families have both logical dimension and distance linear in their block length~\cite{panteleev2022asymptotically,leverrier2022quantum,dinur2023good}.
Embedding these sparse, generally nonlocal codes into a lattice exchanges some of their rate for geometric locality.
Portnoy's construction uses subdivided manifolds and a geometric embedding theorem~\cite{portnoy2023local}.
The subdivision approach of Refs.~\cite{lin2023geometrically,li2026almost} instead works with two-dimensional complexes associated with CSS codes and extends the input scope to arbitrary QLDPC CSS codes.
Its published theorem gives \textit{almost} optimal parameters, which retains polylogarithmic losses\footnote{A subsequent remark describes a possible improvement removing the polylogarithmic loss, though a complete proof was not provided.}.
Layer Codes take a complementary approach: they assemble surface-code patches along prescribed junctions, giving an explicit geometry with optimal parameters in three dimensions~\cite{williamson2023layer}.
Color routing extends this construction to four and five dimensions~\cite{yuan20264d}.
Table~\ref{tab:intro-embeddings} summarizes these embedding results.

\begin{table}[b]
    \caption{Geometrically local CSS embeddings from QLDPC inputs.
    Parameter saturation refers to the powers of $N$ in Eq.~\eqref{eq:intro-optimal}, with suitable good inputs and the energy-barrier hypotheses of the cited work.
    ``Exact'' means up to constants, without polylogarithmic losses.}
    \label{tab:intro-embeddings}
    \centering
    \small
    \renewcommand{\arraystretch}{1.18}
    \begin{tabular}{@{}p{.29\linewidth}p{.10\linewidth}p{.25\linewidth}p{.29\linewidth}@{}}
        \toprule
        \raggedright Construction & \raggedright Dimension & \raggedright Parameter saturation & \raggedright Input scope \tabularnewline
        \midrule
        \raggedright Subdivided manifolds~\cite{portnoy2023local}
        & \raggedright $D\geq3$ & \raggedright Up to polylogarithms & \raggedright QLDPC CSS with a sparse integer lift \tabularnewline
        \raggedright Subdivision~\cite{lin2023geometrically,li2026almost}
        & \raggedright $D\geq3$ & \raggedright Up to polylogarithms$^{a}$ & \raggedright Any QLDPC CSS \tabularnewline
        \addlinespace[0.6em]
        \raggedright Original Layer Codes~\cite{williamson2023layer}
        & \raggedright $3$ & \raggedright Exact & \raggedright Any QLDPC CSS \tabularnewline
        \raggedright Color-routed Layer Codes~\cite{yuan20264d}
        & \raggedright $4,5$ & \raggedright Exact & \raggedright Any QLDPC CSS \tabularnewline
        \raggedright \textbf{This work}
        & \raggedright $\boldsymbol{D\geq3}$ & \raggedright \textbf{Exact} & \raggedright \textbf{Any QLDPC CSS} \tabularnewline
        \bottomrule
    \end{tabular}
    \par\smallskip
    \parbox{.97\linewidth}{\footnotesize
    $^{a}$Theorems 1 and 4 of Ref.~\cite{li2026almost} retain polylogarithmic factors; its post-acceptance Remark 5 claim that a newer geometric embedding result may suggest exact optimality, though a full proof was not provided.
    }
\end{table}

In this work, we extend Layer Codes to every fixed dimension $D\geq3$ and develop their decoding and thermal analysis within the same construction.
The geometric ingredient is a Cartesian completion of each check's support, together with a placement that controls congestion.
The algorithmic ingredient is a layer-local reduction to the input code, with a cleaning procedure that contracts physical errors by a factor proportional to the lattice side length.
Together they give a linear-time decoder with optimal adversarial-radius scaling and partial self-correction for suitable inputs.
We also obtain a size-independent thermal spectral gap and a linear-in-$N$ mixing-time upper bound at fixed temperature, separating the large zero-temperature barrier from the asymptotic thermal dynamics.

\subsection{Optimal}
\label{sec:intro-construction}

Let $C$ be a CSS QLDPC input code on $n=L^{D-2}$ qubits, with maximum check weight $\fw$ and total qubit degree $\fd$.
For fixed $D,\fw,\fd$, our output code $\Theta=\Theta(C)$ occupies a $D$-dimensional box of side length $O(L)$ and satisfies
\begin{align}
    N:=n(\Theta)&=\Theta(L^D),
    & k(\Theta)&=k(C),
    \label{eq:intro-size-logicals}\\
    d(\Theta)&=\Omega(L) d(C),
    & \Delta(\Theta)&\geq\frac{\Delta(C)}{\fw\fd} -1.
    \label{eq:intro-distance-barrier}
\end{align}
These are the guarantees of Theorem~\ref{thm:layer-codes} and Corollary~\ref{cor:layer-codes-props}.
The output check weight is at most $3(D-1)$ and its total qubit degree is at most $2D$.
Thus the output interactions remain bounded independently of system size.
Good inputs with a linear energy barrier give Eq.~\eqref{eq:intro-optimal}, with no polylogarithmic loss.

Beyond asymptotic optimality, the explicit geometry of Layer Codes makes their finite-size qubit overhead accessible.
The geometric embeddings used by the (almost) optimal subdivision constructions rely on probabilistic arguments~\cite{portnoy2023local,lin2023geometrically,li2026almost}.
For Layer Codes, specifying the input-qubit placement and layer colors determines the patches and their connections explicitly, allowing us to count the physical qubits and optimize finite instances.
The relevant comparison with the asymptotic size $N=\Theta(n^{D/(D-2)})$ is the normalized overhead $N/n^{D/(D-2)}$.
Table~\ref{tab:intro-finite-size} reports this quantity for inputs with $32\leq n\leq1024$; all displayed optimized 4--6D constructions have coefficients below $10$.
Appendix~\ref{sec:finite-size} distinguishes the guaranteed geometric improvements from the finite-instance optimization used in this table.

For suitable good inputs, higher dimension improves both the number of logical qubits and their distance at fixed physical-qubit count, through the exponents in Eq.~\eqref{eq:intro-optimal}.
The modest finite-size coefficients therefore make these constructions promising for modular architectures, where inter-module connections can realize the additional code adjacency directions despite the hardware occupying three-dimensional space.
We describe the construction in Section~\ref{sec:overview}, followed by its formal definition and guarantees in Section~\ref{sec:construct}.

\begin{table}[t]
    \caption{Finite-size normalized embedding overhead $N/n^{D/(D-2)}$.
    Here $n,k$ are the input block length and number of logical qubits, and $N$ is the output physical-qubit count.
    The inputs are quantum Tanner codes with check weight and qubit degree $(\fw,\fd)=(4,4)$ over $G=\mathbb Z_2^m$.
    The 3D column gives the original Layer Code count; the 4--6D columns give optimized sparse constructions.}
    \label{tab:intro-finite-size}
    \centering
    \small
    \setlength{\tabcolsep}{8pt}
    \renewcommand{\arraystretch}{1.15}
    \begin{tabular}{rrrrrr}
        \toprule
        $n$ & $k$ & 3D & 4D optimized & 5D optimized & 6D optimized \\
        \midrule
        32 & 8 & 1.42 & 6.09 & 6.41 & 7.75 \\
        64 & 16 & 1.46 & 3.05 & 4.05 & 8.00 \\
        128 & 32 & 1.48 & 3.75 & 5.15 & 5.72 \\
        256 & 64 & 1.49 & 2.54 & 4.84 & 4.05 \\
        512 & 128 & 1.50 & 4.55 & 3.05 & 8.49 \\
        1024 & 256 & 1.50 & 2.28 & 4.37 & 6.09 \\
        \bottomrule
    \end{tabular}
\end{table}

\subsection{Decoding}
\subsubsection{Partial SC}
\label{sec:intro-decoding}

A large energy barrier can provide thermal protection without an efficient way to recover the stored information.
Gu et al.~\cite{gu2026layer} proved that any QLDPC family with energy barrier $\Delta=\Omega(\max\{k,\log N\})$ is a partially self-correcting \emph{system}: its guaranteed memory time increases over a temperature-dependent range of sizes.
Turning this into a partially self-correcting \emph{memory} requires an efficient decoder that retains the thermal guarantee.
This distinction makes decoding a central question for geometrically local codes with optimal parameters.

Subdivision codes admit an almost linear-time decoder, with running time $O(N\alpha_{\rm Ack}(N))$ and adversarial radius $\Omega(L^{D-1})$ for suitable good inputs~\cite{eggerickx2025almost}.
For three-dimensional Layer Codes, Gu et al. and Williamson developed polynomial-time concatenated decoders that combine layerwise minimum-weight perfect matching with a seed decoder, obtaining both distance-scale correction and partial self-correction~\cite{gu2026layer,williamson2025partial}.
Williamson's empirical matching-time estimate suggests sequential work $O(N^{1+2\epsilon/3})$, with $0\leq\epsilon\leq0.32$: there are $O(L)$ layers, each taking $O(L^{2(1+\epsilon)})$ time, and $N=\Theta(L^3)$.
This suggests scaling between linear and approximately $N^{1.21}$; it is an implementation-dependent estimate, rather than a proved worst-case bound.

Here we obtain a provably linear-time decoder in every fixed dimension $D\geq 3$, correcting $\Omega(L^{D-1})$ adversarial errors for suitable quantum Tanner inputs.
For suitable inputs satisfying the energy-barrier criterion of Gu et al.~\cite{gu2026layer}, all three constructions are partially self-correcting with their corresponding decoders, with the common memory-time guarantee
\begin{equation}
    t_{\rm mem}\geq e^{\Omega(\beta L^{D-2})},
    \qquad L\leq\exp(c\beta),
    \label{eq:intro-partial-sc}
\end{equation}
for sufficiently low temperature and a sufficiently small constant $c>0$.
Thus all three have exponentially growing lifetimes up to a temperature-dependent size cutoff; our decoder achieves linear-time recovery with optimal adversarial-radius scaling throughout that range.
Table~\ref{tab:intro-decoding} summarizes the comparison.

\begin{table}[t]
    \caption{Decoding and partial self-correction for geometrically local codes.
    $N$ denotes output block length, and $L$ the linear system size.
    Decoder guarantees assume suitable efficiently decodable good inputs and exact syndromes.
    All three provide partial self-correction with their corresponding decoders and the memory-time guarantee in Eq.~\eqref{eq:intro-partial-sc}, in the permitted size range.}
    \label{tab:intro-decoding}
    \centering
    \small
    \renewcommand{\arraystretch}{1.2}
    \begin{tabular}{@{}p{.30\linewidth}p{.12\linewidth}p{.29\linewidth}p{.22\linewidth}@{}}
        \toprule
        \raggedright Result & \raggedright Dimension & \raggedright Decoding time & \raggedright Adversarial radius \tabularnewline
        \midrule
        \raggedright Subdivision decoder~\cite{eggerickx2025almost}
        & \raggedright $D\geq3$ & \raggedright $O(N\alpha_{\rm Ack}(N))$ & \raggedright $\Omega(L^{D-1})$ \tabularnewline
        \raggedright Layer Code decoders~\cite{gu2026layer,williamson2025partial}
        & \raggedright $3$ & \raggedright Polynomial-time matching & \raggedright $\Omega(L^{2})$ \tabularnewline
        \raggedright \textbf{This work: decoding}
        & \raggedright $\boldsymbol{D\geq3}$ & \raggedright $\boldsymbol{O(N)}$ & \raggedright $\boldsymbol{\Omega(L^{D-1})}$ \tabularnewline
        \bottomrule
    \end{tabular}
\end{table}

\subsubsection{Not Self-Correcting}
\label{sec:intro-thermal}

The recent construction of Balasubramanian, Davydova, and Lin (BDL) establishes a passive self-correcting quantum memory in three dimensions~\cite{balasubramanian2026passive}.
This breakthrough leaves a substantial quantitative challenge: the proved family stores one logical qubit, and its lifetime bound $\log t_{\rm mem}=\Omega(N^\gamma)$ has a small exponent, estimated by the authors at roughly $10^{-2}$ for their random-embedding construction.
Can self-correction coexist with substantially better storage and distance parameters?
Layer Codes and subdivision codes are natural candidates because they attain optimal code parameters and energy barriers.

For subdivision codes, Lin, Wills, and Hsieh conjectured that self-correction is absent, motivated by the string excitations of their two-dimensional toric-code components~\cite{lin2023geometrically}.
For 3D Layer Codes from QLDPC inputs, Baspin proved that the entropy of error paths overcomes the growing energy barrier, yielding a polynomial thermalization bound~\cite{baspin2025free}.
Dense inputs leave a possible route around this obstruction.
Gu et al.~\cite{gu2026layer} explicitly noted that the free-energy argument does not cover their random CSS inputs, leaving asymptotic self-correction open.
The branching of string operators at densely spaced nontrivial junctions raises the possibility that their energetic cost could outweigh the entropy that destabilizes sparse-input Layer Codes.
Higher-dimensional Layer Codes pose a related question: extra dimensions can enable self-correction, as illustrated by the 4D toric code~\cite{alicki2010thermal}.

Our proof formalizes the intuition that, at fixed positive temperature, the entropy of error strings dominates the energetic cost of their excitations (see Appendix~\ref{sec:string-gap} for the string gap).
The same argument applies to Layer Codes from QLDPC inputs in every fixed $D\geq3$, dense 3D Layer Codes from random CSS inputs, and Lin--Wills--Hsieh subdivision codes in every fixed $D\geq3$.
For each family, the decomposition into fast and slow qubits gives a single-qubit heat-bath gap of $\Omega_\beta(1)$ and the decoder-independent bound
\begin{equation}
    t_{\rm mem}\leq t_{\rm mix}=O_\beta(N)
    \qquad\text{at fixed temperature and recovery accuracy}.
    \label{eq:intro-thermal-gap}
\end{equation}
Theorem~\ref{thm:layer-code-gap} and the two remarks that follow give the argument for each construction.
The per-qubit update rate is bounded, and the Davies rate comparison in Appendix~\ref{sec:davies} transfers the bound to the baths considered there.
Table~\ref{tab:intro-non-sc} summarizes the resulting obstruction to exponentially long memory alongside earlier work.

% Draft notes: Theorem thm:layer-code-gap is summarized as stated. Complete
% the conditional-covariance estimates and Davies comparison before claiming
% an unconditional Davies bound. A polynomial upper bound excludes stretched-
% exponential lifetimes, but not every lifetime diverging with N.
% Gu et al. leave
% the dense-input case open; the branching motivation above is not attributed
% to them as a formally stated conjecture.

\begin{table}[t]
    \caption{Obstructions to self-correction at fixed inverse temperature $\beta$.
    $N$ is the number of physical qubits.
    Polynomial mixing bounds exclude memory times exponential in a positive power of system size.
    The status column distinguishes proved bounds, conjectures, and questions left open in the cited work; the present bounds concern single-qubit heat-bath dynamics.}
    \label{tab:intro-non-sc}
    \centering
    \small
    \renewcommand{\arraystretch}{1.2}
    \begin{tabular}{@{}p{.19\linewidth}p{.23\linewidth}p{.14\linewidth}p{.37\linewidth}@{}}
        \toprule
        \raggedright Work & \raggedright Code family & \raggedright Status & \raggedright Conclusion or question \tabularnewline
        \midrule
        \raggedright Lin--Wills--Hsieh~\cite{lin2023geometrically}
        & \raggedright Subdivision codes, $D\geq3$
        & \raggedright Conjecture
        & \raggedright Not self-correcting; motivated by the thermal behavior of their 2D toric-code components \tabularnewline
        \addlinespace[0.6em]
        \raggedright Baspin~\cite{baspin2025free}
        & \raggedright 3D Layer Codes from QLDPC inputs
        & \raggedright \textbf{Proved bound}
        & \raggedright Bounded free energy barrier; Davies mixing time $O_\beta(N^2)$ \tabularnewline
        \raggedright Gu et al.~\cite{gu2026layer}
        & \raggedright 3D dense Layer Codes from random CSS inputs
        & \raggedright Open question
        & \raggedright Is there asymptotic self-correction? \cite{baspin2025free} does not cover dense inputs \tabularnewline
        \raggedright \textbf{This work}
        & \raggedright Layer Codes from QLDPC inputs ($D\geq3$), dense 3D Layer Codes, and LWH subdivision codes ($D\geq3$)
        & \raggedright \textbf{Gap bound}
        & \raggedright Heat-bath gap $\Omega_\beta(1)$ and mixing time $O_\beta(N)$ for all three families \tabularnewline
        \bottomrule
    \end{tabular}
\end{table}

\subsection{Open questions}

\emph{Can dense inputs be embedded in higher dimensions?}
Gu et al.~\cite{gu2026layer} studied 3D Layer Codes constructed from random dense CSS inputs.
The outputs achieve almost optimal code parameters (poly-log losses), and may prove to be valuable beyond asymptotics since it's well known that random dense CSS inputs generally have better code parameters at finite sizes than QLDPC codes.
It's thus natural to ask: can a Layer Code accommodate such an input in the target volume $N=\Theta(n^{D/(D-2)})$ for $D\geq 4$?
Although we do not provide a rigorous argument, we believe that this is unlikely due to the following intuition.

Consider an abstract \textit{interaction} graph induced by a CSS code, with vertices corresponding to $X,Z$ checks, and edges $xz$ if the $x,z$-checks have overlapping support.
Fix an input $X$-check $x$. 
Each qubit $q$ in its support contributes one interaction with each $Z$-check acting on $q$, so a pair of checks contributes once per shared qubit. 
Thus $x$ contributes $\sim \fw\fd$ interactions, where $\fw,\fd$ are the check weights and qubit degrees, respectively. Hence, the total count of these interactions is $\Theta(|\cX|\fw\fd)$. 
For dense inputs with $|\cX|,\fw,\fd=\Theta(n)$, this gives $\Theta(n^3)$ interactions. In a Layer Code of the target size, the same count is $O(N)=O(n^{D/(D-2)})$ because the physical code is QLDPC.
When transforming the input to the output code, further checks may be added to \textit{reduce} the degree of the interaction graph, but a direct routing must still accommodate the shared-qubit incidences.
This implies that we require $N \gtrsim n^3$.
Hence, the cubic volume in 3D accommodates this count, whereas the target volume in every fixed $D\geq4$ is subcubic. 

\emph{Can optimal codes also be self-correcting?}
In a box of side length $L$, geometry permits a code of distance $\Theta(L^{D-1})$ to store at most $O(L^{D-2})$ logical qubits. A self-correcting memory attaining both scalings could therefore passively protect the largest register compatible with that distance. The Layer Codes studied here attain both scalings, yet their memory time at fixed temperature is at most $O_\beta(N)$ even with optimal recovery. The subdivision codes considered above obey the same thermal bound. How long can a local memory with optimal parameters preserve its entire register without active correction?

In our companion paper~\cite{yuan2026almostSC}, we solve this problem up to polylogarithmic losses by nesting Layer Codes across length scales. For every fixed $D\geq3$ and sufficiently low fixed temperature, the resulting memory achieves $k=\widetilde{\Omega}(L^{D-2})$, $d=\widetilde{\Omega}(L^{D-1})$, and $\log t_{\rm mem}=\widetilde{\Omega}(L^{D-2})$. It remains open whether all three scalings can be attained simultaneously without the polylogarithmic losses.

\subsection{Organization}
Section~\ref{sec:overview} explains the geometry of the construction.
Section~\ref{sec:prelim} fixes the chain-complex and energy-barrier conventions.
Section~\ref{sec:construct} gives the Cartesian construction and its locality guarantees.
Section~\ref{sec:level-map} develops the level map, cleaning, decoding, and partial self-correction, while Section~\ref{sec:decoder} proves the thermal gap bound.
The appendices give the placement existence proof, deformation-retract and cleaning algorithms, and the Markov-chain and Davies-dynamics arguments used in the thermal analysis.

\section{Overview}
\label{sec:overview}

\begin{figure}[H]
    \centering
    \includegraphics[width=\linewidth]{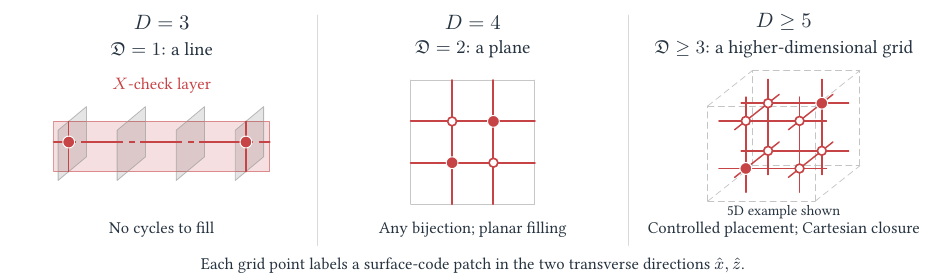}
    \caption{Three geometric regimes of Layer Codes.
    Every qubit-grid location labels a surface-code patch extending in two additional directions.
    Solid red dots mark the support of the illustrated check; hollow dots are additional corners used to connect its routes.
    Left: in $D=3$, a red check sheet joins grey qubit patches arranged along a line.
    Middle: in $D=4$, rows and columns connect the support, and planar sheets fill the loops.
    Right: for $D\geq5$, additional corners, lines, and planes provide connected routes and fillings; the panel shows a $D=5$ example.
    The middle and right panels omit the two patch directions.}
    \label{fig:dimension-regimes}
\end{figure}

Layer Codes replace each input qubit by a surface-code patch and join these patches with additional sheets that represent the input checks.
Two directions are used by the patches themselves, leaving $\fD=D-2$ directions in which to arrange them.
Figure~\ref{fig:dimension-regimes} shows how the task of connecting the patches changes with dimension.
The solid red dots represent qubits belonging to one check; the red lines show the routes used to connect them.

In $D=3$ (left), the patches are arranged along a line.
A check layer is a sheet running along this line and meeting the patches in its support, as illustrated by the red sheet passing through the grey patches.
The route is already connected and has no loops to fill~\cite{williamson2023layer,yuan2026unified}.

In $D=4$ (middle), the patch positions form a two-dimensional grid.
Rows and columns through the support qubits meet at additional corners, shown as hollow red dots.
These corners connect the routes, but also create loops.
Adding a sheet in the qubit plane fills the loops and prevents them from introducing unwanted logical degrees of freedom~\cite{yuan20264d}.
The figure shows the qubit grid alone, with the two directions of each surface-code patch suppressed.

For $D\geq5$ (right), the qubit grid has at least three directions, and coordinate lines through different support qubits need not meet.
Our solution is to complete the network of corners and connecting lines: for two opposite corners of the illustrated box, we include the other six corners and the lines through them.
Coordinate planes then fill the loops in this network.
Only selected lines and sheets are needed, so the construction remains economical even though the qubit grid has higher dimension.

Many checks must share the same grid.
We choose the patch positions to limit how many checks use any one route, then place overlapping check layers at different transverse levels.
When an $X$-check and a $Z$-check share qubits, their networks contain common routes along which defect lines join the patches and enforce commutation.
Together, these ingredients extend the familiar picture of coupled surface-code sheets to every fixed dimension.
They also make finite-size qubit counts concrete: one can list the patches, routes, and filling sheets, and optimize their arrangement as in Table~\ref{tab:intro-finite-size}.
Section~\ref{sec:construct} gives the formal definitions and proofs.

\section{Preliminaries}
\label{sec:prelim}

This section collects the bare minimum preliminaries necessary for the main result, all of which are simply a subset of preliminaries in \cite{yuan2026unified,yuan20264d,yuan2026one}.

\subsection{Notation}
\begin{definition}
    We write $[n]=\{1,...,n\}$ and $[n)=\{1,...,n-1\}$.
    We also write $[a,b]$ to only denote the integer values within the interval and similarly for $[a,b),(a,b],(a,b)$.
    We add a subscript $\R$ if we wish to denote the continuous subsets in $\R$.
    % Write, e.g., $\bm{[0,n]}$, to denote the continuous interval in $\dR$.
\end{definition}

\begin{definition}[Cell Complex]
    Consider a $\F_2$ complex
    \begin{equation}
        C = \cdots \to C_1 \xrightarrow{\partial} C_0
    \end{equation}
    equipped with basis $\cC = \bigsqcup \cC_i$ so that $\cC_i$ is a basis for $C_i$.
    Then $C$ is a \textbf{cell complex} if $|\partial c_1| =2$ for every $c_1\in \cC_1$, in which case, we call basis elements in $(\cC_i)$ $\cC$ as ($i$) \textbf{cells}; for emphasis, we may call $0,1,2$ cells as vertices, edges, and faces, respectively.
    In particular, we call $C$ a \textbf{graph complex} if it only contains $0$ and $1$ cells.
    We also define the $i$\textbf{-skeleton} of $C$ as the trunction of $C$ so that only $j\le i$ cells are included, i.e., $C_{i} \to \cdots \to C_0$.
    We write $C^{\top} = C^{\bullet}$ as the transpose with codifferential $\delta = \partial^{\top}$.
\end{definition}

\begin{definition}[CSS Code]
    \label{def:CSS-code}
    By default, we shall represent a CSS code as a $\F_2$ \textbf{cocomplex} 
    \begin{equation}
        C=X\to Q\to Z
    \end{equation}
    with \textbf{codifferential} $\delta$ satisfying $\delta^2=0$ and $X,Q,Z$ denoting the $\F_2$ space of $X$-check, qubits and $Z$-checks, equipped with basis $\cX,\cQ,\cZ$.
    \begin{itemize}
        \item We reserve notation $x,q,z$ for the \textbf{cells}, i.e., basis elements, in $\cX,\cQ,\cZ$, respectively, and write $x\prec q\prec z$ to denote the adjacency relation so that $\prec$ defines a partial ordering on cells $\cC\equiv \cX\sqcup \cQ\sqcup \cZ$.
        We may also write $x\sim q\sim z$ for the adjacency relation.
        \item Note that any \textbf{chain} (element) $c$ in $C$ can be regarded as a subset of cells, and vice-versa, so that the Hamming weight $|c|$ is also the cardinality.
        Write $\dnum_u c = c|_u$ to denote the \textbf{projection} of $c$ onto the cell $u$ so that $\cong \F_2$; similarly define $\dnum_{\cS} c= c|_{\cS}$ to denote that onto a subset $\cS$ of cells, and also write $|c|_{\cS}$ to denote the Hamming weight of the projection $c|_{\cS}$.
        \item  $C$ is \textbf{QLDPC} if the column and row weights of all $\delta$ are bounded; we write $\fw, \fd$ to denote the max check weights and total qubit degrees, respectively, and write $\fw_\alpha,\fd_{\alpha},\alpha=X,Z$ if we wish to emphasize the max check weights and qubit degrees of $X,Z$ checks, separately.
        Also write $x\wedge z\subseteq \cQ$ to denote the common support and $\ft = \max_{xz} |x\wedge z|$ to denote the maximum overlap.
        \item Unless we are referring to cell (co)complexes, we will not use the term $i$-cell, since CSS codes do not have a canonical convention.
        Instead, we refer to $X,Q,Z$ as the $X$-check, qubit, and $Z$-check \textbf{degree}; in particular, $\deg x=X$ and similarly for $q,z$.
    \end{itemize}
\end{definition}

\begin{definition}[Meta-Checks]
    \label{def:meta-checks}
    In the case where the CSS code has meta-checks, we write
    \begin{equation}
        \bar{C} =  MX \to  X\to Q\to Z \to MZ
    \end{equation}
    so that the bar notation emphasizes that the code has meta-checks $\bar{C}=(\bar{C},\bar{\delta})$, while the \textbf{bare code} is simply $C=(C,\delta)$.
    Also note that if \textbf{syndrome} $\sigma\in Z$ is induced by physical errors $\in \im \delta$, we say it is \textbf{valid}, and if it's consistent with all meta-checks $\in \ker \bar{\delta}$, then it is \textbf{clean}.
    It should be noted that even if the bare code is QLDPC, it's possible that meta-check weights and degrees are unbounded.
\end{definition}

% \begin{definition}[Repetition]
%     Let $R=E\to V$ denote the repetition code on a simple path with vertices $\cV$.
%     % It may be worth mentioning that the construction also applies to any tree graph.
% \end{definition}

\begin{definition}[Contractible]
    A (co)complex $C$ is \textbf{(chain) contractible} if its homology $=0$ for all degrees except one, at which the homology is $\cong \F_2$, i.e.,
    \begin{equation}
        H_{\bullet}(C) \cong \F_2 1\{\bullet = \deg \}
    \end{equation}
    For example, a connected tree graph complex is contractible at degree 0.
\end{definition}

\subsection{SDR}

\cite{yuan2026unified} first recognized that the iterative mapping cone is a suitable framework to describe code embedding.
It was then further refined by \cite{balasubramanian2026passive} as an instance of the homological perturbation lemma (HPL).
Hence, this subsection introduces the framework as a strong deformation retract (SDR), a term derived from the homological perturbation lemma (HPL).
For further details, we recommend the reader to refer to the Level Data section in \cite{yuan2026one}.

\begin{definition}[SDR]
    Let $A,B$ denote be (co)complexes. Then $A$ is a \textbf{strong deformation retract (SDR)} of $B$ with associated $(\iota ,\pi,\phi)$ as shown below
    \begin{equation}
        \begin{tikzpicture}[baseline]
        \matrix(a)[matrix of math nodes, nodes in empty cells, nodes={minimum size=25pt},
        row sep=2em, column sep=3em,
        text height=1.25ex, text depth=0.25ex]
        {\cdots & A_{i-1}& A_{i}  & A_{i+1}  &\cdots \\
         \cdots & B_{i-1} & B_{i}  & B_{i+1} & \cdots \\};
        \path[-left to,font=\scriptsize,transform canvas={yshift=0.2ex}]
        (a-1-1) edge (a-1-2)
        (a-1-2) edge (a-1-3)
        (a-1-3) edge (a-1-4)
        (a-1-4) edge (a-1-5)
        (a-2-1) edge (a-2-2)
        (a-2-2) edge (a-2-3)
        (a-2-3) edge (a-2-4)
        (a-2-4) edge (a-2-5);
        \path[left to-,font=\scriptsize,transform canvas={yshift=-0.2ex}]
        (a-2-1) edge node[below]{$\phi$}  (a-2-2)
        (a-2-2) edge node[below]{$\phi$}  (a-2-3)
        (a-2-3) edge node[below]{$\phi$}  (a-2-4)
        (a-2-4) edge node[below]{$\phi$}  (a-2-5);
        \path[-left to,font=\scriptsize,transform canvas={xshift=0.2ex}]
        (a-1-1) edge (a-2-1)
        (a-1-2) edge node[right]{$\iota$}  (a-2-2)
        (a-1-3) edge node[right]{$\iota$}  (a-2-3)
        (a-1-4) edge node[right]{$\iota$}  (a-2-4)
        (a-1-5) edge (a-2-5);
        \path[left to-,font=\scriptsize,transform canvas={xshift=-0.2ex}]
        (a-1-1) edge (a-2-1)
        (a-1-2) edge node[left]{$\pi$}  (a-2-2)
        (a-1-3) edge node[left]{$\pi$}  (a-2-3)
        (a-1-4) edge node[left]{$\pi$}  (a-2-4)
        (a-1-5) edge (a-2-5);
        \end{tikzpicture}
    \end{equation}
    if \textbf{inclusion} $\iota$ and \textbf{projection} $\pi$ are chain maps, $\phi^2 = \pi\phi= \phi\iota=0$, and 
    \begin{equation}
        \pi\iota= \mathrm{id}_A, \quad \iota\pi = \mathrm{id}_B + \phi\delta +\delta \phi
    \end{equation}
    We write $A\to B$ is an SDR with tuple $(\iota,\pi,\phi)$.
\end{definition}

\begin{example}[Subidivision]
    In topology, subdivision between \textbf{coarse} cells and \textbf{fine} cells $A_{\rm c} \to A_{\rm f}$ is an SDR, e.g., subdividing edges of a graph.
    See, e.g., Lemma \ref{lem:subdivision-SDR}, for a detailed example.
\end{example}

\begin{remark}[Homology Equivalence]
    \label{rem:homology-equivalence}
    If $A\to B$ forms an SDR with tuple $(\iota,\pi,\phi)$, then $H_{\bullet}(A) \cong H_{\bullet}(B)$ with bijective maps $[\iota],[\pi]$ (which are induced via the quotient map).
    In particular, note that
    \begin{equation}
        \ker \delta =  \iota (\ker\delta)+ \im \delta
    \end{equation}
    In terms of CSS codes, this implies that logicals are equal to an inclusion up to stabilizers; similarly, clean syndromes are equal to an inclusion up to valid syndromes.
\end{remark}

\begin{remark}[Composition]
    \label{rem:composed-SDR}
    It's straightforward to check that if $A_0\to A_1 \to A_2$ is a sequence of SDRs with tuples $(\iota_1,\pi_1,\phi_1)$ and $(\iota_2,\pi_2,\phi_2)$, then $A_0 \to A_2$ is a SDR with tuple
    \begin{equation}
        \iota = \iota_2\iota_1, \quad \pi = \pi_1\pi_2, \quad \phi = \phi_2 + \iota_2 \phi_1 \pi_2 
    \end{equation}
\end{remark}

\begin{remark}[Tensor Product]
    \label{rem:tensor-prod}
    It's straightforward to check that if $A_h \to B_h$ are SDRs with tuples $(\iota_h,\pi_h,\phi_h)$, and $A,B$ denote the tensor products of $A_h,B_h$, respectively, then $A\to B$ is a SDR with tuple
    \begin{equation}
        \iota = \bigotimes_h \iota_h, \quad \pi =\bigotimes_{h} \pi_h, \quad \phi = \sum_{h} \bigotimes_{s < h}(\iota_s \pi_s) \otimes \phi_h \otimes \bigotimes_{s>h} \mathrm{id}
    \end{equation}
\end{remark}

\subsection{Energy}
\label{sec:energy}

Let $C$ be a CSS code with weight $\fw$ and qubit degree $\fd$.
\begin{definition}[Pauli Path]
    An ($X$-type) $c$\textbf{-step Pauli path}  with \textbf{destination} $e\in Q$ is a path $\gamma:[0,T]\to Q$ such that
    \begin{align}
        \gamma(0)=0, \quad \gamma(T)=e \\
        |\gamma(t) -\gamma(t-1)| \le c, \quad \forall t\in [T]
    \end{align}
\end{definition}
\begin{remark}
    Note that the conventional Pauli path is such that the step size $|\gamma(t)-\gamma(t-1)|= 1$, while in our case, we allow a step size of constant size $c$.
    In particular, if $c\ge \weight$, then it allows us to derive the exact invariance in Lemma \ref{lem:stabilizer-invariance}, instead of invariance up to $\fw \fd$. 
    Also see Remark \ref{rem:step-size}.
    % \noue{i totally get the motivation behind this, but I I have a mild opposition because there might be more that meets the eye especially in the context where you get $\gamma(t_T \to t_{T-1}) \circ \dots  \circ\gamma(t_1 \to t_2) $ interspersed with incomplete stabiliser deformation. For example, thermalisation models do requires the lindbladian to act on a single qubit at a time for example. So there might be pros and cons }
\end{remark}
\begin{definition}
    The ($Z$-sector) \textbf{$c$-step energy barrier} $\Delta_c$ of an ($X$-type) $c$-step Pauli path $\gamma$ is defined as
    \begin{equation}
        \Delta_c(\gamma)=\max_{t} |\delta\gamma(t)|
    \end{equation}
    The \textbf{energy barrier} $\Delta_c$ of $e\in Q$ is defined as
    \begin{equation}
        \Delta_c(e) = \min_{\gamma:0 \to e} \Delta_c(\gamma)
    \end{equation}
    where the minimum is over all $c$-step Pauli paths $\gamma$ with destination $e$. The \textbf{energy barrier} of code $C$ is then defined as
    \begin{equation}
        \Delta_c(C) = \min_{\ell\in \ker \delta \backslash \im \delta} \Delta_c(\ell)
    \end{equation}
\end{definition}

\begin{remark}[Relation between Step Size]
    \label{rem:step-size}
    Note that $\Delta_{c'} \le \Delta_{c}$ if $c' \ge c$. Conversely, $\Delta_1\le \Delta_c + c\fd$, since for any $c$-step path $\gamma$, we can always construct a corresponding $1$-step path $\gamma_1$ by \textit{filling} in the symmetric difference $\gamma(t-1)+\gamma(t)$ one step at a time between time steps $t-1$ and $t$.
\end{remark}

% \begin{proof}
%     Let $e\in Q$ be such that $\Delta_c(e)=\Delta(\gamma)$ for some $c$-continuous path $\gamma(t),t\in [0,T]$ with destination $e$.
%     For every $t\in [T]$, let $\gamma(t-1)+\gamma(t)=\{q_1,...,q_{m}\}$ where we have chosen some arbitrary order and $m\le c$ by definition.
%     Definition $\gamma_1((t-1)m+T)=$
%     orresponding 1-continuous path $\hat{\gamma}$ with destination $e$ by filling in the symmetric difference $\gamma(t-1)+\gamma(t)$ in between time steps $t-1$ and $t$.
% \end{proof}

\begin{lemma}[Sub-additivity]
    \label{lem:sub-additivity}
    The $c$-step energy barrier is sub-additive.
\end{lemma}
\begin{proof}
    Let $\gamma,\gamma'$ be Pauli paths with destination $e,e'$, respectively, such that they obtain the energy barriers, i.e., $\Delta_c(\gamma)=\Delta_c(e)$ and $\Delta_c(\gamma')=\Delta_c(e')$.
    Then define the \textit{concatenation} $\gamma\to \gamma'$ as the Pauli path with destination $e+e'$ which is equal to
    \begin{equation}
        \label{eq:concatenated-path}
        \begin{cases}
            \gamma(t) & t\le T\\
            \gamma(T)+\gamma'(t-T) & T\le t\le T+T'
        \end{cases}
    \end{equation}
    Then note that
    \begin{align}
        \Delta_c(\gamma \to \gamma')&\le \max(\Delta_c(\gamma),|\delta\gamma(T)|+\Delta_c(\gamma'))\\
        &\le \Delta_c(\gamma)+\Delta_c(\gamma')
    \end{align}
\end{proof}

\begin{lemma}[Stabilizer Invariance]
    \label{lem:stabilizer-invariance}
    If $c\ge \weight$, then $\Delta_c(\delta s)=0$ for any $s\in X$. In particular,
    \begin{equation}
        \Delta_c(e) = \Delta_c(e+\delta s)
    \end{equation}
\end{lemma}

\begin{proof}
    Wlog, order the $x$ cells in $s$ arbitrarily as $x_1,..,x_T$ and define the Pauli path with destination $\delta s$ as
    \begin{equation}
        \gamma(t) = \sum_{i\le t} \delta x_i
    \end{equation}
    Since $|\delta x|\le \weight$ for all $x$, we see that $\gamma(t)$ is well-defined. Hence, it's clear that $\Delta(\gamma)=0$ and thus $\Delta(\delta s)=0$.
    By sub-additivity, we have $\Delta(e)\le \Delta(e+\delta s) +\Delta(\delta s)=\Delta (e+\delta s)$.
    And similarly, $\Delta(e+\delta s) \le \Delta(e)+\Delta(\delta s) =\Delta(e)$.
    Hence, the statement follows.
\end{proof}

\section{Construction}
\label{sec:construct}

Consider an input CSS QLDPC code $C$ written in the form of a cocomplex
\begin{equation}
    C=X\to Q\to Z
\end{equation}
with codifferential $\delta$, weights $\fw$ and qubit degree $\fd$, and cells in $\cX,\cQ,\cZ$ for $X,Q,Z$, respectively.
Let $\cS = \cX\sqcup \cZ$ denote the collection of checks.
Let the qubits $|\cQ| = L^{\fD}$ where $\fD =D-2$ be totally ordered in some arbitrary manner so that we can identify $\cQ = [L^{\fD}]$.
The conceptual improvement compared to \cite{yuan20264d} is the bijective map $\alpha:\cQ \to [L]^{\fD}$ in Theorem \ref{thm:congestion}, which controls the edge congestion.

\subsection{Hull}

\begin{figure}[t]
    \centering
    \includegraphics[width=\linewidth]{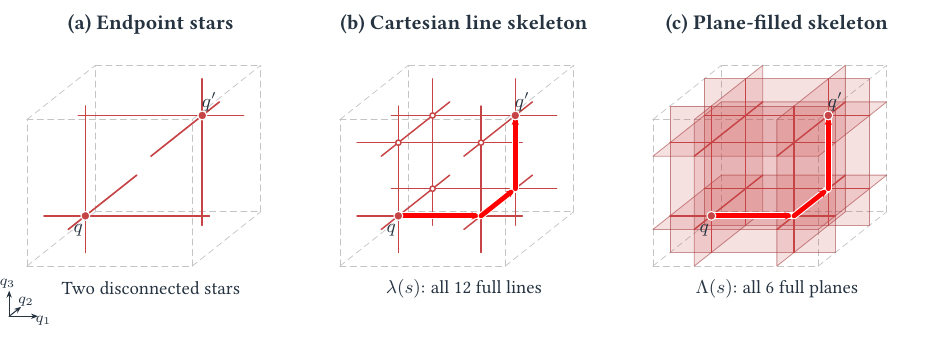}
    \caption{Cartesian closure on a $\fD=3$-dimensional qubit grid, corresponding to $D=5$.
    A check $s$ interacts with qubits $q,q'$ placed at the solid points.
    (a) The coordinate stars through just the two endpoints are disconnected.
    (b) The extended 1-skeleton $\lambda(s)$ includes all mixed-coordinate lines, joining the eight mixed-coordinate corners.
    The bold red path changes coordinates in order and is included by every check containing the two endpoints.
    (c) The extended 2-skeleton $\Lambda(s)$ contains all six full coordinate planes.
    The lines and planes extend to the boundary of the ambient grid; they are not restricted to the inner cube.}
    \label{fig:cartesian-skeletons}
\end{figure}

\begin{definition}[Hulls, Fig. \ref{fig:cartesian-skeletons}]
    \label{def:hull}
    Let $\alpha:\cQ\to[L]^{\fD}$ be a bijection and let $\alpha_h(s)=\{\alpha_h(q):q\sim s\}$ for each nonempty check $s$.
    The \textbf{continuous coordinate hull} $\hull_{\R}\alpha_h(s)$ is interval $[\min \alpha_h(s),\max \alpha_h(s)]_{\R}$, while the \textbf{coarse} version is the graph (path) cocomplex with vertices $\alpha_h(s)$ and edges joining consecutive coordinates.
    The \textbf{continuous} and \textbf{coarse hull} are simply the (tensor) products
    \begin{equation}
        \hull_{\R}\alpha(s) = \prod_{h} \hull_{\R} \alpha_h(s), \quad
        \hull_{\rm c}\alpha(s)=\bigotimes_{h=1}^{\fD}\hull_{\rm c}\alpha_h(s).
    \end{equation}
    We also omit the subscript and write $\hull \alpha(s)$ for the \textbf{fine (unit grid) cellulation} of the coarse version.
\end{definition}

\begin{remark}[Fine, Coarse and Continuous]
    Since we will be dealing with topological objects on a Cartesian grid, similar to the hull, we will often distinguish between the continuous $\R$ version (regarded as subsets), and the fine and coarse versions (regarded as cell (co)complexes). 
    The final object will be the fine version, but we may use its continuous and coarse version by adding subscripts $\R$ and c, respectively.
\end{remark}

\begin{definition}[Extension, Fig. \ref{fig:cartesian-skeletons}]
    \label{def:extension}
    An $i$-\textbf{space} has $i$ \textbf{free} coordinates ranging over $[L]$ and all other coordinates \textbf{pinned}, i.e.,
    \begin{equation}
        \prod_{h\in F}[L]_{h}\times\prod_{h\notin F} p_h
    \end{equation}
    Here, $F \subseteq [\fD]$ with $|F|=i$ are the \textbf{free} indices, while $p_h\in[L]$ are the \textbf{pinned} coordinates.
    We call $1$- and $2$-spaces \textbf{lines} and \textbf{planes}.
    % Note that the $1$-cells of $\hull \alpha(s)$, regarded as continuous subsets, similarly, have 1 free coordinate, but only ranges over $\hull \alpha_h(s) \subseteq [L]$; the case is similar for the $k$ cells. 
    Given $\alpha$ and its hull, we define its \textbf{extended $k$-skeleton} as the union of $i$-spaces for all $i\le k$ with pinned coordinates at check coordinates; write $\lambda(s),\Lambda(s)$ for $k=1,2$, respectively. For $\fD=1$, both are the full interval.
    Their \textbf{coarse cellulations} $\lambda_{\rm c}(s),\Lambda_{\rm c}(s)$ are induced by subdividing each coordinate interval at $\bar\alpha_h(s)=\alpha_h(s)\cup\{1,L\}$.
\end{definition}
\begin{remark}[SDR Cellulation]
    Note that unit grid cellulation induces a natural SDR from the coarse to fine cellulation, e.g., $\Lambda_{\rm c}(s) \to \Lambda(s)$. See Lemma \ref{lem:subdivision-SDR} for details.
\end{remark}

% \begin{example}[Fig. \red{**}]
%     Consider $\fD=3$. If a check $s$ is simply supported on two qubits on opposite corners of a cube, then its hull is simply the edges of the cube, while its planar filled hull is that with its 6 faces.
%     The case is similar for higher dimensions.
% \end{example}

\begin{lemma}[Homology]
    \label{lem:homology}
\begingroup
    $\lambda_{\rm c}(s)$ is connected as a graph (co)complex and $\Lambda_{\rm c}(s)$ has trivial first homology so that
\par\endgroup
    \begin{equation}
        H_0(\lambda_{\rm c}(s))=H_0(\Lambda_{\rm c}(s)) \cong \F_2, \quad H_1(\Lambda(s)) =0
    \end{equation}
\end{lemma}
\begin{proof}
    Collapsing the exterior tails gives a strong deformation retraction
    \begin{equation}
        r_h:\hull_{\rm c}\bar\alpha_h(s)\longrightarrow\hull_{\rm c}\alpha_h(s)
    \end{equation}
    fixing every check coordinate.
    The product deformation preserves pinned coordinates and therefore restricts to a strong deformation retraction from the extended coarse $k$-skeleton onto the $k$-skeleton of $\hull_{\rm c}\alpha(s)$.
    This tensor-product hull is contractible, and passing to its $k$-skeleton preserves homology in degrees below $k$.
    Taking $k=1,2$ proves the claim; subdivision preserves these homology groups.
\end{proof}
\begin{definition}[Congestion]
    \label{def:congest}
    An $i$-space \textbf{congests} check $s$ if each pinned coordinate $p_h$ belongs to $\alpha_h(s)$.
    For $i=1,2$, we say \textbf{edge-congests} and \textbf{face-congests}, respectively.
\end{definition}
\begin{theorem}[Congestion]
    \label{thm:congestion}
    Given CSS code $C$, there exists a bijective map $\alpha:\cQ \to [L]^{\fD}$ such that every line in $[L]^{\fD}$ is \textbf{edge-congests} at most $B=O(L)$ checks.
\end{theorem}
\begin{remark}[Only necessary for $\fD\ge 3$]
    Note that if $\fD\le 2$, any bijective map $\alpha$ suffices. Thus, the Layer Code constructions, interestingly, fall into three distinct regimes: $D=3$, $D=4$, and $D\geq5$.
\end{remark}
We postpone the probabilistic existence proof to Section \ref{sec:construct-algo}.
Here, we show that it immediately implies the line color and plane coloring theorems of \cite{yuan20264d}, which we include for the sake of completeness.

\subsection{Coloring}

\begin{theorem}[Line Coloring]
    \label{thm:line-coloring}
    Let $\alpha$ be that in Theorem \ref{thm:congestion}.
    There exists a \textbf{(line) coloring} function $\eta:\cS\to [\chi]$ where
    \begin{equation}
        \chi \le R B, \quad R \equiv \fD \fw^{\fD-1}
    \end{equation}
    such that if $\cS_{\eta}$ denotes a partition of checks with fixed color $\eta(s)=\eta$, then the collection of $\lambda(s),s\in \cS_{\eta}$ is edge decongested in $[L]^{\fD}$ for every partition $\eta$.
\end{theorem}

\begin{proof}
    Form the conflict graph on checks, joining two checks when they congest a common line.
    Each extended 1-skeleton $\lambda(s)$ consists of at most $R$ full lines, and each line is congested by at most $B$ checks.
    Thus the maximum degree is at most $R(B-1)$, and greedy coloring uses at most $R(B-1)+1\leq RB$ colors.
    Checks of the same color have edge-disjoint extended 1-skeleta.
\end{proof}

\begin{figure}[t]
    \centering
    \includegraphics[width=\linewidth]{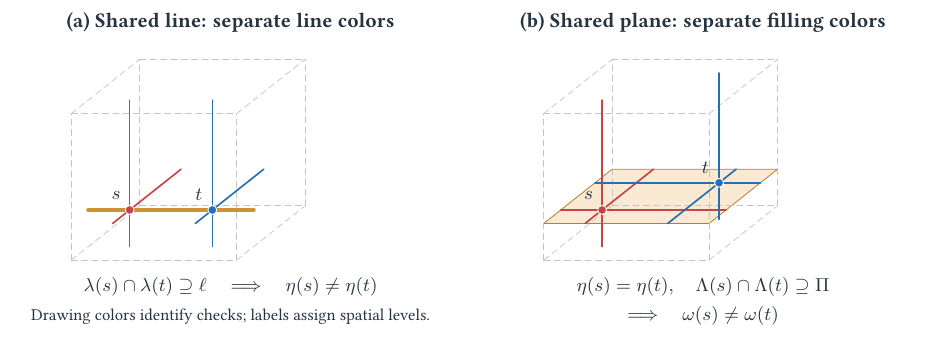}
    \caption{Line and plane coloring on the 3D qubit grid of a 5D embedding.
    The panels use single-qubit supports to isolate the two overlap conditions.
    (a) Checks $s,t$ share the highlighted full line, so their skeletons require different line colors $\eta$.
    (b) Checks $s,t$ have edge-disjoint coordinate stars and may share a line color, but both fillings include the highlighted plane $q_3=2$.
    They therefore require different plane colors $\omega$ within that line-color class.
    Theorems~\ref{thm:line-coloring} and~\ref{thm:plane-coloring} bound both sets of levels by $O(L)$.}
    \label{fig:line-plane-coloring}
\end{figure}

\begin{theorem}[Plane Coloring]
    \label{thm:plane-coloring}
    Let $\eta:\cS\to [\chi]$ be that in Theorem \ref{thm:line-coloring}.
    There exists a \textbf{(plane) coloring} map $\omega:\cS\to [\zeta]$ where
    \begin{equation}
        \zeta \le \max\{1,FL\}, \quad F \equiv \left(\fD \atop 2\right) \fw^{\fD-2}
    \end{equation}
    such that if $\cS_{\eta,\omega}$ denotes a partition of checks with fixed color $\eta(s)=\eta$ and $\omega(s)=\omega$, then the collection of $\Lambda(s),s\in \cS_{\eta,\omega}$ is face-decongested in $[L]^{\fD}$ for every pair $(\eta,\omega)$.
\end{theorem}
\begin{proof}
    If $\fD=1$, there are no faces and one color suffices. Otherwise, fix a line-color class $\cS_\eta$ and a coordinate plane with free axes $a,b$.
    Each check congesting this plane contains in its extended 1-skeleton an $a$-parallel line in the plane, obtained by pinning $b$ at any coordinate in $\alpha_b(s)$.
    Since checks in $\cS_\eta$ congest no common line, these chosen lines are distinct; there are only $L$ such lines.
    Each extended 2-skeleton $\Lambda(s)$ consists of at most $F$ full planes.
    The conflict graph joining checks that congest a common plane therefore has maximum degree at most $F(L-1)$.
    Greedy coloring uses at most $F(L-1)+1\leq FL$ colors, giving face-disjoint extended 2-skeleta in each color class.
\end{proof}

\subsection{Layers}

Similar to \cite{yuan20264d}, the Layer Codes then follow smoothly from Theorem \ref{thm:line-coloring} and \ref{thm:plane-coloring}, but included here for completeness.

\begin{definition}[Grid Dimension]
    \label{def:grid-dimension}
    Let $\eta,\omega$ be as in Theorem \ref{thm:line-coloring} and \ref{thm:plane-coloring} with $\chi,\zeta$ given.
    Then the $D$-dimensional Cartesian grid will be 
    \begin{equation}
        [L_{\cS}] \times [L]^{\fD} \times [L_{\cS}], \quad L_{\cS} = \max(\chi,\zeta,L) = O(L)
    \end{equation}
    with axes $\hat{x},\hat{\bm{q}},\hat{z}$.
    Let $R$ denote graph (path) complex on $L_{\cS}$ vertices, i.e., the repetition code, with transpose cocomplex $R^{\top}$. 
\end{definition}

\begin{remark}[Practical Savings]
    It's worth mentioning that due to including all mixed coordinates in the check layers as shown in Fig. \ref{fig:cartesian-skeletons}, the constant dependence in $L_{\cS}$ is generally exponential in dimension.
    For the geometric construction, one can instead retain a contractible subset of the \textit{routes} and \textit{filling planes}, provided the shared defect routes are preserved.
    This asymetric construction reduces the constant factor in $L_{\cS}$ to a polynomial dependency $\poly (\fw, \fd, \fD)$, and can induce practical savings.
    Appendix~\ref{sec:finite-size} sketches this polynomial geometric bound and the additional, instance-dependent savings used in Table~\ref{tab:intro-finite-size}.
    However, since this does not change the asymptotic scaling, we have chosen to present the more natural symmetric construction.
\end{remark}

\begin{definition}[Check Layers]
    \label{def:check-layer}
    Let $\lambda_{\rm c}(s),\Lambda_{\rm c}(s)$ be the extended skeleta in Definition \ref{def:extension} with continuous versions $\lambda_{\R}(s),\Lambda_{\R}(s)$.
    Define the unions
    \begin{align}
        Y_{\R}(x) &= \eta(x)\times K_{\R}(x), \quad K_{\R}(x)=\lambda_{\R}(x) \times [L_{\cS}]_{\R} \cup \Lambda_{\R}(x) \times \omega(x) \\
        Y_{\R} (z) &= K_{\R} (z) \times \eta(z), \quad K_{\R}(z)= [L_{\cS}]_{\R} \times \lambda_{\R}(z) \cup \omega(z) \times \Lambda_{\R}(z)
    \end{align}
    where we note that we switched the $\hat{x},\hat{z}$ axes for $x,z$ checks, and that $Y_{\R}(s)$ are unions of planes.
    Let $Y_{\rm c}(x)$ denote the \textbf{coarse cellulation} of $Y_{\R}(x)$. With $\bar\omega(x)=\{1,\omega(x),L_{\cS}\}$, it is given by
    \begin{equation}
        Y_{\rm c}(x) = \eta(x) \otimes K_{\rm c}(x), \quad K_{\rm c}(x) = \lambda_{\rm c}(x) \otimes \hull_{\rm c} \bar{\omega}(x) + \Lambda_{\rm c}(x) \otimes \omega(x)
    \end{equation}
    Similarly, omit the subscript and write $Y(x)$ (and $K(x)$) for the \textbf{fine (unit grid) cellulation}. Similarly define the coarse and fine cellulation for $z$ layers.
    We refer to (any version of) $Y(s)$ as the \textbf{check layer} of $s\in \cS$; we also make the distinction that $\Lambda(x)\otimes \omega(x)$ is the \textbf{base}, while $\lambda(x) \otimes [L_{\cS}]$ are the \textbf{curtains}.
    Collapsing the transverse coordinate onto $\omega(s)$ retracts each check layer onto its base $\Lambda(s)$, so Lemma \ref{lem:homology} gives connectivity and vanishing first homology.
    By Theorem \ref{thm:line-coloring} and \ref{thm:plane-coloring}, $Y(x),x\in \cX$ is embedded in $D$-dimensions, and similarly for the $z$-checks.
\end{definition}

\begin{definition}[Qubit Layers]
    \label{def:qubit-layer}
    The \textbf{qubit layers} $Y(q)$ are simply surfaces codes arranged at position $\alpha(q)\in [L]^{\fD}$, i.e.,
    \begin{equation}
        Y(q)=R\otimes \alpha(q)\otimes R^{\top} =X(q) \to Q(q) \to Z(q)
    \end{equation}
\end{definition}

\begin{definition}[Layer Codes]
    \label{def:layer-code}
    Let $Y(x),Y(q),Y(z)$ denote the check and qubit layers, respectively, where $x,q,z$ are those of the input code $C$. 
    Define the $D$-dimensional \textbf{Layer Code} $\Theta = \Theta(C)$ via the following diagram \cite{yuan2026unified,yuan2026quantum,yuan20264d}
    \begin{equation}
    \label{eq:layer-code}
    \Theta =
    \begin{tikzpicture}[baseline]
    \matrix(a)[matrix of math nodes, nodes in empty cells, nodes={minimum size=25pt},
    row sep=2em, column sep=2em,
    text height=1.25ex, text depth=0.25ex]
    {&& Y^0(x)  & Y^1(x) & Y^2(x)\\
    & X(q)  & Q(q)  & Z(q) &\\
    Y_2(z) & Y_1(z) & Y_0(z) &&\\};
    \path[->,font=\scriptsize]
    (a-1-3) edge (a-1-4)
    (a-1-4) edge (a-1-5);
    \path[->,font=\scriptsize]
    (a-2-2) edge (a-2-3)
    (a-2-3) edge (a-2-4);
    \path[->,font=\scriptsize]
    (a-3-1) edge (a-3-2)
    (a-3-2) edge (a-3-3);
    \path[->,font=\scriptsize]
    (a-1-3) edge[bend right=65, dashed] node[left]{$p^{zx}$} (a-3-2)
    (a-1-4) edge[bend left=65, dashed] node[right]{} (a-3-3);
    \path[->,font=\scriptsize]
    (a-1-3) edge node[right]{$g^{qx}$} (a-2-3)
    (a-1-4) edge node[right]{} (a-2-4)
    (a-2-2) edge node[right]{} (a-3-2)
    (a-2-3) edge node[right]{$g^{zq}$} (a-3-3);
    \end{tikzpicture}
    \end{equation}
    where gluing maps $g^{qx},g^{zq}$ and defect map $p^{zx}$ are postponed in Definition \ref{def:gluing} and \ref{def:defect}.
    Note the row $Y^{\bullet}(x)$ denotes the cell cocomplex and $Y_{\bullet}(z)$ denotes the cell complex.
    Write $N=n(\Theta)=O(L^D)$ to be the number of qubits in $\Theta$.
\end{definition}

\begin{definition}[Gluing]
    \label{def:gluing}
    Let $i^{\bullet}$ denotes either $i$ (vertices) or $i^\pm =i\pm 1/2$ (edges) for $i\in [L_{\cS}]$, and similarly for $k^{\bullet}$.
    Define the \textbf{gluing maps} $g^{qx}:Y(x)^{\top} \to Y(q)$ and $g^{zq}:Y(q)\to Y(z)$ as follows.
    \begin{align}
        \label{eq:gQX}
        g^{qx} |x;i,v,k^\bullet\ket &=|i, q,k^{\bullet}\ket 1\{i=\eta(x),v=\alpha(q),q\sim x\}\\
        \label{eq:gZQ}
        g^{zq} |i^{\bullet},v,k\ket &=|i^{\bullet},q,k;z\ket 1\{k=\eta(z),v=\alpha(q),q\sim z\} 
    \end{align}
    Let $g^{QX}$ be the direct sum of $g^{qx}$ over $q\sim x$ in $C$, and similarly for $g^{ZQ}$.
\end{definition}

\begin{figure}[t]
    \centering
    \includegraphics[width=\linewidth]{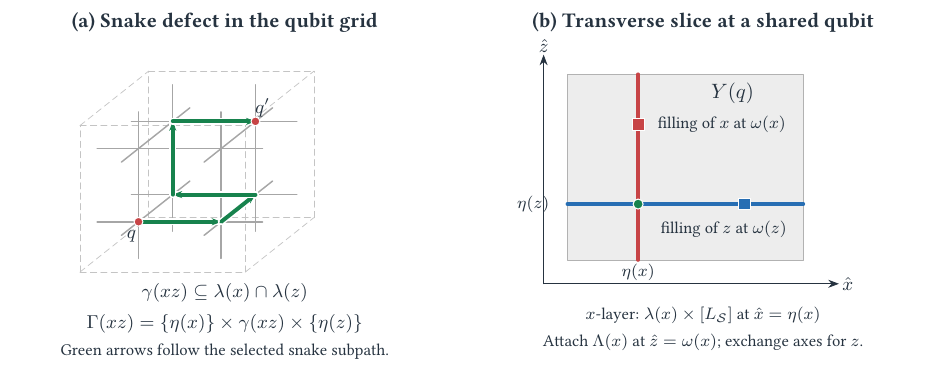}
    \caption{Shared routes and transverse coordinates for a 5D embedding.
    (a) Two qubits shared by an $X$-check $x$ and a $Z$-check $z$ are joined by a subpath of a Hamiltonian snake in their common Cartesian skeleton.
    The green arrows show the selected subpath.
    Placing the selected paths at transverse coordinates $(\eta(x),\eta(z))$ gives the defect $\Gamma(xz)$.
    (b) A transverse slice at a shared support qubit $q$ shows its surface-code patch $Y(q)$ in grey.
    The red and blue lines are its gluing interfaces with $Y^{\bullet}(x)$ and $Y_{\bullet}(z)$, and the green point is the endpoint of the defect in this slice.
    The red square marks the filling of $x$ at $\hat z=\omega(x)$, and the blue square marks the filling of $z$ at $\hat x=\omega(z)$.
    The full filling extends in qubit-grid directions, which are suppressed in panel (b).}
    \label{fig:layers-defects}
\end{figure}

\begin{lemma}[Defect (Hamiltonian) Path, Fig. \ref{fig:layers-defects}]
    \label{lem:defect-path}
    Given input checks $x,z$ with nonempty common support $S=x\wedge z$, there is an ordering $S=\{q_1,\ldots,q_{2M}\}$ and vertex-disjoint lattice paths in $\lambda(x)\cap\lambda(z)$ joining $\alpha(q_{2m-1})$ to $\alpha(q_{2m})$, with no other shared qubit in their interiors.
\end{lemma}
\begin{proof}
    Define $\alpha_h(S)=\{\alpha_h(q):q\in S\}$ and let $G_{\rm c}$ be the 1-skeleton of $\bigotimes_h\hull_{\rm c}\alpha_h(S)$.
    This Cartesian product of path graphs admits a Hamiltonian snake: traverse successive slices in alternating directions, joining their endpoints along the next coordinate.
    The unit-grid subdivision of this snake is a simple lattice path in $\lambda(x)\cap\lambda(z)$, since every pinned coordinate belongs to both $\alpha_h(x)$ and $\alpha_h(z)$.
    Every shared qubit is a vertex of $G_{\rm c}$, so the snake orders all of $S$ without encountering another shared qubit inside a coarse edge.
    CSS commutation gives $|S|=2M$; retaining the segments between $q_{2m-1}$ and $q_{2m}$ gives the required vertex-disjoint paths.
\end{proof}

\begin{definition}[Defect]
    \label{def:defect}
    Given adjacent $x\sim z$, order their common support by Lemma \ref{lem:defect-path} as $\{q_1,\ldots,q_{2M}\}$. 
    Let $\{\gamma_m\}$ denote the collection of vertex disjoint lattice paths in $\lambda(x)\cap \lambda(z)$ which connects $\alpha(q_{2m-1}) \to \alpha(q_{2m})$. 
    Let $p_{\gamma_m}$ denote the \textbf{pushforward} based on the direction of $\gamma_m$, so that if $v\in \gamma_m$ is a vertex, then the pushforward $p_{\gamma_m}(v)$ is the next edge along the route, with the final vertex mapped to zero. Each oriented edge maps to its head vertex. All other cells map to zero.
    Let $\gamma(xz)$ denote the (disjoint) union over $m$ and the pushforward $p_{\gamma}$ is well-defined.
    Define the \textbf{defect map} $p^{zx}:Y^{\bullet}(x) \to Y_{\bullet}(z)$ as
    \begin{equation}
        p^{zx} |x;i v k\ket = |z;i, p_{\gamma}(v), k\ket 1\{z\sim x,k=\eta(z),v\in \gamma(xz)\}
    \end{equation}
    Let $p^{ZX}$ be the direct sum of $p^{zx}$ over $z\sim x$.
\end{definition}

\begin{lemma}[Defect Congestion, Fig. \ref{fig:layers-defects}]
    Let $\Gamma(xz) =\eta(x)\times \gamma(xz)\times \eta(z)$ where $\gamma$ is that in Definition \ref{def:defect}. 
    Then $\Gamma(xz)$ over all adjacent pairs of $x,z$ are edge decongested.
\end{lemma}
\begin{proof}
    By Lemma \ref{lem:defect-path}, the individual paths in $\gamma(xz)$ are vertex disjoint and thus edge disjoint.
    If $\Gamma(xz)$ and $\Gamma(x'z')$ share an edge, then so do $\gamma(xz),\gamma(x'z')$.
    Hence, $\lambda(x),\lambda(x')$ must share an edge. 
    However, since $\eta(x)=\eta(x')$, we see that $x=x'$.
    A similar argument applies to $z,z'$ and thus the two pairs are identical.
\end{proof}
\begin{theorem}[Layer Codes]
    \label{thm:layer-codes}
    The Layer Code $\Theta=\Theta(C)$ in Definition \ref{def:layer-code} constructed from QLDPC CSS code $C$ is a well-defined complex embedded in the $D$-dimensional Cartesian grid in Definition \ref{def:grid-dimension} where each edge hosts at most $2D-4$ cells, with logicals, distance, and energy barrier
    \begin{equation}
        H_Q(\Theta) \cong H_Q(C), \quad d(\Theta) =\Omega(L) d(C), \quad \Delta(\Theta)\ge \frac{1}{\fw \fd} (\Delta(C)-\fw \fd) 
    \end{equation}
    And maximum weights $3(D-1)$ and total qubit degree $2D$; in particular, the maximum $X$- and $Z$-qubit degree is $2(D-1)$.
\end{theorem}

\begin{proof}
    Here, let us simply show that $\Theta$ is a well-defined complex.
    This follows \cite{yuan2026unified} from showing that the gluing maps are chain maps and the defect map is a chain homotopy so that
    \begin{align}
        g^{qx} \delta^x &= \delta^q g^{qx} \\
        g^{zq} \delta^q &= \partial^z g^{zq} \\
        \sum_q g^{zq}g^{qx} &= p^{zx}\delta^x+\partial^z p^{zx}
    \end{align}
\begingroup
    In the last identity the boundary of each oriented defect interval contributes its two endpoints. Interior incidences cancel in pairs over $\mathbb F_2$. Summing the disjoint intervals therefore leaves precisely the shared support qubits counted by the composite gluing map.
\par\endgroup
    By construction (or more specifically, Theorem \ref{thm:line-coloring} and \ref{thm:plane-coloring}), $\Theta$ is embedded in the $D$-dimensional Cartesian grid in Definition \ref{def:grid-dimension}.
    Its edge congestion $2D-4$, max weight $3(D-1)$ and qubit degree $2D$ follow similarly.
    Hence, it remains to prove its logical, code distance and energy barrier.
    One way is to follow a similar strategy to \cite{yuan2026unified,yuan20264d,yuan2026quantum}.
    However, due to the recent refinement in \cite{yuan2026one}, the proof can be also abstractified using the level map (SDR) language, which especially simplifies the energy barrier proof; compare proof of Theorem \ref{thm:energy} with say \cite{yuan20264d}.
    In fact, constructing the SDR provides us with a linear time decoder, which can be used for, e.g., partial self correction.
    This improves upon the \textit{almost} linear time decoder for subdivision codes \cite{eggerickx2025almost} and the polynomital time decoders for 3D Layer Codes \cite{williamson2023layer,gu2024single}.
    We postpone the level map (SDR) language to the next section and the final proof to Corollary \ref{cor:layer-codes-props}.
\end{proof}

% \begin{remark}[Energy Barrier]
%     Note that the energy barrier $\Delta$ is defined relative to \textit{Pauli paths}, which are constructed by changing one qubit at a time. However, similar to Definition III.21-22 of \cite{yuan20264d}, if we are allowed to change $\le c$ qubits at a time, we can similarly define $\Delta_c$, and note $c\mapsto \Delta_c$ is a decreasing map, while $\Delta_1\le \Delta_c + c\fd$. In particular, the bound in Theorem \ref{thm:layer-codes} actually satisfies
%     \begin{equation}
%         \Delta_1(C) \ge \frac{1}{\fD \fw^{\fD} \fd} \Delta_{\fw}(A)
%     \end{equation}
% \end{remark}

\section{Level Data}
\label{sec:level-map}

Following the level map data of \cite{yuan2026one}, we shall construct an explicit tuple $(\iota ,\pi,\phi)$ so that $C\mapsto \bar{\Theta}$ forms an SDR, where $\bar{\Theta}$ is an extension of the Layer Code $\Theta$ by including (unbounded in weight) meta-checks, which is equivalent to the homological perturbation lemma \cite{balasubramanian2026passive}.
Then, equipped with a chosen cleaning map $f$, the 1-level RG decoder (or the \textit{concatenated decoder} since the level map is iterated only once) provides the essential ingredient for partial self-correction.
\begingroup
Note that $\iota,\pi,\phi$ and cleaning $f$ will be constructed in linear $O(N)$ time where $N$ is the number of qubits of $\Theta$, and thus, with a linear-time seed decoder, the 1-level RG decoder runs in linear time as shown in Definition \ref{def:concat-decoder}.
\par\endgroup

\subsection{Level Map}
\begin{definition}[Extended Layer Code]
    \label{def:extended-layer-code}
    Let $\Theta=\Theta(C)$ be the Layer Code in Definition \ref{def:layer-code} with input code $C$. Extend $\Theta$ by including meta-checks
    \begin{equation}
        MX(\bar{\Theta}) \equiv \bigoplus_{z\in \cZ} H_2(Y(z)), \quad MZ(\Theta) \equiv \bigoplus_{x\in \cX} H^2(Y(x))
    \end{equation}
    so that the \textbf{extended Layer Code} $\bar{\Theta}$ is
    \begin{equation}
        \bar{\Theta} = MX(\bar{\Theta}) \xrightarrow{\bar{\delta}} \Theta \xrightarrow{\bar{\delta}} MZ(\bar{\Theta})
    \end{equation}
    where the meta-check (co)differentials $\bar{\delta}$ are the natural extensions, i.e., replace rows $Y^{\bullet}(x),Y_{\bullet}(z)$ in Eq. \eqref{eq:layer-code} with the extended complex
    \begin{align}
        \bar{Y}^{\bullet}(x) &= Y^0(x)\to Y^1(x) \to Y^2(x) \to H^2(Y(x)) \\
        \bar{Y}_{\bullet}(z) &= H_2(Y(z)) \to Y_2(z) \to Y_1(z) \to Y_0(z)
    \end{align}
    See Remark \ref{rem:rearrange} for \textit{motivation} and more detailed definition.
\end{definition}
\begin{theorem}[Level Map]
    \label{thm:level-map}
    Let $C\to \bar{\Theta}$ be the extended Layer Code map in Definition \ref{def:extended-layer-code}.
    Then $C \to \bar{\Theta}$ is a level map as defined in \cite{yuan2026one}.
\begingroup
    Moreover, $C\to \bar{\Theta}$ forms an SDR with layer-local $\iota,\pi,\phi$ which can be constructed in linear $O(N)$ sequential time (where $N=\Theta(L^D)$) or $O(L^2)$ parallel time; such choice, henceforth, is referred to as the \textbf{linear time} SDR.
\par\endgroup
\end{theorem}
\begin{proof}
    The existence follows from the homological perturbation lemma \cite{balasubramanian2026passive}.
    Indeed, in the possibly more familiar format, the homological perturbation lemma implies that $\tilde{C}\to \Theta$ is an SDR as described by the following diagram \cite{balasubramanian2026passive}
    \begin{equation}
    \begin{tikzpicture}[baseline]
    \matrix(a)[matrix of math nodes, nodes in empty cells, nodes={minimum size=25pt},
    row sep=2em, column sep=3em,
    text height=1.25ex, text depth=0.25ex]
    {X(\tilde{C}) & Q  & Z(\tilde{C})  \\
     X(\Theta) & Q(\Theta)  & Z(\Theta) \\};
    \path[-left to,font=\scriptsize,transform canvas={yshift=0.2ex}]
    (a-1-1) edge (a-1-2)
    (a-1-2) edge (a-1-3)
    (a-2-1) edge (a-2-2)
    (a-2-2) edge (a-2-3);
    \path[left to-,font=\scriptsize,transform canvas={yshift=-0.2ex}]
    (a-2-1) edge (a-2-2)
    (a-2-2) edge (a-2-3);
    \path[-left to,font=\scriptsize,transform canvas={xshift=0.2ex}]
    (a-1-1) edge (a-2-1)
    (a-1-2) edge (a-2-2)
    (a-1-3) edge (a-2-3);
    \path[left to-,font=\scriptsize,transform canvas={xshift=-0.2ex}]
    (a-1-1) edge (a-2-1)
    (a-1-2) edge (a-2-2)
    (a-1-3) edge (a-2-3);
    \end{tikzpicture}
    \end{equation}
    where $\tilde{C}$ is the direct sum of $C$ and the complex $MX(\bar{\Theta}) \to 0 \to MZ(\bar{\Theta})$.
    It's then straightforward to check that by \textit{rearranging} elements and arrows, the diagram is equivalent to $C\to \bar{\Theta}$ being an SDR; see, e.g., Remark \ref{rem:rearrange}.
    Hence, the main issue is whether $\iota,\pi,\phi$ can be constructed in linear time.
    This is postponed to Appendix \ref{sec:SDR-algo}.
\end{proof}

% \begin{theorem}[Cleaning]
%     \label{thm:cleaning}
%     Let $\iota,\pi,\phi$ denote the linear time SDR in Theorem \ref{thm:level-map} with corresponding $\iota,\pi$. If $\sigma \in Z(\Theta) \cap \im \delta$ is a valid syndrome, then $\sigma +\delta \phi \sigma \in \im \iota$ and
%     \begin{equation}
%         |\desc \sigma| \le \kappa|\sigma|, \quad \kappa =\fw\fd 
%     \end{equation}
%     where the syndrome descent is defined as $\desc \sigma \equiv \pi (\sigma+\delta \phi\sigma) =\pi\sigma$.
% \end{theorem}
\subsection{Cleaning}

\begin{theorem}[Cleaning]
    \label{thm:cleaning}
    Let $C\to \bar{\Theta}$ be the Layer Code map in Theorem \ref{thm:level-map}.
    Then there exists $f:\im \delta \cap Z(\Theta) \to Q(\Theta)$ which satisfies the cleaning map properties \cite{yuan2026one} and  runs in linear $O(N)$ time (or $O(L^2)$ parallel time).
    Along with the SDR, it induces physical and syndrome descent satisfying
    \begin{equation}
        \|\desc e\|_{\rm stab}\le \frac{16 \fw}{L} |e|, \quad |\desc \sigma| \le \fw\fd |\sigma|
    \end{equation}
    where $\|\cdots \|_{\rm stab}$ is the reduced weight modulo stabilizers $\im \delta \cap Q$.
\end{theorem}

\begin{remark}[Adversarial Radius]
    Note that homotopy $\phi:Z(\Theta) \to Q(\Theta)$ in Theorem \ref{thm:level-map} can also be regarded as a linear time cleaning with syndrome contraction $\le \fw \fd$ (see Remark 36 of \cite{yuan2026one}), and thus can also be applied to Theorem \ref{thm:partial-SC} for partial self-correction purposes.
    However, extra care was taken in constructing the cleaning $f$ so that physical errors (mod stabilizer) are contracted by $O(1/L)$. 
    This implies the adversarial radius of the concatenated decoder in Definition \ref{def:concat-decoder} will be \textit{enhanced} by a factor of $\Omega(L)$.
    In particular, if the seed decoder $\cE_0$ corrects errors up to adversarial radius $R$ (e.g., min-weight decoding has $R = \lfloor (d(C)-1)/2\rfloor$), then the concatenated decoder (with cleaning $f$) has adversarial radius $\Omega(L) R$; conversely, the linear homotoy $\phi$ would only guarantee adversarial radius $\Omega(R)$.
\end{remark}
\begingroup
\begin{proof}
    Let $\sigma =\delta e$ be a valid syndrome in $Z(\Theta)$.
    Note that $\sigma|^x = \delta^x e|^x$ is a valid syndrome for each $x$ layer $Y^{\bullet}(x)$ and thus by Theorem \ref{thm:X-to-Q-cleaning}, we can define $f^x=f^x(\sigma|^x)$ so that $\delta^x f^x = \sigma|^x$ and thus there exists some $r^x \in Y^0(x)$ such that
    \begin{equation}
        e^x + f^x = \delta^x r^x
    \end{equation}
    In particular, if $|e|^x < L/12$, we see that $r^x$ can be chosen so that 
    \begin{equation}
        |g^{qx} r^x| \le 4|e|^x, \quad \forall q\succ x
    \end{equation}
    Let $f^X$ denote the direct sum of $f^x$ over all $x$-checks in $C$, and similarly define $r^X$. Then note that $\sigma +\delta f^X$ is zero on any $x$-layer, while its values on $q$-layers are given by
    \begin{equation}
        \sigma|^q + \sum_{x\mathrel{{\prec}}q} g^{qx} f^x = \delta^q \left(e^q + \sum_{x\mathrel{{\prec}}q} g^{qx}r^x\right)
    \end{equation}
    Hence, it is a valid syndrome on each $q$ layer. 
    By Lemma \ref{lem:planar-union-find}, we can define $f^q$ via the planar union-find decoder, and let $f^Q$ denote the direct sum of $f^q$ over all qubits $q$ in $C$.
    {The remaining syndrome is supported on the vertices of the $z$-layers. On each such layer fix a tree rooted at its inclusion vertex. Include a tree edge in $f^Z$ exactly when the subtree below it has odd total syndrome. Then $\sigma+\delta(f^X+f^Q+f^Z)$ consists of the parity on each layer at its root.} Let $f=f^X \oplus f^Q {\oplus f^Z}$. Then we note that 
    \begin{equation}
        (e +f + \delta r^X)|^c = 
        \begin{cases}
            0 & c=x \\
            \displaystyle e^q + \sum_{x\mathrel{{\prec}}q} g^{qx} r^x + f^q & c=q
        \end{cases}
    \end{equation}
    {Adding $\delta r^X$ changes $\desc e=\pi(e+f)$ by a seed stabilizer. With the $x$ components zero, the projection reads the logical bit of each corrected patch cycle: the remaining terms land on $z$-layers, where $H_1(Y(z))=0$.}
    {The planar UF output has weight at most three times the effective patch error $|e+\delta r^X|^q$, so the corrected patch cycle has weight at most $4|e+\delta r^X|^q$.}
    Since each logical of the qubit layer is $\ge L_{\cS}\ge L$, we see that
    \begin{align}
        \|\desc e\|_{\rm stab} &\le  \sum_{q} 1\left\{ |e+f+\delta r^X|^q \ge L\right\} \\
        &\le \sum_{q} 1\left\{ |e+\delta r^X|^q \ge \frac{L}{4}\right\}
    \end{align}
    Let us now partition qubit layers into \textit{good} and \textit{bad} layers. Specifically, $q$-layer is \textit{good} if 
    \begin{equation}
        |e|^q +\sum_{x\prec q} |e|^x < \frac{L}{12}
    \end{equation}
    and \textit{bad} otherwise. 
    For good layers, we can apply the estimate that $|e|^x< L/12$ for $x\prec q$, and thus
    \begin{align}
        \|\desc e\|_{\rm stab} &\le \frac{4}{L} \sum_{q \text{ good}} \left|e^{q} + \sum_{x\prec q} g^{qx} r^x\right| + \sum_{q \text{ bad}} 1 \\
        &\le \frac{4}{L} \sum_{q \text{ good}} \left( |e|^q  +  4\sum_{x\prec q} |e|^x \right) + \frac{12}{L} \sum_{q \text{ bad}} \left(|e|^q +\sum_{x\mathrel{{\prec}}q} |e|^x \right) \\
        &\le \frac{16 \fw}{L} |e|
    \end{align}
    By definition, it's clear that $f$ is layer-local, maps $0\mapsto 0$ and $\sigma +\delta f(\sigma) \in \im \iota$. 
    {Adding an embedded seed syndrome changes only the root bits and therefore leaves all three corrections unchanged. The shadow of each correction is contained in the upward closure of the input shadow: the stages follow $x\prec q\prec z$, and each direct $x$-to-$z$ defect joins checks sharing a qubit. Thus each input bit adds only a bounded number of shadow cells at fixed sparsity, and it reaches at most $\fw\fd$ seed $z$-checks.}
    Hence, we see that $\kappa \le \fw\fd$, i.e.,
    \begin{align}
        |\desc \sigma| &\le \sum_{z} 1\{\exists c\mathrel{{\preceq}}z: \sigma|^c \ne 0\} \\
        &\le \sum_{z,c} |\sigma|^c 1\{c \mathrel{{\preceq}} z\} \\
        &\le \fw \fd |\sigma|
    \end{align}
    {Within each of the three stages the layers are independent. Each layer costs $O(L^2)$ work, including the postorder tree traversal on a $z$-layer, giving $O(nL^2)=O(N)$ sequential work and $O(L^2)$ parallel time with one processor per layer.}
\end{proof}
\par\endgroup

% \begin{corollary}[Logical and Distance]
%     \label{cor:logical-and-distance}
%     Let $C\to \Theta$ denote the (extended) Layer Code.
%     Then the logical and code distance satisfy
%     \begin{equation}
%         H_Q(\Theta) \cong H_Q(C), \quad d(\Theta)\ge \frac{1}{\fw} d(C)
%     \end{equation}
% \end{corollary}

\subsection{Decoder}
\begin{definition}[Concatenated Decoder]
    \label{def:concat-decoder}
    Let $C\to \bar{\Theta}$ with efficient cleaning $f$ as in Theorem \ref{thm:cleaning} so that $\Theta$ is the 1-level code with $C$ as the 0-level seed code.
    When dealing with (partial) self-correction, it's sufficient to consider only valid syndromes and thus syndrome repair is not necessary, i.e., measurement errors are always zero.
    We then obtain the (1-level) RG decoder $\cE: \im \delta \cap Z(\Theta) \to Q(\Theta)$, defined explicitly as
    \begin{equation}
        \cE (\sigma) = f(\sigma) + \iota \cE_0(\desc \sigma)
    \end{equation}
    where $\cE_0:\im \delta \cap Z \to Q$ is the seed level decoder of $C$. Since we only deal with a single level, we refer to it as the \textbf{concantenated decoder}.
\end{definition}

\begin{remark}[Properties]
    \label{rem:concat-decoder-props}
    Note that by Theorem \ref{thm:cleaning}, the \textbf{run time} is given by
    \begin{equation}
        T(\cE) = O(N) + T(\cE_0)
    \end{equation}
    where $T(\cE),T(\cE_0)$ are the run times of $\cE,\cE_0$, respectively. Similarly, note that the \textbf{adversarial radius} satisfies
    \begin{equation}
        d(\cE) =\Omega(L) d(\cE_0)
    \end{equation}
    For example, if $\cE_0$ is the min-weight decoder, which corrects errors with weight up to $d(\cE_0) = \lfloor (d(C)-1)/2\rfloor$, then $\cE$ correct errors of weight up to $\Omega(L) d(C)$.
\end{remark}

As discussed in Theorem 52 of \cite{yuan2026one}, the noise model on $\Theta$ is reduced to an effective noise model on the seed code $C$. 
Here, we collect the most useful lemmas.

\begin{theorem}[Noise Reduction, Theorem 54 of \cite{yuan2026one}]
    \label{thm:noise-reduction}
\begingroup
    The {concatenated} decoder $\cE$ correctly decodes error $e\in Q(\Theta)$ iff the seed decoder $\cE_0$ correctly {decodes} $\desc e \in Q$.
\par\endgroup
\end{theorem}
\begingroup
\begin{proof}
For $y=e+f(\sigma)$ and $\delta y=\iota\desc\sigma$, the homotopy identity and $\phi\iota=0$ give $y+\iota\pi y=\delta\phi y$. Hence the corrected physical residual equals
\begin{equation}
 e+\cE(\sigma)=\delta\phi y+\iota\bigl(\desc e+\cE_0(\desc\sigma)\bigr).
\end{equation}
The parentheses form a seed cycle. Its inclusion is a stabilizer exactly when the seed cycle is a stabilizer, by the chain maps and $\pi\iota=1$. Only the syndrome, its cleaned root parities and the seed correction enter the decoder; the error and its descent appear in the proof.
\end{proof}
\begin{corollary}[Runtime and guaranteed radius]
For a seed decoder correcting reduced weight up to $R$, the concatenated decoder corrects every error of weight at most $\lfloor LR/(16\fw)\rfloor$, {\normalcolor in $O(N)+T(\cE_0)$ sequential time.}
\end{corollary}
\begin{proof}
The cleaning bound in Theorem~\ref{thm:cleaning} places the descended error within the seed radius. Theorem~\ref{thm:noise-reduction} gives recovery. Reading root parities and applying the inclusion to the seed correction cost $O(N)$ in addition to cleaning. For general Pauli errors, run the two CSS sectors separately and take $R$ to be the smaller sector radius: each component has weight at most the Pauli support size, also for $Y$ errors. The second pass changes the work by only a constant factor. These are decoding costs for a specified full-layer layout with indexed cell incidences.
\end{proof}
\par\endgroup
\begin{definition}
    Two chains in $\Theta$ \textbf{agree off} cell $w$ in $C$ if their difference has shadow in the \textbf{up set} $\{\succeq w\}$.
\end{definition}

\begin{lemma}[Local Stability, Lemma 55 of \cite{yuan2026one}]
    \label{lem:local-stability}
\begingroup
    If $e_\pm \in Q(\Theta)$ agree off a cell $c \in \cC$, then $\desc e_\pm$ differs only in $\{\succeq {c}\}$. 
\par\endgroup
    In particular, if $e_\pm$ differ by a single qubit $q\in \cQ(\Theta)$, then their seed level noisy descents differ only in 
    \begin{equation}
        \desc e_+ + \desc e_- \subseteq \{\succeq  \sh q\}
    \end{equation}
\end{lemma}

\begingroup
\begin{proof}
For a single change in an $x$-layer, only that layer's first-stage cleaner can change. The effective patch syndromes, and hence their corrections, can differ only on patches incident to that check. Changes in the final tree corrections are confined to $z$-layers and contribute zero under physical-degree projection. The linear projection of the changed $x$ component can likewise reach only incident seed qubits. A change initially on a patch can reach only that seed qubit; a change on a $z$-layer reaches none. The same triangular dependency argument applies to a difference supported on an entire up-set. In particular a single-qubit step changes at most $\fw$ bits of the actual descended vector $\pi(e+f(\delta e))$, independently of the analytical choices of $r^X$.
\end{proof}
\par\endgroup
The level map formalism greatly simplies the energy barrier proofs that were explicitly derived in \cite{williamson2023layer,yuan20264d}.
\begin{theorem}[Energy Barrier]
    \label{thm:energy}
    Let $e\in Q(\Theta)$. Then
    \begin{equation}
        \Delta_1(e) \ge \frac{1}{\fw\fd} \Delta_{\fw} (\desc e) \ge \frac{1}{\fw\fd}(\Delta_1(\desc e) - \fw \fd)
    \end{equation}
    where $\Delta_c$ is the energy barrier over $c$-step Pauli paths. 
\end{theorem}
\begin{proof}
    Let $e(t)$ denote a Pauli path in $Q(\Theta)$ from $0\to e$ which changes by a single qubit at each step such that
    \begin{equation}
        \Delta_1(e) = \max_{t} |\delta e(t)|
    \end{equation}
    By Lemma \ref{lem:local-stability}, $\desc e(t)$ denote a Pauli path in $Q$ from $0\to \desc e$ which changes by at most $\fw$ qubits per step. 
    The statement then follows from Theorem \ref{thm:cleaning} so that
    \begin{equation}
        |\delta \desc e(t)| = |\desc \delta e(t)| \le \fw\fd |\delta e(t)|
    \end{equation}
    \begingroup
    Taking the maximum along this descended path gives the first inequality. For the second, start from a seed path attaining $\Delta_{\fw}(\desc e)$ and split each step into at most $\fw$ single-qubit steps. Each flip changes at most $\fd$ check outcomes, so every intermediate syndrome has weight at most $\Delta_{\fw}(\desc e)+\fw\fd$.
    \par\endgroup
\end{proof}

\begin{corollary}[Layer Codes]
    \label{cor:layer-codes-props}
    Let $C\to \bar{\Theta}$ denote the Layer Code map. Then $\Theta$ has logicals, distance, and energy barrier
    \begin{equation}
        H_Q(\Theta) \cong H_Q(C), \quad d(\Theta) =\Omega(L) d(C), \quad \Delta(\Theta)\ge \frac{1}{\fw \fd} (\Delta(C)-\fw \fd) 
    \end{equation}
\end{corollary}
\begin{proof}
    By Theorem \ref{thm:level-map}, we see that $H_{\bullet}(\bar{\Theta}) \cong H_{\bullet}(C)$ and thus the logical are preserved.
    The energy barrier bound follows from Theorem \ref{thm:energy}.
    By Theorem \ref{thm:cleaning},
    \begin{equation}
        \|\desc e\|_{\rm stab} = O\left(\frac{1}{L}\right) |e|
    \end{equation}
    In particular, if $e$ is a nontrivial logical of $\Theta$, then $\desc e$ is a nontrivial logical of $C$. Hence, the code distance lower bound follows.
    Note that the constant factor hidden in $O$-notation is slightly worse than that given by alternative proofs \cite{yuan20264d,yuan2026unified,yuan2026quantum,williamson2023layer}; this is mainly due to using an efficient linear time decoder in Theorem \ref{thm:cleaning}.
    However, since the code distance is a property intrinsic to the code, we could have used a non-efficient decoder for proof purposes, such as the global min-weight decoder as shown in \cite{yuan20264d,yuan2026unified,yuan2026quantum,williamson2023layer}.
\end{proof}

\subsection{Partial SC}

The step from the level map formalism in Theorem \ref{thm:level-map} to partial self-correction follows from the following imported lemma.
\begin{lemma}[Escape bound, Lemma 1 of \cite{bravyi2013quantum}, Lemma C.5 of \cite{gu2026layer}]
\label{lem:escape}
Consider an $[[n,k]]$ QLDPC CSS code with checks $\cS = \cX\sqcup \cZ$.
\begingroup
{Use single-qubit Pauli thermal transitions reversible with respect to the Gibbs weights at inverse temperature $\beta$, in units of one per violated check, as in the cited escape bound.} Let the total outgoing rate be at most $\nu n$, uniformly over states, for some bounded $\nu$ and $0<a<1$.
\par\endgroup
If a decoder corrects every error with energy barrier at most $\Delta$, then its recovery trace error at time $t$, starting in any encoded state, is at most
\begin{equation}
    4\nu n 2^{2k} e^{-a\beta \Delta} \times t
\end{equation}
provided $|\cS|\leq e^{(1-a)\beta}$ and $e^{-a\beta}\leq 1/2$ . In particular, for a fixed accuracy $\epsilon>0$, the memory time
\begin{equation}
    t_{\rm mem} =\Omega (e^{a\beta \Delta - 2k \ln 2 - \ln n}) 
\end{equation}
provided that $\fd n \le e^{\beta(1-a)}$ and $e^{-\beta a} \le 1/2$.
\end{lemma}

Therefore, it remains to show that for a suitable input code (e.g., the quantum Tanner codes \cite{gu2024single}), the Layer Code concantenated decoder $\cE$ in Definition \ref{def:concat-decoder} corrected errors with energy barrier $\Delta = \Omega(L^{D-2})$, as follows.
\begin{lemma}[Decode below Energy]
    \label{lem:decode-below-energy}
    Suppose the seed decoder $\cE_0$ on $C$ has adversarial radius $R(\cE_0)$, i.e., correct errors with reduced (modulo stabilizers) weight $\le R(\cE_0)$.
    Also suppose that the seed code $C$ has \textit{linear confinement} up to reduced weight $r$, i.e., there exists constant $\lambda>0$ such that
    \begin{equation}
        \lambda\|a\|_{\rm stab} \le  |\delta a|, \quad \forall \|a\|_{\rm stab} \le r
    \end{equation}
    Then the seed decoder $\cE_0$ corrects errors $e$ with energy barrier $\Delta(e) < \lambda \min (R(\cE_0),r)$.
\end{lemma}

\begin{proof}
\begingroup
    Let $e(t)$ be a Pauli path in {the seed space $Q$} from $0\to e$, changing one qubit at a time, such that $\Delta(e) = \max_{t} |\delta e(t)|$. 
\par\endgroup
    Let $t_*>0$ be the first time $e(t)$ has reduced weight $>\min (R(\cE_0),r)$ (if such time exists), then $e(t_*-1)$ must have reduced weight $=\min (R(\cE_0),r)$ since the path changes by a single qubit per step.
    By linear confinement, we see that $|\delta e(t_*-1)| \ge \lambda \min (R(\cE_0),r)$ and thus we reach a contradiction.
    Hence, all time steps, and especially $e$, have reduced weight $\le \min(R(\cE_0),r)$.
    Therefore, $\cE_0$ correctly decodes $e$, i.e., $e+\cE_0(\delta e)\in \im \delta$ is a stabilizer.
\end{proof}

\begin{theorem}[Partial SC]
    \label{thm:partial-SC}
    Let $\Theta =\Theta(C)$ be the $D$-dimensional Layer Code in Definition \ref{def:layer-code} with seed code $C$ being the quantum Tanner code \cite{gu2024single}.
    Then $\Theta$ is partially self-correcting with linear time (concatenated) decoder, with memory time 
    \begin{equation}
        t_{\rm mem} = \Omega(e^{a\beta c L^{D-2}})
    \end{equation}
\begingroup
    at a fixed accuracy, for {fixed $0<a<1$, sufficiently large $\beta$, and a constant $c>0$, whenever $C_D L^D\le e^{(1-a)\beta}$. Here $C_D$ is a uniform upper-bound constant for the output check count, at fixed seed sparsity and dimension. The single-qubit thermal dynamics satisfy Lemma~\ref{lem:escape}.}
\par\endgroup
\end{theorem}

\begin{proof}
     Note that the quantum Tanner code $C$ equipped with the local decoder $\cE_0$ \cite{gu2024single} has $d(\cE_0),r=\Omega(L^{D-2})$ as in Lemma \ref{lem:decode-below-energy} where $n(C)=L^{D-2}$.
     Hence, the seed decoder $\cE_0$ decodes errors with energy barrier up to $\Delta(\cE_0) =\Omega(L^{D-2})$.
     By Theorem \ref{thm:noise-reduction} and \ref{thm:energy}, we see that the concatenated decoder corrects error with energy barrier up to $\Delta(\cE) = \Omega(L^{D-2})$.
\begingroup
     Apply Lemma~\ref{lem:escape} {to the output, with $N=\Theta(L^D)$, $|\cS_{\rm out}|\le C_D L^D$, and $a\beta\ge\ln 2$. If $\Delta(\cE)\ge c_0 L^{D-2}$, its logarithmic lifetime bound contains $a\beta c_0 L^{D-2}-2k\ln2-\ln N$. Since $k=O(L^{D-2})$ and $\ln N=O(L^{D-2})$, sufficiently large $\beta$ leaves at least $a\beta c_0 L^{D-2}/2$, up to a constant depending on the accuracy and rate bound.}
\par\endgroup
     Since $\cE_0$ runs in linear time $O(n)$, we see that the concatenated decoder runs in $O(N)$ time.
\end{proof}
\section{Not Self-Correcting}
\label{sec:decoder}

Here, we show that the $(D\ge 3)$-dimensional Layer Codes are not fully self-correcting regardless of decoder.
Specifically, we will prove that the \textit{mixing time} of the relevant Markov process is upper bounded by $O(N)$.
Since the mixing time is decoder independent and bounds the self-correction memory time (Appendix \ref{sec:davies} or \cite{temme2015fast,temme2017thermalization}), we see that the  $D\ge 3$-dimensional Layer Codes cannot be full self-correcting with exponentially long memory time.

Since we are dealing with CSS codes, we can treat the $X$ and $Z$ sectors, separately, and thus without loss of generality, we shall restrict our attention on the $Z$ sector (i.e., $X$-Pauli errors).
\begin{definition}[Gibbs]
    \label{def:Gibbs}
    Let the \textbf{Gibbs measure} at \textbf{inverse temperature} $\beta$ over errors $e\in Q$ be defined as 
    \begin{equation}
        \pi_{\beta}(e) = \frac{1}{Z_{\beta}} e^{-\beta E(e)}
    \end{equation}
    where $Z_{\beta}$ is the \textbf{partition function} which normalizes the probability distribution, and $E:Q\to \N$ denotes the \textbf{energy}.
\end{definition}

\begin{remark}[Valid Syndromes]
    In the usual case, the energy is simply the syndrome weight $|\delta e|$, and thus the Gibbs measure can also be defined over all valid syndromes $\sigma\in \im \delta$ instead of over errors $e\in Q$.
    The latter method was used in, e.g., \cite{yuan2026one}.
\end{remark}

\subsection{Heat Bath}
\begin{definition}[Heat Bath]
    \label{def:heat-bath}
    Let $\pi$ denote a distribution over finite states $Q = \F_2[\cQ]$; which we always assume to be $>0$. Then we define the associated \textbf{(one-step) Heat Bath} process as the continuous-time Markov process with transition rate
    \begin{equation}
        q_{\rm HB}(a,b) = \frac{1}{1+e^{\beta (E(b) - E(a))}}, \quad |a+b|= 1
    \end{equation}
    so that $\pi$ is reversible relative to $q_{\rm HB}$.
    Let $\cL_{\rm HB}$ be the associated Markov generator.
\end{definition}

\begin{remark}[Relation with Davies Dynamics]
    Self-correction is governed by Davies dynamics \cite{davies1974markovian}.
    Although the associated classical Pauli process \cite{temme2017thermalization} is generally not equal to the heat bath process induced by the Gibbs measure $\pi_{\beta}$, Appendix~\ref{sec:davies} compares their rates and spectral gaps under uniformly positive local bath rates and transfers the resulting mixing upper bound to the decoder-independent memory time; see also Refs.~\cite{temme2015fast,temme2017thermalization}.
    Hence, we have chosen the latter formulation due to its somewhat simpler nature.
\end{remark}

\subsection{Graph Gap}

% \subsection{Graph Gap}

In this subsection, we can prove a general gap statement for graph complexes which can be covered by a bounded number of disjoint paths (e.g., a graph which admits a Hamiltonian path).
It utilizes the gap bound on \textit{strings} (simple paths) in Lemma \ref{lem:path-gap}, whose proof is postponed since it is a rather straightforward, but somewhat tedious, computation that utilizes the 1D structure of simple paths.
Since the check layers are a union of bounded number planar graphs, by Lemma \ref{lem:gap-decomposition}, a further gap statement can be proven by treating edges in planar graphs as fast mode, and the intersection as slow modes.

\begin{lemma}[Graph Parition and Covariance]
    \label{lem:graph-part-and-cov}
    Let $G= E\to V$ denote the cell complex of a bounded degree graph, with connected components $G_1,...$.
    Let $\pi_{s}$ denote the Gibbs measure with energy $c\mapsto |\partial c + s|$ for some offset $s\in V$.
    Then the partition function is given by
    \begin{equation}
        Z_s  \propto \prod_{i} (1+ \theta^{|\cV_i|} (-1)^{|s|_{G_i}}), \quad \theta = \tanh(\beta/2)
    \end{equation}
    where $\cV_i$ denote the vertices of connected component $G_i$, and $|s|_{G_i}$ denotes the weight of $s$ restricted to $G_i$.
    Moreover, if $R_{s,u}(c) = \pi_{s+u}(c)/\pi_s(c)$, and $u,v \in V$ are disjoint, then
    \begin{equation}
        \Cov_{s}(R_{s,u}, R_{s,v}) = \prod_{i:|u|_{G_i},|v|_{G_i} \text{ odd}} \left(\frac{1+\theta^{|\cV_i|}(-1)^{|s|_{G_i}}}{1-\theta^{|\cV_i|}(-1)^{|s|_{G_i}}}\right)^{{2}} -1
    \end{equation}
\end{lemma}
\begin{proof}
    Note that $G= G_1\oplus \cdots $. Hence, we have
    \begin{align}
    Z_s &= \sum_{c} e^{-\beta |\partial c +s|} \\
        &= \sum_{c} \sum_{\sigma \in V} 1\{\sigma = \partial c + s\} e^{-\beta|\sigma|}\\
        &\propto \sum_{\sigma}  \prod_{i} e^{-\beta |\sigma|_{P_i}} 1\{(-1)^{|\sigma|_{G_i} + |s|_{G_i}} =1\} \\
        &= \prod_{i} \sum_{\sigma \in V_i} e^{-\beta |\sigma|} \frac{1+(-1)^{|\sigma| +|s|_{G_i}}}{2} \\
        &\propto \prod_{i} (1 + \theta^{|\cV_i|} (-1)^{|s|_{G_i}}), \quad \theta = \tanh (\beta/2)
    \end{align}
    where $\propto$ hides any constant independent of $s$, and we used the fact that
    \begin{equation}
        \sum_{c} 1\{\sigma =\partial c + s\} = 2^{|\dim \ker \partial|} 1\{\sigma + s\in \im \partial\}
    \end{equation}
    and we note that an element is in $\im \partial$ if and only if its parity is $=0$ on each connected component $G_i$. 
    For the covariance, note that when $u,v$ are disjoint, the energies satisfy
    \begin{equation}
        E_{s+u+v}(c)- E_{s+v}(c) = E_{s+u}(c)- E_{s}(c)
    \end{equation}
    Hence, we have the \textit{cruical} formula
    \begin{equation}
        R_{s,u} R_{s,v} = \frac{Z_s Z_{s+u+v}}{Z_{s+u} Z_{s+v}} R_{s,u+v}
    \end{equation}
    Hence,
    \begin{equation}
        \Cov_{s}(R_{s,u}, R_{s,v}) = \frac{Z_s Z_{s+u+v}}{Z_{s+u} Z_{s+v}}-1
    \end{equation}
    Note that if either $|u|_{G_i},|v|_{G_i}$ is even, then the ratio in the product is $=1$, and thus only odd parities contribute. 
    The statement then follows.
\end{proof}
\begin{lemma}[Graph Gap]
    \label{lem:graph-gap}
    Let $G= E\to V$ denote the cell complex of a bounded degree graph, whose vertices $\cV$ can be covered by at most $h$ many disjoint simple paths. Let $\pi_{\beta}$ denote the Gibbs measure on $E$ with energy $c\mapsto |\partial c + s|$ for some fixed offset $s\in V$, and $\cL_{\beta}$ denote the Markov generator of the corresponding one-step heat bath process. Then, uniformly over the offset $s$,
    \begin{equation}
        \gap (-\cL_{\beta} ) = \Omega_{\beta}(1)
    \end{equation}
\end{lemma}

\begin{remark}[$Z$-Check Layers]
    \label{rem:z-check-layers}
    For each $z$-check layer, $\partial:Y_1(z) \to Y_0(z)$ is a graph differential of degree at most $2D$.
    Its vertices lie in a bounded number of subdivided coordinate rectangles (the curtains over the lines of $\lambda(z)$ and the planes of the base), and any two of these meet in at most a bounded number of grid lines.
    Covering the rectangles one at a time, the uncovered part of each is a union of a bounded number of grid rectangles, each of which has a Hamiltonian path.
    The vertices of $Y(z)$ therefore admit a cover by a bounded number of disjoint simple paths, and Lemma~\ref{lem:graph-gap} gives a gap $\Omega_\beta(1)$, uniformly in the offset.
\end{remark}
\begin{remark}[Qubit Layers]
    \label{rem:qubit-layers}
    Lemma \ref{lem:graph-gap} also applies to differentials $\partial:E\to V$ with column weight $\le 2$ and bounded row weight, provided the vertices admit a cover by a bounded number of disjoint simple paths in the graph obtained by deleting the edges of column weight one.
    Indeed, attach every edge $e$ with $|\partial e|=1$ to an auxiliary vertex $\infty$ that carries no energy, and take $\{\infty\}$ as an additional singleton in the path cover.
    The sum defining the partition function places no parity constraint on a component containing $\infty$, so in Lemma~\ref{lem:graph-part-and-cov} that component contributes a factor independent of the offset.
    It therefore enters neither the ratio $\max\bar\pi/\min\bar\pi$ nor any covariance $\fC_b(e,e')$, and the unbounded degree of $\infty$ never appears in the estimates of Lemma~\ref{lem:graph-gap}.
    For a qubit layer, $\partial:Q(q)\to Z(q)$ is of this form: the $Z$-checks of the rectangular surface-code patch form a grid graph with a Hamiltonian path, and the qubits on the rough boundary have column weight one.
    Hence the heat-bath process of each qubit layer has gap $\Omega_\beta(1)$, uniformly in the offset.
\end{remark}
\begin{proof}
    Let $P_1,...,P_h$ denote a simple path cover of $G$, i.e., the vertices $\cV_i = \cV(P_i)$ form a partition of vertices $\cV$ in $G$.
    By Lemma \ref{lem:gap-decomposition} and \ref{lem:path-gap}, we shall regarded edges in the simple path cover as \textit{fast} modes and all other edges as \textit{slow} modes.
    % In particular, we write $c= a\oplus b \in E$ to denote the decomposition so that 
    % \begin{equation}
    %     \label{eq:Ising-rewrite}
    %     |\partial c + s| = \frac{1}{2} \sum_{v\in \cV} (1 + (-1)^{s_v + \partial_v b+\partial_v a})
    % \end{equation}
    % where we note that $(-1)^{s_v}$ is the $\pm 1$ spin represation of $s_v$, and similarly for $a,b$.
    By Lemma \ref{lem:graph-part-and-cov}, we see that fast-mode-integrated distribution is
    \begin{equation}
        \bar{\pi}(b) \propto \prod_{i} (1 + \theta^{|\cV_i|} (-1)^{|\partial b+s|_{P_i}}), \quad \theta = \tanh (\beta/2)
        \label{eq:slow-distribution}
    \end{equation}
    where $\propto$ hides any constant independent of $b$.
    Note that 
    \begin{equation}
        \frac{\max \bar{\pi}(b)}{\min \bar{\pi}(b)} \le \prod_{i} \frac{1+\theta}{1-\theta} = e^{\beta h}
    \end{equation}
    and similarly a lower bound of $e^{-\beta h}$ can be obtained. 
    {A single edge flip changes at most two syndrome bits, so its microscopic rate and its conditional average satisfy}
    \begin{equation}
        \bar{q}(b,b^e) = \sum_a {\pi_b(a)}\,q(a\oplus b,a\oplus b^e) \ge {r_2,\qquad r_2=(1+e^{2\beta})^{-1}},
    \end{equation}
    where $b^e$ denotes flipping the (slow) edge $e$ in $b$.
    {The uniform heat bath flips each slow bit at rate $1/2$ and has gap one.} Lemmas~\ref{lem:uniform-distribution-gap} and~\ref{lem:compare-gaps} therefore give
    \begin{equation}
        \gap(-\bar{\cL}) \ge 2{r_2 e^{-2\beta h}}.
    \end{equation}
    By Lemma \ref{lem:path-gap}, we see that
    \begin{equation}
        \gap(-\cL_{b})\ge 1-\tanh \beta
    \end{equation}
    for any fixed $b$.
    {Since $\bar q\leq1$ and every microscopic slow flip has rate at least $r_2$, Lemma~\ref{lem:gap-decomposition} applies with $A=r_2^{-1}$.}
    Hence, the statement follows \textit{if we can show} the condition in Eq. \eqref{eq:cov-condition} holds, i.e.,
    \begin{equation}
        \sum_{e \text{ slow}} |\Cov_{b} (f,R_{b,e})|^2 \le C \Var_{b} f, \quad R_{b,e}(x) = \frac{\pi_{b^{e}}(a)}{\pi_b(a)}
    \end{equation}
    The remainder is thus dedicated to proving this condition.
    Let us consider the following linearized version for some function $g$ on slow modes $e$, since choosing the appropriate $g$ recovers the left-side of the desired equation.
    \begin{align}
        \sum_{e \text{ slow}} g(e) \Cov_{b} (f,R_{b,e}) &= \E_{\pi_b}\left((f-\E_{b} f) \sum_{e \text{ slow}} g(e) (R_{b,e} -1) \right) \\
        &\le \sqrt{\Var_{b} f} \sqrt{\bra g, \fC_b g\ket}, \quad \fC_b(e,e')\equiv \Cov_{b}(R_{b,e}, R_{b,e'})
    \end{align}
    Hence, our next goal is to upper bound the column weight of the covariance matrix; indeed, the statement follows if the right-side is upper bounded by $C \bra g,g\ket$ for some constant $C$.
    By Lemma \ref{lem:graph-part-and-cov}, if $e,e'$ do not share a vertex, then
    \begin{equation}
        \fC_b(e,e') =\prod_{i:|\partial e|_{P_i},|\partial e'|_{P_i} \text{ odd}} \left(\frac{1+\eta_i(b)}{1-\eta_i(b) }\right)^2 -1
    \end{equation}
    Note that there are at most 2 such paths.
    Also note that each term in the product is $\le e^{2\beta h}$. Hence, using $xy-1= x(y-1)+(x-1)$, we have
    \begin{align}
        {|}\fC_b(e,e'){|} &\le  \frac{4e^{2\beta h}}{(1-\theta)^2} \sum_{i:|\partial e|_{P_i} = |\partial e'|_{P_i} =1 } \theta^{|\cV_i|} \\
        \sum_{e':e'\not\sim e}  {|}\fC_b(e,e'){|} &\le \frac{4e^{2\beta h}}{(1-\theta)^2} \sum_{i:|\partial e|_{P_i} =1} \theta^{|\cV_i|} |\cV_i| \deg G \\
        &\le \frac{8 e^{2\beta h} \deg G}{(1-\theta)^3}, \quad v \theta^v \le \sum_{0}^{v-1} \theta^i \le \frac{1}{1-\theta}
    \end{align}
    Hence, using the fact that the degree of the graph is bounded, we see that the maximum row weight is given
    \begin{align}
        \sum_{e' \text{ slow}} |\fC_b(e,e')| &\le \sum_{e': e'\sim e} |\fC_b(e,e')| + \frac{8 e^{2\beta h} \deg G}{(1-\theta)^3} \\
        &\le 2 \deg G  \left( e^{8\beta} + \frac{4 e^{2\beta h}}{(1-\theta)^3}\right) = O_{\beta}(1)
    \end{align}
    where we used the fact that $R_{b,e} \le e^{4\beta}$.
    By symmetry, its column weight is also bounded, and thus the statement follows.
\end{proof}

\subsection{Layer Code Gap}
\begin{lemma}[$X$-Check Layer Gap]
    \label{lem:x-check-layer-gap}
    Consider a fixed $x$-check layer $Y^{\bullet}(x)$.
    Let $\pi_{\beta}$ be the Gibbs measure over $Y^1(x)$ with energy $E:Y^1(x) \to \R$ defined as $c\mapsto |\delta^x c + s|$ for some fixed $s\in Y^2(x)$.
    Then, uniformly over $s$,
    \begin{equation}
        \gap (-\cL_{\beta}) = \Omega_{\beta}(1)
    \end{equation}
    where $\cL_{\beta}$ generates the one-step heat bath process of $\pi_{\beta}$.
\end{lemma}
\begin{proof}
    Since the $x$-check is fixed, we shall omit the $x$ dependence for simplicty. Let $Y_{\rm c}$ denote the coarse version with coarse faces $f_{\rm c}$ and coarses edges $e_{\rm c}$
    Given a 1-cochain $a\in Y^1$, we see that it can be decomposed into edges on the \textit{interiors} of coarse faces $a$ and \textit{boundary} edges $b$ so that $c= a \oplus b$ and
    \begin{equation}
        \delta c = \bigoplus_{f_{\rm c}}\delta^{f_{\rm c}} a^{f_{\rm c}} + \delta b
    \end{equation}
    where $\delta^{f_{\rm c}}$ is that restricted to the coarse face and similarly for $a|^{f_{\rm c}}$.
    In this case, we see that the state space $Y^1 = Y^{1,\circ} \oplus Y^{1,\partial}$ into boundary and interior components so that interior edges are treated as fast modes, while boundary edges are slow modes as in Definition \ref{def:product-state-space}, i.e.,
    \begin{equation}
        Y^1 = \bigsqcup_{b\in Y^{1,\partial}} b\oplus Y^{1,\circ}
    \end{equation}
    By Lemma \ref{lem:graph-part-and-cov}, the marginal distributon 
    \begin{equation}
        \bar{\pi}(b) \propto \prod_{f_{\rm c}} (1 + \theta^{|\cY^2(f_{\rm c})|} (-1)^{|\delta b+s|^{f_{\rm c}}})
    \end{equation}
    where $\propto$ hides factors independent of $b$.
    Note that 
    \begin{equation}
        \frac{\max \bar{\pi}}{\min \bar{\pi}} \le \prod_{f_{\rm c}} \frac{1+\theta}{1-\theta} \le e^{\beta |\cY^2_{\rm c}|}
    \end{equation}
    Hence, $\bar{\pi}(b)$ relative the uniform measure on $b$ satisfies Lemma \ref{lem:compare-gaps}. 
    Indeed, since the transition rate is given by the one-step heat bath process, we note that if $b,b'$ are distinct, then the inter-block transition rate is nonzero only if they differ by a single edge, so that $b' =b + e$ for some edge $e$ and given by
    \begin{equation}
        \bar{q}(b,b') = \sum_c {\pi_b(c)}\,q(b\oplus c,b'\oplus c).
    \end{equation}
    {Let $J$ be the maximum number of incident faces at a slow edge, bounded independently of the subdivision size. Each slow flip has rate at least $r_J=(1+e^{\beta J})^{-1}$, hence}
    \begin{equation}
        \bar q(b,b')\ge {r_J}.
    \end{equation}
    Hence, by Lemma \ref{lem:compare-gaps}, we see that 
    \begin{equation}
        \gap(-\bar{\cL})\ge 2{r_J e^{-2\beta|\cY_{\rm c}^2|}}=\Omega_\beta(1).
    \end{equation}
    Conditional on $b$, the heat-bath dynamics on the interior edges $a$ of a coarse face $f_{\rm c}$ has energy
    $E^{f_{\rm c}}(a;b)=|\delta^{f_{\rm c}}(a|^{f_{\rm c}})+o|$, where $o=(\delta b+s)|^{f_{\rm c}}$.
    By planar duality, we see that $Y^1(f_{\rm c}) \to Y^2(f_{\rm c})$ is a graph differential. 
    Such a rectangular graph has bounded degree $\le 4$ and a Hamiltonian path.
    Hence, by Lemma \ref{lem:graph-gap}, we see that the block-restricted gap is 
    \begin{equation}
        \gap (-\cL_{b}) =\Omega_\beta (1)
    \end{equation}
    uniformly over $b$.
    {Since $\bar q\leq1$, we may take $A=r_J^{-1}$ in Lemma~\ref{lem:gap-decomposition}.}
    It remains to verify Eq.~\eqref{eq:cov-condition}.
    As in the proof of Lemma~\ref{lem:graph-gap}, it suffices to bound the row sums of the covariance matrix $\fC_b(e,e')=\Cov_b(R_{b,e},R_{b,e'})$ over slow edges, uniformly in $b$; since $\bar q\leq 1$, the weights $\bar q$ in Eq.~\eqref{eq:cov-condition} only help.
    Conditional on $b$, the fast configuration is a product over coarse faces, and each factor is the Gibbs measure of a connected dual graph whose vertices are the $m(f_{\rm c})$ unit faces of $f_{\rm c}$.
    A slow edge $e$ changes the offset only on the unit faces incident to it, at most one in each of at most $J$ coarse faces.
    If $e$ and $e'$ share no unit face, Lemma~\ref{lem:graph-part-and-cov} gives
    \begin{equation}
        1+\fC_b(e,e')=\prod_{f_{\rm c}\ni e,e'}\left(\frac{1+\eta_{f_{\rm c}}(b)}{1-\eta_{f_{\rm c}}(b)}\right)^{2},\qquad \eta_{f_{\rm c}}(b)=(-1)^{|o_{f_{\rm c}}|}\theta^{m(f_{\rm c})},
    \end{equation}
    where $o_{f_{\rm c}}$ is the restriction of $\delta b+s$ to $f_{\rm c}$ and the product runs over coarse faces incident to both edges.
    Each factor lies in $[(\tfrac{1-\theta}{1+\theta})^2,(\tfrac{1+\theta}{1-\theta})^2]$ and differs from $1$ by at most $4\theta^{m(f_{\rm c})}/(1-\theta)^2$, so $|\fC_b(e,e')|\leq c_\beta\sum_{f_{\rm c}\ni e,e'}\theta^{m(f_{\rm c})}$ for a constant $c_\beta$ depending only on $\beta$ and $J$.
    A coarse face of $m$ unit faces has at most $2m+2$ unit edges on its boundary, so
    \begin{equation}
        \sum_{e'}|\fC_b(e,e')|\leq c_\beta J\,\sup_{m\geq1}(2m+2)\theta^{m}+J'e^{4\beta J}=O_\beta(1),
    \end{equation}
    where the last term accounts for the at most $J'$ slow edges that share a unit face with $e$, for which $|\fC_b(e,e')|\le\max R_{b,e}R_{b,e'}\le e^{4\beta J}$.
    By symmetry the column sums obey the same bound, and the statement follows.
\end{proof}

\begin{theorem}[Layer Code Gap]
    \label{thm:layer-code-gap}
    Let $\pi_{\beta}$ denote the Gibbs measure of the $D$-dimensional Layer Codes in Definition \ref{def:layer-code} with the conventional energy $=|\delta e|$.
    Then at a fixed inverse temperature $\beta$, the spectral gap of the induced heat bath process $\cL_{\beta}$ is given by
    \begin{equation}
        \gap (-\cL_{\beta}) =\Omega_{\beta} (1)
    \end{equation}
    In particular, the self-correction memory time is bounded by the mixing time $=O(N)$.
\end{theorem}

\begin{remark}[3D Dense Layer Code \cite{gu2026layer,williamson2025partial}]
    Theorem \ref{thm:layer-code-gap} also applies to the 3D Layer Codes for random CSS inputs, which we refer as \textit{dense} 3D Layer Codes, so that they are not self-correcting.
    Indeed, the input weights $\fw,\fd$ are only used in Lemma \ref{lem:x-check-layer-gap} implicitly so that each check layer is the union of bounded number of coarse planes.
    However, for 3D dense Layer Codes, each check layer is the cellulation of a single coarse plane and thus $\fw,\fd$ do not enter the argument.
\end{remark}

\begingroup
\begin{remark}[Subdivision codes \cite{lin2023geometrically}]
    \label{rem:subdivision-gap}
    The proof of Theorem~\ref{thm:layer-code-gap} applies to subdivision codes in fixed $D\ge3$. In each CSS sector, take coarse-square interiors and open coarse edges ending at its checks as fast qubits. Both syndrome endpoints of a welded edge qubit lie on the shared edge, giving one fast component per coarse check with the path cover of Lemma~\ref{lem:graph-gap}.
\end{remark}
\endgroup

\begin{proof}
    Similar to the proof of Lemma \ref{lem:graph-gap} and \ref{lem:x-check-layer-gap}, the motivation is to utilize the decomposition in Lemma \ref{lem:gap-decomposition} in an inductive manner; treat $Z$ layers as fast states, and $QX$ as slow states to obtain the overall gap, while we treat $Q$ layers as fast states and $X$ as slow states to obtain the gap for $QX$.
    Indeed, let us first only consider a Gibbs distribution $\pi^{XQ}$ on the $X$-check and qubit layers, i.e., $e^{XQ} = e^X \oplus e^Q$, with energy 
    \begin{equation}
        E^{XQ}(e^{XQ})=|\delta^X e^X| + |\delta^Q e^Q + g^{QX} e^X|
    \end{equation}
    Note that treating $e^Q$ as fast modes and $e^X$ as slow modes, we see that the marginal distribution $\bar{\pi}^{XQ}(e^X)$ is exactly equal the Gibbs measure $=\pi^X(e^X)$ with energy $|\delta^X e^X|$, since the qubit layers has trivial syndrome homology, i.e., $\im \delta^q = Z(q)$ for every qubit $q$.
    By Lemma \ref{lem:x-check-layer-gap}, we see that the associated heat bath process $\cL^X_{\beta}$ of $\pi^X$ has gap 
    \begin{equation}
        \gap(-\cL^X_\beta)=\Omega_\beta(1).
    \end{equation}
    If a slow flip touches at most $J_{XQ}$ checks, its microscopic and averaged rates are at least $r_{XQ}=(1+e^{\beta J_{XQ}})^{-1}$.
    Since the heat bath process has transition rate $\le 1$, by Lemma \ref{lem:compare-gaps}, we see that 
    \begin{equation}
        \gap(-\bar{\cL}^{QX}_\beta)\ge r_{XQ}\gap(-\cL^X_\beta)=\Omega_\beta(1).
    \end{equation}
    By Remark \ref{rem:qubit-layers}, we see that the fast modes $e^{Q}$ have lower bounded spectral gap, uniformly over the slow modes $e^{X}$, i.e.,
    \begin{equation}
        \gap (-\cL^{QX}_{\beta,e^{X}}) = \Omega_{\beta}(1)
    \end{equation}
    We may take $A=r_{XQ}^{-1}$ in Lemma~\ref{lem:gap-decomposition}.
    For Eq.~\eqref{eq:cov-condition}, note that conditional on $e^X$ the fast configuration is a product over qubit layers, and each factor has energy $|\delta^q e^q+o^q|$ with offset $o^q=g^{qX}e^X$.
    Since $\delta^q:Q(q)\to Z(q)$ is surjective, the partition function of each factor does not depend on the offset.
    Hence, if two slow flips change the offsets on disjoint sets of $Z(q)$ checks, the identity in the proof of Lemma~\ref{lem:graph-part-and-cov} gives $\fC_b(e,e')=0$.
    Each slow flip changes a bounded number of offset bits, and each offset bit is changed by a bounded number of slow flips, so each row of $\fC_b$ has a bounded number of nonzero entries, each at most $e^{4\beta J_{XQ}}$, and Eq.~\eqref{eq:cov-condition} holds with $C=O_\beta(1)$.
    Hence, the restricted heat bath process has constant lower bound on the gap, i.e.,
    \begin{equation}
        \gap (-\cL^{QX}_{\beta} ) = \Omega_{\beta}(1)
    \end{equation}
    Let us now treat the entire Layer Code, i.e., consider the Gibbs measure $\pi_{\beta}$ on $e = e^{XQ} \oplus e^{Z}$ with energy $|\delta e|$.
    By Lemma \ref{lem:gap-decomposition}, we shall treat $e^{XQ}$ as slow modes and $e^{Z}$ as fast modes.
    By Lemma \ref{lem:graph-gap}, we see that the fast mode $e^{Z}$ has a constant lower bound on the gap, i.e.,
    \begin{equation}
        \gap (-\cL_{\beta, e^{QX}}) =\Omega_{\beta}(1)
    \end{equation}
    uniformly over slow states $e^{QX}$.
    Note that, similar to the proof of Lemma \ref{lem:graph-gap}, the marginal distribution $\bar{\pi}(e^{QX})$ is given by
    \begin{equation}
        \bar{\pi}(e^{QX}) \propto \pi^{QX}(e^{QX}) \underbrace{\prod_{z} (1+\theta^{|\cY^0(z)|} (-1)^{|p^{zX} e^X + g^{zQ} e^Q|})}_{w(e^{XQ})}, \quad \theta = \tanh (\beta/2) 
    \end{equation}
    Hence, we can apply Lemma \ref{lem:compare-gaps} by considering
    \begin{align}
        \frac{\bar{\pi}(e^{QX})}{\pi^{QX}(e^{QX})} &= \frac{w(e^{XQ})}{\E_{\pi^{QX}} w} \\
        &\le \frac{\max w}{\min w} \\
        &\le \prod_{z \in \cZ} \frac{1+\theta^{|\cY^0(z)|}}{1-\theta^{|\cY^0(z)|}} \\
        &\le \exp\left(\frac{2|\cZ|}{\theta^{-cL^2}-1}\right) = O_{\beta}(1)
    \end{align}
    where used the fact that check layers has $\ge cL^2$ vertices and $|\cZ| = O(L^{D-2})$.
    Every slow flip has rate bounded below uniformly in $L$ by bounded output degree. Together with the bounds on $w$, Lemma~\ref{lem:compare-gaps} therefore gives 
    \begin{equation}
        \gap (-\bar{\cL}_{\beta}) =\Omega_{\beta}(1)
    \end{equation}
    It remains to verify Eq.~\eqref{eq:cov-condition}.
    Conditional on $e^{XQ}$, the fast configuration is a product over $z$-layers, and each factor is the Gibbs measure of the connected graph $Y_1(z)\to Y_0(z)$ with offset $p^{zX}e^X+g^{zQ}e^Q$.
    A slow flip changes this offset at a bounded number of vertices, in a bounded number of $z$-layers.
    If two slow flips change disjoint sets of offset vertices, Lemma~\ref{lem:graph-part-and-cov} applied to each $z$-layer gives, exactly as in the proof of Lemma~\ref{lem:x-check-layer-gap},
    \begin{equation}
        |\fC_b(e,e')|\leq c_\beta\sum_{z}\theta^{|\cY^0(z)|}\,1\{e,e'\text{ both change the parity of }z\}.
    \end{equation}
    A $z$-layer with $m$ vertices is touched by at most $c'm$ slow flips, since the output code has bounded degree, so each row sum of $|\fC_b|$ is at most $O_\beta(\sup_{m\geq1}m\theta^m)$ plus a bounded number of terms of size at most $e^{O(\beta)}$ from flips with overlapping offsets.
    Thus Eq.~\eqref{eq:cov-condition} holds with $C=O_\beta(1)$, and every slow flip has rate at least $r=(1+e^{\beta J_{\rm out}})^{-1}$, where $J_{\rm out}$ bounds the number of physical checks incident to a qubit, so we may take $A=O_\beta(1)$.
    Hence, by Lemma \ref{lem:gap-decomposition}, the gap lower bound follows.
    The mixing time then follows from Lemma \ref{lem:mixing} and Remark \ref{rem:Gibbs-mixing}.
\end{proof}
% \input{intro}
% % \input{overview}
% \input{prelim}
% \input{SS-to-SC}
% \input{level}
% \input{RG}
% \input{run-failure}
% \input{enhance}
% \input{repair}

\clearpage
\appendix
\section{Qubit Placement}
\label{sec:construct-algo}

% \subsection{Existence and Intuition}
% \label{sec:exist}

As in Theorem \ref{thm:congestion}, our goal is to find bijective $\alpha:\cQ \to [L]^{\fD}$ which controls the edge congestion of an arbitrary line $\ell$ relative to checks.
To obtain an educated guess on this possibility (e.g., why should the edge congestion be $O(L)$), one may first try to consider a uniformly random bijection $\alpha$ and compute its expected edge congestion.
Since the checks are bounded in weight, this is equivalent to considering a map $\alpha:\cQ \to [L]^{\fD}$ where each qubit is mapped randomly and indepedently of other qubits, in the following sense.

\begin{lemma}[Bijective vs. iid]
    \label{lem:bij-vs-iid}
    Let $E$ be an event that depends on $\alpha(q)$ over $q\in \cE \subseteq \cQ$ where $|\cE|$ is bounded. Then
    \begin{equation}
        \Pr_{\alpha \sim \text{bij}}[E] = \Pr_{\alpha\sim \text{iid}}[E|\text{ no collision in } \cE]
    \end{equation}
    where $\alpha \sim \text{bij}$ treats $\alpha$ as a random variable uniformly chosen among bijective maps, and $\alpha \sim \text{iid}$ is such that $\alpha(q),q\in \cQ$ are iid, where each qubit is uniformly and independently chosen in $[L]^{\fD}$.
\end{lemma}
\begin{proof}
    Without loss of generality, consider any injective map $f:\cE \to [L]^{\fD}$. Let $n=L^{\fD}$. Then it's clear that
    \begin{equation}
        \Pr_{\alpha \sim \text{bij}}[\alpha|_{\cE} = f] = \frac{(n-|\cE|)!}{n!}
    \end{equation}
    Also note that
    \begin{align}
        \Pr_{\alpha\sim \text{iid}}[\alpha|_{\cE} = f|\text{ no collision in } \cE] &= \frac{\Pr_{\alpha\sim \text{iid}}[\alpha|_{\cE} = f]}{\Pr_{\alpha\sim \text{iid}}[\text{no collision in } \cE]} \\
        &= \frac{1}{n^{|\cE|}} \left(\left(1-\frac{1}{n}\right)\left(1-\frac{2}{n}\right)\cdots \left(1-\frac{|\cE|-1}{n}\right)\right)^{-1}
    \end{align}
    Hence, the two are equal.
    Since the statement holds for all injective $f$, the statement holds.
\end{proof}

By Lemma \ref{lem:bij-vs-iid}, and max check weight $\fw=O(1)$,
\begin{align}
    \Pr_{\alpha \sim \text{bij}} [\ell \text{ congests } s] &\le \Pr_{\alpha \sim \text{iid}} [\ell \text{ congests } s] (1+O(L^{-\fD}))\\
    \label{eq:expect}
    \E_{\alpha\sim \text{bij}} \left[\sum_{s\in \cS} 1\{\ell \text{ congests } s\}\right] &=O(L)
\end{align}
% The same estimate for higher-dimensional coordinate spaces motivates the inductive invariant below.
% The deterministic construction below uses a structured family of bijections and exponential-moment bounds, following the conditional-expectation method of \cite{raghavan1988probabilistic}.

\begin{lemma}[Existence]
    \label{lem:exist}
    For $\fD\geq2$ and every $L$, there exists a bijection $\alpha:\cQ\to[L]^{\fD}$ such that every line edge-congests at most $B$ checks, with $B$ as in Theorem~\ref{thm:congestion}.
\end{lemma}
\begin{proof}
    Choose a uniformly random bijection $\alpha$, and let $N_\ell$ count the checks congesting a fixed line $\ell$.
    Each check intersects at most $\fw\fd$ checks, including itself, so $N_\ell\geq\fw\fd t$ implies that $t$ congesting checks have pairwise disjoint supports.
    For any fixed such collection, iid placement gives joint congestion probability at most $(\fw/L)^{(\fD-1)t}$: each check must attain all pinned coordinates, and both distinct coordinates and disjoint supports are independent.
    Writing $n=L^{\fD}$ and $u\leq\fw t$ for the number of qubits in these supports, conditioning on no collisions gives
    \begin{equation}
        \Pr_{\mathrm{bij}}[\text{all }t\text{ checks congest }\ell]
        \leq \frac{n^u}{(n)_u}\left(\frac{\fw}{L}\right)^{(\fD-1)t}
        \leq e^{\fw^2t^2/n}\left(\frac{\fw}{L}\right)^{(\fD-1)t},
    \end{equation}
    where $(n)_u=n(n-1)\cdots(n-u+1)$ and the last inequality holds for $u\leq n/2$.
    There are at most $\fd n$ nonempty checks, so a union bound over disjoint collections yields
    \begin{equation}
        \Pr[N_\ell\geq\fw\fd t]
        \leq \binom{\fd n}{t}e^{\fw^2t^2/n}
            \left(\frac{\fw}{L}\right)^{(\fD-1)t}
        \leq e^{\fw^2t^2/n}
            \left(\frac{e\fd\fw^{\fD-1}L}{t}\right)^t.
    \end{equation}
    Take $t=\lceil AL\rceil$ with fixed $A>2e\fd\fw^{\fD-1}$.
    For sufficiently large $L$, $\fw t\leq n/2$; since $\fD\geq2$, the prefactor is bounded and the final factor is at most $2^{-t}$.
    A union bound over the $\fD L^{\fD-1}$ lines therefore bounds the probability of any violation by $e^{-\Omega(L)}<1$.
    Thus a suitable bijection exists with $B=O(L)$; increasing the constant handles the finitely many smaller $L$.
\end{proof}

\section{$O(N)$ SDR}
\label{sec:SDR-algo}

In the section, we construct the SDR $\iota,\pi,\phi$ in Theorem \ref{thm:level-map} in linear $O(n(\Theta))=O(L^D)$ time.
Since the SDR $\iota,\pi,\phi$ follows from the homological perturbation lemma \cite{balasubramanian2026passive}, the first step is to construct the SDR $\iota_0,\pi_0,\phi_0$ for individual check and qubit layers; the full $\iota,\pi,\phi$ derives from $\iota_0,\pi_0,\phi_0$ by considering the maps $g^{qx},g^{zq},p^{zx}$ in Definition \ref{def:gluing} and \ref{def:defect} as perturbations.

\subsection{Check Layer}

Note that the check layers $Y(s)$ for check $s\in \cS$ are the fine unit grid cellulation of the coarse versions, while $\bar{Y}(s)$ are the natural extensions in Definition \ref{def:extended-layer-code}. so that $\bar{Y}(s)$ are (chain) contractible (at degree 0).
Hence, the \textit{goal} is to construct an SDR $H_0(Y(s))\to \bar{Y}_{\bullet}(s)$ (and, by transpose, an SDR for $H^0(Y(s))\to \bar{Y}^{\bullet}(s)$).
To do so, we expect $\Lambda_{\rm c} (s) \to Y_{\rm c}(s) \to Y(s)$ to form SDR, an thus we can \textit{retract} elements of the finer complex to the coarse 2-skeleton; this retraction is the basis of our linear time decoder.

\begin{theorem}[Check Layer SDR]
    \label{thm:check-layer-SDR}
    The following forms a sequence of SDR
    \begin{equation}
        H_{\bullet}(\Lambda_{\rm c}(s))\to \Lambda_{\rm c}(s) \to \Lambda(s)\cong \Lambda(s) \otimes \omega(s) \to Y(s)
    \end{equation}
    Moreover, the associated $\iota,\pi,\phi$ for the composed SDR $H_{\bullet}(\Lambda_{\rm c}(s))\to Y(s)$ can run in $O(L^2)$, and $\iota$ at degree 0 maps $\F_2$ to a fixed \textit{root} (coarse) vertex in the base of $Y(s)$, while $\pi$ at degree 0 computes the parity.
\end{theorem}

\begin{proof}
    Follows from Lemma \ref{lem:coarse-SDR}-\ref{lem:curtain-SDR}.
\end{proof}

\begin{remark}[Rearrange]
    \label{rem:rearrange}
    Note that by slight rearrangement, we have
    \begin{equation}
    \begin{tikzpicture}[baseline]
    \matrix(a)[matrix of math nodes, nodes in empty cells, nodes={minimum size=25pt},
    row sep=2em, column sep=3em,
    text height=1.25ex, text depth=0.25ex]
    {H_2(\Lambda_{\rm c}) & 0  & H_0(\Lambda_{\rm c})  \\
     Y_2 & Y_1  & Y_0 \\};
    \path[-left to,font=\scriptsize,transform canvas={yshift=0.2ex}]
    (a-1-1) edge (a-1-2)
    (a-1-2) edge (a-1-3)
    (a-2-1) edge (a-2-2)
    (a-2-2) edge (a-2-3);
    \path[left to-,font=\scriptsize,transform canvas={yshift=-0.2ex}]
    (a-2-1) edge node[below]{$\phi$} (a-2-2)
    (a-2-2) edge node[below]{$\phi$} (a-2-3);
    \path[-left to,font=\scriptsize,transform canvas={xshift=0.2ex}]
    (a-1-1) edge node[right]{$\iota$} (a-2-1)
    (a-1-2) edge node[right]{$0$} (a-2-2)
    (a-1-3) edge node[right]{$\iota$} (a-2-3);
    \path[left to-,font=\scriptsize,transform canvas={xshift=-0.2ex}]
    (a-1-1) edge node[left]{$\pi$} (a-2-1)
    (a-1-2) edge node[left]{$0$} (a-2-2)
    (a-1-3) edge node[left]{$\pi$} (a-2-3);
    \end{tikzpicture}
    =
    \begin{tikzpicture}[baseline]
    \matrix(a)[matrix of math nodes, nodes in empty cells, nodes={minimum size=25pt},
    row sep=2em, column sep=3em,
    text height=1.25ex, text depth=0.25ex]
    {& 0 & 0  & H_0(\Lambda_{\rm c})  \\
     H_2(\Lambda_{\rm c}) & Y_2 & Y_1  & Y_0 \\};
    \path[-left to,font=\scriptsize,transform canvas={yshift=0.2ex}]
    (a-1-2) edge (a-1-3)
    (a-1-3) edge (a-1-4)
    (a-2-1) edge node[above]{$\iota$} (a-2-2)
    (a-2-2) edge (a-2-3)
    (a-2-3) edge (a-2-4);
    \path[left to-,font=\scriptsize,transform canvas={yshift=-0.2ex}]
    (a-2-1) edge node[below]{$\pi$} (a-2-2)
    (a-2-2) edge node[below]{$\phi$} (a-2-3)
    (a-2-3) edge node[below]{$\phi$} (a-2-4);
    \path[-left to,font=\scriptsize,transform canvas={xshift=0.2ex}]
    (a-1-2) edge node[right]{$0$} (a-2-2)
    (a-1-3) edge node[right]{$0$} (a-2-3)
    (a-1-4) edge node[right]{$\iota$} (a-2-4);
    \path[left to-,font=\scriptsize,transform canvas={xshift=-0.2ex}]
    (a-1-2) edge node[left]{$0$} (a-2-2)
    (a-1-3) edge node[left]{$0$} (a-2-3)
    (a-1-4) edge node[left]{$\pi$} (a-2-4);
    \end{tikzpicture}
    \end{equation}
    And thus warrants our extension of $Y\to \bar{Y}$ in Definition \ref{def:extended-layer-code}.
\end{remark}
\begin{figure}[t]
    \centering
    \includegraphics[width=\linewidth]{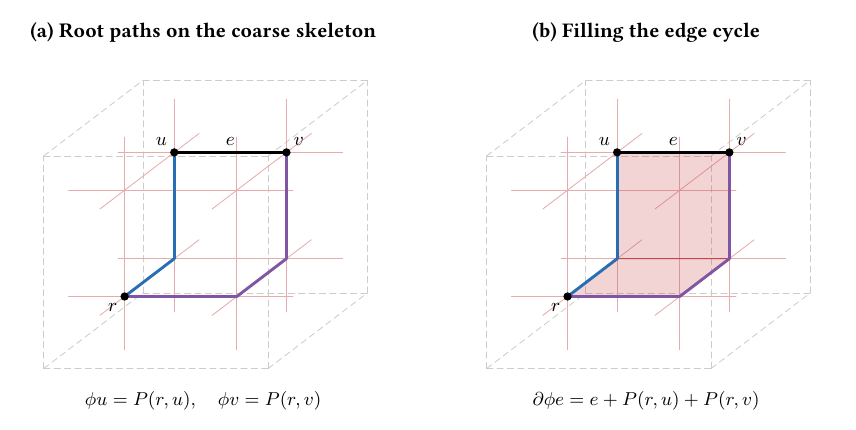}
    \caption{Coarse SDR for a $D=5$ embedding, shown in the three qubit-grid coordinates. The example has $\alpha_h(s)=\{2,4\}\subseteq[5]$ in each coordinate; faint red lines extend to the grid boundary. (a) Blue and purple paths join the root $r$ to the endpoints of $e$. (b) The two translucent red rectangles form $\phi e$, whose boundary is $e+P(r,u)+P(r,v)$. Only the relevant filling faces are shown.}
    \label{fig:coarse-sdr-5D}
\end{figure}

\begin{lemma}[Coarse SDR]
    \label{lem:coarse-SDR}
    The following forms an SDR
    \begin{equation}
        H_{\bullet}(\Lambda_{\rm c}(s))\to \Lambda_{\rm c}(s)
    \end{equation}
    In particular, the associated $\iota,\pi,\phi$ can run in $O(1)$ time.
    More specifically, $\iota$ at degree 0 maps $\F_2$ to a fixed \textit{root} coarse vertex, while $\pi$ at degree 0 computes the parity of coarse vertices.
\end{lemma}
\begin{proof}
    See Fig.~\ref{fig:coarse-sdr-5D} for an example. 
    Let's consider $H_{\bullet}(\Lambda_{\rm c}(s))\to \Lambda_{\rm c}(s)$, described by the following diagram
    \begin{equation}
    \begin{tikzpicture}[baseline]
    \matrix(a)[matrix of math nodes, nodes in empty cells, nodes={minimum size=25pt},
    row sep=2em, column sep=3em,
    text height=1.25ex, text depth=0.25ex]
    {H_2(\Lambda_{\rm c}(s)) & 0  & H_0(\Lambda_{\rm c}(s))  \\
     \Lambda_{\rm c,2}(s) & \Lambda_{\rm c,1}(s)  & \Lambda_{\rm c,0}(s) \\};
    \path[-left to,font=\scriptsize,transform canvas={yshift=0.2ex}]
    (a-1-1) edge (a-1-2)
    (a-1-2) edge (a-1-3)
    (a-2-1) edge (a-2-2)
    (a-2-2) edge (a-2-3);
    \path[left to-,font=\scriptsize,transform canvas={yshift=-0.2ex}]
    (a-2-1) edge node[below]{$\phi$} (a-2-2)
    (a-2-2) edge node[below]{$\phi$} (a-2-3);
    \path[-left to,font=\scriptsize,transform canvas={xshift=0.2ex}]
    (a-1-1) edge node[right]{$\iota$} (a-2-1)
    (a-1-2) edge node[right]{$0$} (a-2-2)
    (a-1-3) edge node[right]{$\iota$} (a-2-3);
    \path[left to-,font=\scriptsize,transform canvas={xshift=-0.2ex}]
    (a-1-1) edge node[left]{$\pi$} (a-2-1)
    (a-1-2) edge node[left]{$0$} (a-2-2)
    (a-1-3) edge node[left]{$\pi$} (a-2-3);
    \end{tikzpicture}
    \end{equation}
    where $\iota,\pi,\phi$ will be determined in a natural order.
    First define the inclusion map of 0 chains $\iota:H_0(\Lambda_{\rm c}(s))\to \Lambda_{\rm c,0}(s)$ to map $\F_2$ to a fixed \textit{root} vertex $r\in \Lambda_{\rm c,0}(s)$ in the coarse hull, while $\pi:\Lambda_{\rm c,0}(s)\to H_0(\Lambda_{\rm c}(s))$ denotes the parity computation.
    To define $\phi:\Lambda_{\rm c,0}(s)\to \Lambda_{\rm c,1}(s)$, let us consider requiring $\iota\pi = \mathrm{id} + \partial\phi$. Then we require that for any vertex $u$,
    \begin{equation}
        \partial \phi u = r+ u
    \end{equation}
    Hence, this \textit{motivates} defining $\phi$ as a path from root $r$ to $u$.
    Let $P(u,v)$ denote the Cartesian path in the coarse hull from vertices $u\to v$ by traversing along coordinate 1 ($u_1\to v_1$), then coordinate 2, and so on, and let $\phi$ be defined as the linear extension of $\phi u =P(r,u)$ for any vertex of the hull.
    Next, to define $\phi:\Lambda_{\rm c,1}(s)\to \Lambda_{\rm c,2}(s)$, let us consider requiring $\iota\pi = \mathrm{id} + \partial\phi + \phi\partial$. Then we require that for any edge $e=uv$ of the hull,
    \begin{equation}
        \partial \phi e = e + P(r,u) + P(r,v)
    \end{equation}
    Hence, this \textit{motivates} defining $\phi$ as a chain (collection) of rectangles with boundary $e$ and $P(r,u)$ and $P(r,v)$.
    Indeed, let $R(r,e)$ be the collection of rectangular planes constructed as follows.
    Let $e=uv$ denote a coarse edge parallel to the $j$ axis so that it has fixed coordinates $w_h=u_h=v_h$ for all $h\ne j$ and thus can be concisely denoted as
    \begin{equation}
        e= \prod_{h\ne j} w_h \times u_jv_j
    \end{equation}
    where $u_jv_j$ is the segment in $\Z$ with end $u_j,v_j$. Factors are indexed by coordinate.
    For every $k> j$, add the following rectangular plane to the collection
    \begin{equation}
        \prod_{j\ne h< k} w_h \times u_jv_j\times  r_k w_k\times \prod_{h> k} r_h
    \end{equation}
    Then we see that
    \begin{align}
        \partial R(r,e) &= \sum_{k>j} \sum_{w=u,v} \left(\prod_{h<k} w_h\times r_kw_k \times \prod_{h>k} r_h\right) \\
        &\quad + \sum_{k>j}\left(\prod_{j\ne h \le k} w_h \times u_j v_j \times \prod_{h>k} r_h + \prod_{j\ne h < k} w_h \times u_j v_j \times \prod_{h\ge k} r_h \right) \\
        &= \sum_{k>j} \sum_{w=u,v} \left(\prod_{h<k} w_h\times r_kw_k \times \prod_{h>k} r_h\right)+ \prod_{h<j} w_h \times u_j v_j \times \prod_{h>j} r_h + e \\
        &= P(r,u) + P(r,v) + e
    \end{align}
    Hence, define $\phi$ via the linear extension of $\phi e= R(r,e)$ for all coarse edges of the hull.
    For an exterior vertex $u$, project to the hull as in Lemma~\ref{lem:homology} and set $\phi u=P(r,\bar u)+P(\bar u,u)$. For $e=uv$, project coordinates in reverse order and sum the swept strips with $R(r,\bar e)$, taking collapsed cells as zero. Pinned coordinates stay fixed, so each strip lies in a check plane. Intermediate edges cancel, giving $\partial\phi e=e+\phi u+\phi v$.
    Finally, note that $H_2(\Lambda_{\rm c}(s)) =\ker \partial$ and thus not modulo anything. Hence, the inclusion map $\iota$ at degree 2 can simply be the inclusion of face cycles, while the projection $\pi$ at degree 2 is defined as
    \begin{equation}
        \pi f= f+\phi \partial f
    \end{equation}
    Then it's easy to check that $\im \pi \subseteq H_2(\Lambda_{\rm c}(s)) =\ker \partial$.
    Each edge of $\phi u$ stays fixed until it collapses along its own axis, so its filling vanishes and $\phi^2=0$. The edge identity gives $\pi\phi=0$, and $\phi r=0$ gives $\phi\iota=0$. Thus $\iota,\pi,\phi$ form an SDR.
    The mappings $\iota,\pi,\phi$ can be computed in $O(1)$ time since the cells are coarse, i.e., independent of $L$.
\end{proof}

\begin{figure}[t]
    \centering
    \includegraphics[width=\linewidth]{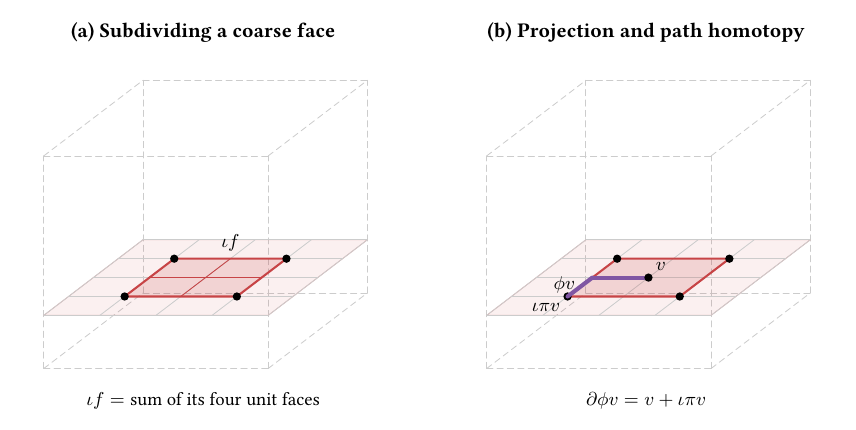}
    \caption{Subdivision SDR for a $D=5$ embedding. One coordinate plane of the extended 2-skeleton is shown inside the three-dimensional qubit grid; the other planes are suppressed. (a) A coarse face maps under $\iota$ to the sum of its four unit faces. Black dots mark its coarse corners. (b) A fine vertex $v$ projects to its coordinatewise coarse floor; the purple path $\phi v$ joins $\iota\pi v$ to $v$.}
    \label{fig:subdivision-sdr-5D}
\end{figure}

\begin{lemma}[Subdivision SDR]
    \label{lem:subdivision-SDR}
    The following forms an SDR
    \begin{equation}
        \Lambda_{\rm c}(s) \to \Lambda(s)
    \end{equation}
    In particular, the associated $\iota,\pi,\phi$ can run in $O(|\Lambda(s)|)=O(L^2)$ time.
    More specifically, $\iota$ at degree 0 maps any coarse vertices to the same vertex in its subdivision, while $\pi$ at degree 0 maps any fine vertex to its \textit{floor} (closest lower-left) coarse vertex.
\end{lemma}
\begin{proof}
    See Fig.~\ref{fig:subdivision-sdr-5D} for an example. 
    Work first in the ambient product of coordinate paths subdivided at $\bar\alpha_h(s)=\alpha_h(s)\cup\{1,L\}$.
    We construct the coordinate subdivision SDR $\hull_{\rm c}\bar\alpha_h(s) \to \hull \bar\alpha_h(s)$ with associated $\iota_h,\pi_h,\phi_h$ as follows.
    % Let's consider $\Lambda_{\rm c}(s)\to \Lambda(s)$, described by the following diagram
    \begin{equation}
    \begin{tikzpicture}[baseline]
    \matrix(a)[matrix of math nodes, nodes in empty cells, nodes={minimum size=25pt},
    row sep=2em, column sep=3em,
    text height=1.25ex, text depth=0.25ex]
    {(\hull_{\rm c} \bar\alpha_h(s))_1  & (\hull_{\rm c} \bar\alpha_h(s))_0   \\
     (\hull \bar\alpha_h(s))_1  & (\hull \bar\alpha_h(s))_0 \\};
    \path[-left to,font=\scriptsize,transform canvas={yshift=0.2ex}]
    (a-1-1) edge (a-1-2)
    (a-2-1) edge (a-2-2);
    \path[left to-,font=\scriptsize,transform canvas={yshift=-0.2ex}]
    (a-2-1) edge node[below]{$\phi_h$} (a-2-2);
    \path[-left to,font=\scriptsize,transform canvas={xshift=0.2ex}]
    (a-1-1) edge node[right]{$\iota_h$} (a-2-1)
    (a-1-2) edge node[right]{$\iota_h$} (a-2-2);
    \path[left to-,font=\scriptsize,transform canvas={xshift=-0.2ex}]
    (a-1-1) edge node[left]{$\pi_h$} (a-2-1)
    (a-1-2) edge node[left]{$\pi_h$} (a-2-2);
    \end{tikzpicture}
    \end{equation}
    Let $\iota_h$ map a coarse cell to the chain (collection) of fine cells belonging to the coarse cell, i.e.,
    \begin{itemize}
        \item At degree 0, it maps a coarse vertex to the same vertex in the subdivision.
        \item At degree 1, it maps a coarse edge to the collection of all finer edges \textit{belonging} to the coarse edge.
    \end{itemize}
    Similar to the proof of Lemma \ref{lem:coarse-SDR}, we can then define $\pi,\phi$ in the natural order starting from the action of $\pi$ at degree 0 and \textit{motivated} by requiring the SDR equations.
    However, for simplicity, we shall provide the entire definition simultaneously.
    \begin{itemize}
        \item At degree 0, it maps a fine vertex $v$ to the closest coarse vertex $\le v$; loosely speaking, the floor of $v$ relative to the coarse interval.
        \item At degree 1, it maps a fine edge $e=uv$ to the coarse edge it belongs to if the right vertex $v>u$ is a coarse vertex, and maps to zero otherwise.
    \end{itemize}
    We then define $\phi_h:(\hull \bar\alpha_h(s))_0 \to (\hull \bar\alpha_h(s))_1$ as the unique path between $v$ and its floor $\iota\pi v$.
    Then it's clear that $(\iota_h,\pi_h,\phi_h)$ is an SDR, which runs in $O(L)$ time.
    Let $(\iota,\pi,\phi)$ be that in Remark \ref{rem:tensor-prod} so that it forms an SDR for the tensor products $\bigotimes_h\hull_{\rm c}\bar\alpha_h(s) \to \bigotimes_h\hull\bar\alpha_h(s)$.
    These maps restrict to the extended skeleta: on every pinned check vertex, $\iota_h$ and $\pi_h$ are the identity and $\phi_h$ vanishes.
    Hence each summand preserves the subcomplex with any fixed set of at most two free coordinates.
    Restricting to their union gives the claimed SDR $\Lambda_{\rm c}(s)\to\Lambda(s)$ with the same $O(L^2)$ implementation.
\end{proof}

\begin{figure}[t]
    \centering
    \includegraphics[width=\linewidth]{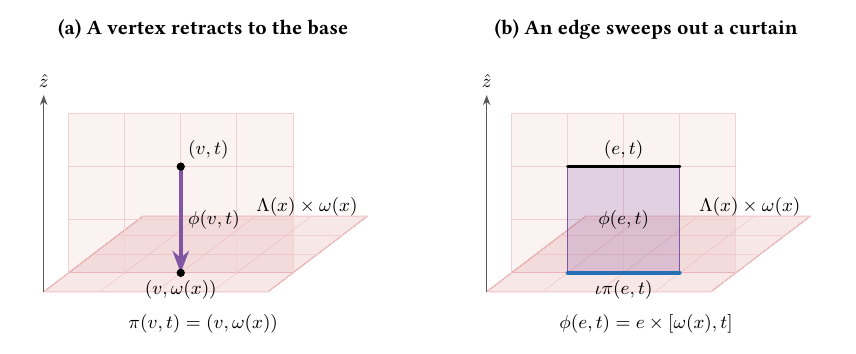}
    \caption{Curtain SDR for a $D=4$ embedding. Fixing $\hat x=\eta(x)$ leaves the two qubit-grid coordinates and the transverse height $\hat z$. One curtain over a line of $\lambda(x)$ is shown above the base; the other curtains are suppressed. (a) A vertex projects vertically to the base at $\omega(x)$. (b) A horizontal edge projects to the blue base edge, and its homotopy image is the purple curtain strip between them.}
    \label{fig:curtain-sdr-4D}
\end{figure}

\begin{lemma}[Curtain SDR]
    \label{lem:curtain-SDR}
    The following forms an SDR
    \begin{equation}
        \Lambda(s) \to Y(s)
    \end{equation}
    In particular, the associated $\iota,\pi,\phi$ can run in $O(|Y(s)|)=O(L^2)$ time.
    More specifically, $\iota$ is the natural inclusion map since the former is included as the base in the latter, while $\pi$ is the \textit{projection} onto height $\omega(s)$ of the base.
\end{lemma}
\begin{proof}
    See Fig.~\ref{fig:curtain-sdr-4D} for an example. 
    Without loss of generality, let's consider $x$ checks to fix the transverse axes $\hat{x},\hat{z}$ used.
    Let's consider $\Lambda(x)\otimes \omega(x)\cong \Lambda(x)\to K(x)\cong Y(x)$, described by the following diagram
    \begin{equation}
    \begin{tikzpicture}[baseline]
    \matrix(a)[matrix of math nodes, nodes in empty cells, nodes={minimum size=25pt},
    row sep=2em, column sep=3em,
    text height=1.25ex, text depth=0.25ex]
    {\Lambda_{2}(x) & \Lambda_{1}(x)  & \Lambda_{0}(x) \\
     Y_2(x) & Y_1(x)  & Y_0(x)  \\};
    \path[-left to,font=\scriptsize,transform canvas={yshift=0.2ex}]
    (a-1-1) edge (a-1-2)
    (a-1-2) edge (a-1-3)
    (a-2-1) edge (a-2-2)
    (a-2-2) edge (a-2-3);
    \path[left to-,font=\scriptsize,transform canvas={yshift=-0.2ex}]
    (a-2-1) edge node[below]{$\phi$} (a-2-2)
    (a-2-2) edge node[below]{$\phi$} (a-2-3);
    \path[-left to,font=\scriptsize,transform canvas={xshift=0.2ex}]
    (a-1-1) edge node[right]{$\iota$} (a-2-1)
    (a-1-2) edge node[right]{$\iota$} (a-2-2)
    (a-1-3) edge node[right]{$\iota$} (a-2-3);
    \path[left to-,font=\scriptsize,transform canvas={xshift=-0.2ex}]
    (a-1-1) edge node[left]{$\pi$} (a-2-1)
    (a-1-2) edge node[left]{$\pi$} (a-2-2)
    (a-1-3) edge node[left]{$\pi$} (a-2-3);
    \end{tikzpicture}
    \end{equation}
    where $\iota,\pi,\phi$ will be determined in a natural order.
    Let $\iota$ denote the natural inclusion $\Lambda(x)\otimes \omega(x)\hookrightarrow K(x)$ since the former is a subset of the latter. 
    Similar to the proof of Lemma \ref{lem:coarse-SDR}, we can define $\pi,\phi$ in the natural order starting from the action of $\pi$ at degree 0 and \textit{motivated} by requiring the SDR equations.
    However, for simplicity, we shall provide the entire definition simultaneously.
    Let the projection $\pi$ denote the retraction of curtains, i.e.,
    \begin{itemize}
        \item At degree 0, vertices at \textit{height} $t$ in the $\hat{z}$ axis are projected downwards to height $\omega(x)$, i.e., $(v,t)\mapsto (v,\omega(x))$.
        \item At degree 1, \textit{horizontal} edges $(e,t)$ at height $t$ are projected to height $\omega(x)$, i.e., $\mapsto (e,\omega(s))$, while \textit{vertical} edges $(v,t^+)$ are mapped to 0.
        \item At degree 2, \textit{horizontal} faces $(f,\omega(s))$ are mapped to itself, while \textit{vertical} faces $(e,t^+)$ are mapped to zero.
    \end{itemize}
    Further define
    \begin{itemize}
        \item $\phi:Y_0(x)\to Y_1(x)$ be such that $\phi(v,t)$ is the \textit{vertical} path connecting $(v,t)\lr (v,\omega(s))$
        \item $\phi:Y_1(x)\to Y_2(x)$ be such that $\phi(e,t)$ for any \textit{horizontal} edge $(e,t)$ is the \textit{vertical} chain (collection) of unit grid faces in $e\times [\omega(s),t]$; conversely, $\phi$ maps any vertical edge to 0.
    \end{itemize}
    It's then straightforward to check that $\iota,\pi,\phi$ satisfy the SDR equations.
\end{proof}

\subsection{Qubit Layer}
\begin{theorem}[Qubit Layer SDR]
    \label{thm:qubit-layer-SDR}
    $H_{\bullet}(Y(q))\to Y(q)$ forms an SDR with $\iota,\pi,\phi$ that runs in $O(L^2)$ time.
\end{theorem}

\begin{proof}
    Note that the proof is similar to that of Theorem \ref{thm:check-layer-SDR} and thus only sketched here.
    Note that by Definition \ref{def:qubit-layer}, the qubit layers are simply the tensor product $\cong R\otimes R^{\top}$ of repetition codes $R$ on $[L_{\cS}]$.
    Similar to the proof of Lemma \ref{lem:subdivision-SDR}, we first note that $R_{\rm c} \to R$ forms an SDR where $R_{\rm c}$ is the coarse repetition code, i.e., $R_{\rm c}$ has a single edge with endpoints $1,L_{\cS}$, and that the associated maps run in $O(L)$ time.
    Hence, $R_{\rm c} \otimes R_{\rm c}^{\top} \to Y(q)$ forms an SDR with $O(L^2)$ run time.
    Similar to the proof of Lemma \ref{lem:coarse-SDR}, we can then obtain an SDR $H_\bullet (Y(q))\to R_{\rm c}\otimes R_{\rm c}^{\top}$ with $O(1)$ run time (since the coarse complexes only have $O(1)$ cells).
    Composing the two gives us the final SDR which runs in $O(L^2)$ time.
\end{proof}

\subsection{Layer Code}

Using Theorem \ref{thm:check-layer-SDR} and \ref{thm:qubit-layer-SDR}, we can obtain the layer-local SDR of the Layer Codes in \ref{def:extended-layer-code} using the homological perturbation lemma \cite{balasubramanian2026passive}.

\begin{proof}[Proof of Theorem \ref{thm:level-map}]
    Let $g$ denote the direct sum of gluing maps $g^{qx}$ over $x\sim q$, gluing maps $g^{zq}$ over $q\sim z$, and defect maps $p^{zx}$ over check pairs $(x,z)$ with common support in Definition \ref{def:gluing} and \ref{def:defect}, so that $g$ denotes the \textit{off-diagonal} maps relative to the lower-triangular codifferential $\delta$ of the Layer Code.
    In particular, we write $\delta = \delta_0 + g$ so that $\delta_0$ is the \textit{diagonal terms}, i.e., direct sum of (co)differentials of $Y^{\bullet}(x),Y(q),Y(z)$ over all input $x,q,z$.
    Further write $\iota_0,\pi_0,\phi_0$ as the direct sum of the SDRs of $Y^{\bullet}(x),Y(q),Y(z)$ as defined in Theorem \ref{thm:check-layer-SDR} and \ref{thm:qubit-layer-SDR}; note that for cocomplex $Y^{\bullet}(x)$, we need to take the transpose of that in Theorem \ref{thm:check-layer-SDR}.
    Then based on the homological perturbation lemma \cite{balasubramanian2026passive}, define
    \begin{align}
        \iota &= \sum_{h\ge 0} (\phi_0 g)^h \iota_0, \quad \pi = \pi_0 \sum_{h\ge 0} (g\phi_0)^h,\quad \phi = \phi_0 \sum_{h\ge 0} (g\phi_0)^h \\
        \tilde{\delta} &= \pi_0 g \sum_{h\ge 0} (\phi_0 g)^h \iota_0
    \end{align} 
    where we note that summation is finite (at most $h=2$ in our case).
\begingroup
    The constant cochain on $x$ restricts to one patch logical per incident $q$, and each patch logical has odd parity at every incident $z$ interface. Thus $\pi_0g\iota_0$ gives the seed incidences. An $x$-to-$z$ differential vanishes by degree, and the extra classes on $x$ and $z$ have no incoming and outgoing gluing, respectively. {\normalcolor Consequently $\tilde{\delta}=\delta\oplus0$, where the direct sum is between the input code $C$ and} 
\par\endgroup
    \begin{equation}
        MX(\bar{\Theta}) \to 0 \to MZ(\bar{\Theta})
    \end{equation}
    so that $\tilde{C}$ is defined as in Theorem \ref{thm:level-map}.
    By definition, it's also straightforward to check that $\iota,\pi,\phi$ forms a layer-local SDR.
    With slight rearrangement as in Remark \ref{rem:rearrange}, we see that $C\to \bar{\Theta}$ is a level map.
    Note that the inclusion $Z\to Z(\Theta)$ is $=\iota_0$ and thus map each $z$ to a fixed (root coarse) vertex in the corresponding $z$ layer.
\begingroup
    After cleaning, the syndrome lies on $z$-layers, where $g\phi_0=0$ and $\pi=\pi_0$ reads each layer parity.
    Each summand uses $O(1)$ layer and incidence maps. Scan the bounded-degree incidences directly and evaluate interval and strip sums by prefix or suffix parity scans, reversing the scans for transposes. At fixed $D,\fw,\fd$ this takes $O(1)$ passes per coarse piece, hence $O(nL^2)=O(N)$ work. {\normalcolor Parallel evaluation within each layer group takes $O(L^2)$ time using one processor per layer.}
\par\endgroup
\end{proof}
\section{$O(N)$ Cleaning}
\label{sec:clean-algo}

In this section, we shall construct a linear time cleaning map $f:\im \delta \cap Z(\Theta)\to Q(\Theta)$ on valid syndromes (the $X$ sector follows similarly by symmetry).
Similar to \cite{yuan2026one,balasubramanian2026passive}, the construction will proceed by first cleaning $x$ layers and then qubit layers, then correcting the $z$-layer roots as in Theorem~\ref{thm:cleaning}.

\subsection{$Q$ Cleaning}

\begin{lemma}[Planar Union-Find]
    \label{lem:planar-union-find}
    Let $P^{\bullet}$ be a plane in Definition \ref{def:congest} as a length-2 cell cocomplex with cells $\cP$. Then there exists a \textbf{union-find} map $\UF:P^2 \to P^1$ which maps $0\mapsto 0$ and for every valid (face) syndrome $\sigma \in P^2$,
    \begin{equation}
        \delta \UF (\sigma) = \sigma, \quad |\UF (\sigma)|\le 3 |\MW(\sigma)|
    \end{equation}
    where $\MW(\sigma)$ is the minimum weight $e\in P^1$ such that $\sigma = \delta e$.
    Moreover, the map runs in $O(|\cP|)$ time.
\end{lemma}

\begin{proof}
    Work on the dual graph of the sheet. Its vertices are the faces of $P$, and an interior edge joins its two incident faces. Join each permitted boundary edge to a single exterior vertex $b$, retaining its physical edge label even when two dual edges are parallel. Write $T$ for the faces with nonzero syndrome. A correction is then an edge set with odd degree exactly at $T$ away from $b$. For a vertex set $C$ excluding $b$, summing the degree parities over $C$ shows that every correction crosses the cut of $C$ an odd number of times if $|C\cap T|$ is odd.

    \emph{Growth and peeling.}
    Use rounded Goemans--Williamson growth~\cite{goemans1995general}. Start with singleton clusters, zero integer edge loads, and an empty forest $F$. A cluster is active if it excludes $b$ and contains an odd number of terminals. Freeze the clusters at the start of each round and increase the load of every crossing edge by its number of active ends. Then process the edges newly reaching or exceeding load two in deterministic discovery order. Whenever the endpoints still belong to distinct clusters, merge them and record the edge in $F$. The merged cluster has the sum of the two terminal parities modulo two. Its activity is used in the next round.

    For a valid syndrome, every active cluster has an outgoing edge by the cut parity above. If a round makes no merge, its active clusters continue growing with their loads intact, so the next round makes a merge. Thus growth terminates. Each final cluster is a tree of $F$ and either has even terminal parity or contains $b$. Root the latter tree at $b$ and each other tree at an arbitrary fixed vertex. Peel from the leaves, retaining the parent edge of $v$ precisely when the subtree at $v$ has odd terminal parity. At each nonroot vertex the subtree parity plus the child subtree parities equals $\mathbf{1}_{T}(v)$ modulo two. This gives the required degree parity there, and even total parity gives the same identity at each root other than $b$. The retained edges $J$, read by their physical labels, therefore satisfy $\delta J=\sigma$. For $T=\varnothing$ there is no growth and $J=\varnothing$.

    \emph{Weight bound.}
    Let $\mathcal A_t$ be the active clusters in round $t$. Charge each of their cuts $1/2$, write $A=\frac12\sum_t|\mathcal A_t|$, and let $\ell_e$ be the total charge on cuts crossed by edge $e$. Then $\ell_e$ is half the final load of $e$. Immediately before saturation the load is at most one, the last round adds at most two, and the endpoints are thereafter in the same cluster. Hence $\ell_e\le 3/2$ for every edge and $\ell_e\ge 1$ for every recorded edge. A minimum correction $J_*$ crosses every charged cut, so
    \[
        A\le \sum_{e\in J_*}\ell_e\le\tfrac32|J_*|.
    \]

    To bound the charge on $J$, contract the clusters of round $t$ in $F$. Each cluster is connected by its recorded merge edges, so the quotient is a forest. Keep only crossing edges of $J$ and discard isolated vertices. A remaining inactive vertex has even degree, hence degree at least two, except possibly the cluster containing $b$. In a nonempty forest the total degree is at most twice the number of vertices minus two, which absorbs the possible degree-one exception at $b$. The sum of the active degrees is therefore at most $2|\mathcal A_t|$. Writing $d_J(C)$ for the number of $J$-edges leaving $C$, we obtain
    \[
        |J|\le\sum_{e\in J}\ell_e
        =\tfrac12\sum_t\sum_{C\in\mathcal A_t}d_J(C)
        \le 2A\le 3|J_*|.
    \]

    \emph{Running time.}
    Store an incidence list at each cluster, scan only active lists, and concatenate lists at merges. Each incidence visit either increments a crossing edge's load or permanently discards an internal incidence. There are at most three increments and two discards per edge. Queue newly saturated edges during the scan and merge only after the scan. The next active list is obtained from the previous active roots and the merge endpoints, using round markers to suppress duplicates. This takes $O(|\cP|)$ elementary and union-find operations, since each active cluster has an outgoing edge. The simple support graph is planar: the boundary edges meet $b$ in the outer face. Parallel physical edges keep separate loads but use the same support adjacency for unions. All unions thus follow edges of a fixed planar graph, so Gustedt's implementation~\cite{gustedt1998efficient} takes $O(|\cP|)$ total time. A single traversal suffices for peeling.
\end{proof}

\begin{qubitcleanremark}[$Q$ Cleaning]
    \label{rem:Q-to-Z-cleaning}
    Since qubit layers in Definition \ref{def:qubit-layer} are simply planar codes with mixed boundary conditions, it's straightforward to adapt the planar union-find decoder for the qubit layers. Join only the condensing sides to the exterior. The residual cycle has weight $|a+\UF(\delta a)|\le4|a|$, so it is trivial if $4|a|<L_{\cS}$.
\end{qubitcleanremark}
\subsection{$X$ Cleaning}

\begin{auxiliarylemma}[Directional Cut]
    \label{lem:dir-cut}
    Let $P^{\bullet}$ be a plane with $\ge L$ vertices in each of its free directions. If $h\in P^0$ satisfies $|\delta h| <L$, then there exists $c\in \F_2$ such that on every row or column line $\ell$,
    \begin{equation}
        |h+c\bm{1}|_{\ell} \le |\delta h|_{\ell^{\perp}}
    \end{equation}
    where $|\delta h|_{\ell^{\perp}}$ denotes the number of edges in $\delta h$ perpendicular to the direction of $\ell$.
\end{auxiliarylemma}
\begin{proof}
    Every nonconstant row contains an edge of $\delta h$. Since there are at least $L$ rows and $|\delta h|<L$, some row is constant; likewise, some column is constant. Their intersection forces both constants to equal the same $c\in\F_2$. For any row $\ell$, each vertex where $h+c=1$ is joined along its column to the constant row by a path containing an edge of $\delta h$. These paths lie in distinct columns, so the resulting edges are distinct and perpendicular to $\ell$. Thus $|h+c\bm{1}|_\ell\le |\delta h|_{\ell^\perp}$. The same argument using the constant column proves the bound for every column.
\end{proof}

\begin{theorem}[$X$ Cleaning]
    \label{thm:X-to-Q-cleaning}
    Let $Y^{\bullet}(x)$ denote the cell cocomplex of a fixed $x$-layer.
    Then there exists $f^x: \im \delta^x \cap Y^2(x) \to Y^1(x)$ which maps $0\mapsto 0$ and $\delta^x f^x(\sigma^x) =\sigma^x$ for valid syndromes $\sigma^x$, and if $\sigma^x = \delta^x e^x$ with $|e^x| < L/12$, there exists $r^x \in Y^0(x)$ such that
    \begin{equation}
        e^x +f^x(\sigma^x) = \delta^x r^x, \quad |g^{qx} r^x| \le 4|e^x| 
    \end{equation}
    for any $q\sim x$.
    Moreover, $f^x$ runs in $O(L^2)$ time.
\end{theorem}
\begin{proof}
    Since the $x$ layer is fixed, we shall omit the $x$ dependency for simplicity.
    Consider the SDR $H^{\bullet}(Y)\to Y^{\bullet}$ in Theorem \ref{thm:check-layer-SDR} with tuple $(\iota,\pi,\phi)$.
    Given valid syndrome $\sigma$, start with $f_0=\phi \sigma$. Then by the SDR property, it's clear that $\delta f_0 =\sigma$.
    Our \textit{goal} is then to construct some nonlinear $h$ so that $f=f_0 +\delta h$, which implies that $\delta f =\sigma$ for valid syndromes $\sigma$.
    Note that $Y$ is the union of (rectangular) planes $P$.
    Hence, the \textit{idea} is to use the (linear time) planar union-find decoder in Lemma \ref{lem:planar-union-find} on each plane $P$ separately, and then \textit{patch} the separate corrections $h_P$ together to form a global correction $h$ in a manner so that if $P,Q$ intersect along a line, then the patching is \textit{consistent}.
    Indeed, let $\delta_P$ denote the codifferential of plane $P$ and note that 
    \begin{equation}
        \delta_P f_0|_P =\sigma|_P
    \end{equation}
    since distinct planes intersect along lines. 
    Then the restriction $\sigma|_P$ of a valid syndrome $\sigma$ is also a valid syndrome relative to $P$.
    Hence, we can apply the (linear time) planar union-find decoder in Lemma \ref{lem:planar-union-find} to each plane and obtain $\UF_P(\sigma|_P)$ for each $\sigma|_P$.
    Note that $f_0|_P + \UF_P(\sigma|_P)$ is then a cycle in $P$ and thus must be in $\im \delta_P$ since $P$ has trivial first homology. 
    In particular, if we choose a fixed root vertex $r_P\in P^0$, then we can obtain $h_P\in P^0$ such that $h_P(r_P)=0$ and
    \begin{equation}
        \delta_P h_P = f_0|_P + \UF_P(\sigma|_P)
    \end{equation}
    This can be done in linear time by \textit{integrating} over any path from $r_P\to v$, i.e., choose any path $\gamma:r_P \to v$ and let $h_P(v) = \bra \gamma, f_0|_P +\UF_P(\sigma|_P)\ket$, where the definition only depends on the endpoint $v$ and not the path since $P$ has trivial first homology. One tree traversal computes all these integrals.
    Finally, we must define a global $h$ on $Y$ by \textit{patching} $h_P$ over distinct planes $P$ in $Y$.
    Let us \textit{motivate} the definition of $h$ in $f= f_0 +\delta h$ by first considering $e+f_0$.
    Note that $f_0 + e$ is a cycle and thus there exists global $h_0\in Y^0$ such that $f_0 + e= \delta h_0$.
    By definition, we see that on any plane $P$ in $Y$, we have
    \begin{equation}
        \delta_P (h_P + h_0|_P) = \UF_P(\sigma|_P) + e|_P
    \end{equation}
    By Lemma \ref{lem:dir-cut}, we see that there exists $c_P\in \F_2$ such that if $r_P = h_P + h_0|_P + c_P \bm{1}_P$, then
    \begin{equation}
        |r_P|_{\ell} \le |\delta_P r_P|_{\ell^{\perp}} \le 4|e|_{P}
    \end{equation}
    for any row or column line $\ell$ of $P$. 
    Now consider distinct planes $P,Q$ and their intersecting line $\ell =P\cap Q$. By definition, note that on this line $\ell$, we have
    \begin{equation}
        (h_P +h_Q)|_{\ell} = (c_P+c_Q)\bm{1}_{\ell} + (r_P +r_Q)|_{\ell}
    \end{equation}
    By Lemma \ref{lem:dir-cut}, we see that 
    \begin{align}
        |r_P +r_Q|_{\ell} &\le |\UF_P(\sigma|_P)| + |\UF_Q(\sigma|_Q)| + |e|_{P\cap \ell^\perp} + |e|_{Q\cap \ell^\perp} \\
        &\le 3(|e|_P+|e|_Q) + |e| -|e|_{\ell} \\
        &\le 4|e| + 2|e|_{\ell} \\
        &< \frac{L}{2}
    \end{align}
    Hence, we see that the majority of $(h_P +h_Q)|_{\ell}$ is exactly $c_P+c_Q$.
    Hence, we can define a global $h$ by \textit{patching} $h_P$ together as follows.
    Arbitrarily total order the planes $P$ in $Y$, but with all planes in curtains ordered before planes in the base, and let $P(v)$ denote the first plane which contains vertex $v\in Y^0$.
    Construct an abstract graph with vertices consisting of planes $P$ of $Y$ and edge $PQ$ if $P,Q$ intersect along a line (not at vertices).
    The connected skeleton joins curtains along vertical lines, and each base plane shares a line with a curtain, so the graph is connected. We then fix an arbitrary spanning tree with a root $P_*$. Set $o_{P_*}=0$ and for every edge $PQ$ in the spanning tree with parent $P$ and child $Q$ relative to the root, define
    \begin{equation}
        o_{Q} = o_{P} + \maj (h_P +h_Q)|_{\ell} \in \F_2
    \end{equation}
    so that $o_P$ is well-defined for all planes $P$. In particular, for $|e|<L/12$, we see that $o_{P} = c_{P} + c_{P_*}$ for any plane $P$.
    Finally, define the global $h\in Y^0$ via 
    \begin{equation}
        h(v) = h_{P(v)} (v) + o_{P(v)}
    \end{equation}
    so that $f=f_0+\delta h$.
    Then we see that $e+f=\delta r$ where $r=h+h_0 + c_{P_*}\bm{1}$. Note that for any qubit line $\ell$ along which gluing $g^{qx}$ occurs, the qubit line belongs to a curtain plane and thus by our total ordering, we see that all vertices $v\in \ell$ choose the same curtain plane $P$. Hence, the statement follows via
    \begin{align}
        |g^{qx} r| & = |r|_{\ell} \\
        &= |h_P + o_P +h_0|_{P} + c_{P_*}|_{\ell} \\
        &= |r_P|_{\ell} \\
        &\le 4|e|
    \end{align}
    Break ties deterministically. At zero syndrome all corrections, integrals and offsets vanish. At fixed dimension and sparsity, $O(1)$ sheet decodings and traversals cost $O(L^2)$ total, and the overlap majorities cost $O(L)$.
\end{proof}

\section{Markov Process}
\label{sec:markov}
In this section, we collect the preliminaries for a continuous time Markov process so that the spectral gap and mixing times are well-defined.
For simplicity, we shall always assume that the state space $\Omega$ is finite.

\begin{definition}[Markov]
    A \textbf{transition rate} $q$ over $\Omega$ is such that $q(x,y) \ge 0$ for any $x\ne y$ and $=0$ for $x=y$. 
    It is \textbf{irreducible} if for any $x,y$, there exists $n$ such that $q^n(x,y) >0$, i.e., there exists a transition path from $x\to y$.
    For the \textbf{Markov generator} $\cL$, the induced \textbf{Laplacian} $-\cL$ is the linear map $\Omega^* \to \Omega^*$ given by
    \begin{equation}
        (-\cL f)(x) = -\sum_{y} q(x,y) (f(y)-f(x))
    \end{equation}
    so that the \textbf{transition probability} of the continuous time $t$ Markov process is $p_t(x,y) = (e^{t\cL})|_{x,y}$; note it is indeed a probability since the constant function $\bm{1}$ is an eigenstate of $\cL$ with eigenvalue $0$, and that $p_{t+s} =p_t p_s$ and $p_0 =\mathrm{id}$.
\end{definition}

\begin{remark}
    Note that the Markov generator satisfies $\cL(x,y) = q(x,y)$ when $x\ne y$.
\end{remark}
\begin{definition}[Reversible]
    Let $\pi$ be a distribution over $\Omega$; which we always assume to be $>0$ for any state $x\in \Omega$. Then $\pi$ is \textbf{reversible} relative to transition rate $q$ if
    \begin{equation}
        \pi(x) q(x,y) =\pi(y) q(y,x)
    \end{equation}
    for any state $x,y$.
\end{definition}

\subsection{Gap and Mixing}
\label{sec:gap-and-mixing}
Given a Markov process, the mixing time can then be well-defined. More specifically, we will define the associated gap, which will be used to bound the mixing time.

\begin{lemma}[Poincare Inequality]
    \label{lem:poincare}
    Let $q$ be an irreducible transition rate over $\Omega$ with reversible $\pi$. Equip $\Omega^*$ with the inner product $\bra f,g\ket = \E_{\pi} (fg)$. Then the associated Laplacian $-\cL$ is positive semi-definite, and that $\bm{1}$ is the unique eigenstate of $-\cL$ with eigenvalue $=0$. 
    In particular, define the \textbf{gap} as the minimum nonzero eigenvalue of $-\cL$, and the \textbf{Dirichlet energy} as $\cE(f) = \bra f,-\cL f\ket$.
    Then
    \begin{equation}
        \gap (-\cL) \le \frac{ \cE(f)}{\Var_{\pi} f}
    \end{equation}
\end{lemma}
\begin{proof}
    Note that since $\pi$ is reversible relative to $q$, we see that
    \begin{align}
        \cE(f) &= \frac{1}{2} \sum_{x,y} \pi(x) q(x,y) (f(x) -f(y))^2 \\
        \Var_{\pi} f &= \frac{1}{2} \sum_{x,y} \pi(x) \pi(y) (f(x) -f(y))^2
    \end{align}
    Hence, $-\cL$ is positive semi-definite and has eigenvalue $=0$ with eigenstate $\bm{1}$.
    Moreover, since we assume that $\pi(x)>0$ and that $q$ is irreducible, we see that the eigenstate with eigenvalue $=0$ is uniquely the constant function.
    Therefore, the gap must correspond to an eigenstate $f$ that is $\perp \bm{1}$, i.e., $\E_{\pi} f=0$, i.e.,
    \begin{equation}
        \gap \pi = \min_{g \perp \bm{1}} \frac{\cE (g)}{\E_{\pi} g^2}
    \end{equation}
    Further note that $\cE(g+ c\bm{1}) = \cE(g)$ and thus the inequality follows by taking $g=f -\E_{\pi}f$.
\end{proof}

\begin{definition}[Mixing]
    \label{def:mixing}
    Let $q$ be a transition rate with reversible $\pi$ and induced Markov process $p_t = e^{t\cL}$. Then the \textbf{mixing time} at accuracy $\ve$ is
    \begin{equation}
        t_{\rm mix}(\ve) = \inf \{t: \max_{x}\|p_t(x,\cdot) -\pi\|_{\rm TV} \le \ve \}
    \end{equation}
    where $\|\cdot\|_{\rm TV}$ is the \textbf{total variation norm}, i.e., $\|\mu -\nu\|_{\rm TV} = \sum_{x} |\mu(x) -\nu(x)|$.
\end{definition}

\begin{lemma}[Gap bounds Mixing]
    \label{lem:mixing}
    Let $q$ be a transition rate with reversible $\pi$ and induced Markov process $p_t = e^{t\cL}$. Then 
    \begin{equation}
        \|p_t(x,\cdot) - \pi\|_{\rm TV} \le e^{-t \gap (-\cL)} \sqrt{\frac{1}{\pi(x)} -1}
    \end{equation}
    In particular, the mixing time is bounded by 
    \begin{equation}
        t_{\rm mix} (\ve) = \frac{1}{\gap (-\cL)}  O\left(\log \frac{1}{\ve \min \pi}\right)
    \end{equation}
\end{lemma}

\begin{remark}[Gibbs]
    \label{rem:Gibbs-mixing}
    As in Definition \ref{def:Gibbs}, let $\pi$ be the Gibbs measure of a QLDPC code with $N$ qubits and max weight $\fw$ and qubit degree $\fd$. Then it's clear that $\min \pi \ge (e^{-\beta \fd}/2)^N$, and thus
    \begin{equation}
        t_{\rm mix} =  \frac{O(N)}{\gap (-\cL)}
    \end{equation}
\end{remark}
% \begin{remark}[Energy Barrier]
%     Combining \cite{temme2017thermalization} and Appendix \red{**}, we see that the mixing time associated to the Gibbs measure satisfies
%     \begin{equation}
%         \log t_{\rm mix} = O(\Delta + \log N)
%     \end{equation}
%     where $\Delta$ is the energy barrier. In particular, the logarithmic memory time is upper bounded by the energy barrier, provided that $\Delta = \Omega(\log N)$.
% \end{remark}
\begin{proof}
    Define 
    \begin{equation}
        h_t(y) = \frac{p_t(x,y)}{\pi(y)} -1
    \end{equation}
    Note that since $\pi$ is reversible, we see that
    \begin{align}
        \sum_{z} p_t (y,z) h_0(z) & = \sum_{z} p_t(y,z) \frac{p_0(x,z)}{\pi(z)} -1 \\
        &= \frac{1}{\pi(y)} \sum_{z} \pi(y) p_t(y,z) p_0(x,z) \frac{1}{\pi(z)} -1\\
        &= h_t(y)
    \end{align}
    Then by Lemma \ref{lem:poincare}, we see that 
    \begin{equation}
        \|h_t\|^2 \le e^{-2t \gap \pi} \|h_0\|^2 = e^{-2t \gap \pi} \left(\frac{1}{\pi(x)}-1 \right)
    \end{equation}
    Hence, the statement follows by Cauchy-Schwartz.
\end{proof}

\subsection{Fast and Slow Modes}

% It should be noted that the Layer Codes in Definition \ref{def:layer-code} is naturally decomposed into blocks of check and qubit layers. 
% In fact, each check layer is further decomposed into rectangular planes, and thus it is instructive to examine how the spectral gap is preserved under such decomposition.
% After decompostion, each block is a rectangular plane and thus by duality, each face can be regarded as a vertex of the dual graph so that conventional understanding of graphs can be applied.

\begin{definition}[Product State Space]
    \label{def:product-state-space}
    Let the state space be a product space
    \begin{equation}
        \Omega = \prod_{i\in I} \Omega_i
    \end{equation}
    where $I$ denote the \textbf{modes}. Partition $I$ into \textbf{fast} $I_{\rm fast}$ and \textbf{slow} $I_{\rm slow}$ modes so that
    \begin{equation}
        \Omega= \Omega_{\rm fast} \times  \Omega_{\rm slow}  = \bigsqcup_{b \in \Omega_{\rm slow}} \Omega_{\rm fast} \times b
    \end{equation}
    where $\Omega_{\rm fast}, \Omega_{\rm slow}$ denote the \textbf{fast} and \textbf{slow} state spaces obtained via the product over fast and slow modes, respectively. 
    We shall write $ab\in \Omega$ with the implication that $a$ is a fast state and $b$ is a slow state.
    Let $q$ be a transition rate with reversible $\pi$ on states $\Omega$. 
    Let 
    \begin{equation}
        \pi_b(a)= \pi(\cdot|b), \quad q_b(a,a') = q(ab,a'b)
    \end{equation}
    so that the restricted transition $q_b$ on $\Omega_{\rm fast}$ has reversible $\pi_b$.
    Let
    \begin{equation}
        \bar{\pi}(b) = \pi(\Omega_{\rm fast} \times b), \quad \bar{q}(b,b') = \sum_{a} \pi_b(a) \sum_{a'} q(ab,a'b')
    \end{equation}
    so that $\bar{\pi}$ is the distribution on slow states $\Omega_{\rm slow}$, with the fast states \textit{integrated out}, and reversible relative to $\bar{q}$.
\end{definition}

The partition (and naming) \textit{motivates} investigating the \textit{mixing} of the fast states, while the slow states are treated as boundary conditions, i.e., $\pi_y$ and $q_y$.
Once the fast states are averaged out, the \textit{mixing} of slow states, i.e., $\bar{\pi}, \bar{q}$, is then investigated to obtain the overall \textit{mixing}.
This \textit{intuition} is made concrete in the Lemma \ref{lem:gap-decomposition}.

\begin{lemma}[Decomposition]
    \label{lem:gap-decomposition}
    Adopt the notation in Definition \ref{def:product-state-space}.
    Suppose that $\gap (-\cL_b) \ge \lambda_{\rm fast}$ uniformly in slow states $b$ and $\gap (-\bar{\cL})\ge \bar{\lambda}$ and there exists constants $C,A>0$ such that
    \begin{align}
        \label{eq:cov-condition}
        \sum_{b'} \bar{q}(b,b')|\Cov_{b} (f,R_{b,b'})|^2 &\le C \Var_{b} f, \quad R_{b,b'}(a) = \frac{\pi_{b'}(a)}{\pi_b(a)} \\
        \bar{q}(b,b') &\le A q(a b,a b'), \quad \forall a,\ b\ne b'.
    \end{align}
    where the subscript $b$ denotes that over the conditional distribution $\pi_b$.
    Then
    \begin{equation}
        \frac{1}{\gap (-\cL)} \le  \max\left(\frac{2A}{\bar{\lambda}}, \frac{1+C \bar{\lambda}^{-1}}{\lambda_{\rm fast}} \right)
    \end{equation}
    In particular, if $\bar{\lambda},\lambda_{\rm fast}$ are bounded below by positive constants and $A,C$ are bounded above independently of the state space size, then $\gap(-\cL)$ is lower bounded by a constant.
\end{lemma}

\begin{proof}
    Let $g(b) = \E_{b} f = \E_{b} f_{b}$ where $f_{b}(x) =f(a b)$ and note that 
    \begin{equation}
        g(b') -g(b) = \E_{b'} (f_{b'} -f_{b}) + \Cov_{b} (f_{b},R_{b,b'})
    \end{equation}
    Apply $(u+v)^2\leq 2u^2+2v^2$ and Jensen's inequality. By projected detailed balance, exchanging $b,b'$ in the first sum gives expectation under $\pi_b$. This gives
    \begin{align}
        \bar{\cE} (g) &\le \sum_{b,b'} \bar{\pi}(b) \bar{q}(b,b') \E_{b} (f_{b'} - f_{b})^2  +\sum_{b,b'} \bar{\pi}(b) \bar{q}(b,b') \Cov_{b} (f_{b},R_{b,b'})^2\\
        &\le 2A \cE_{\rm slow} (f) + C\E_{\bar{\pi}} \Var_{b} f
    \end{align}
    where $\cE_{\rm slow}$ denotes the Dirichlet energy but restricts to transitions only between slow modes, i.e., $a b\to a b'$. Note that by conditional variance, we have 
    \begin{equation}
        \Var_{\pi} f = \Var_{\bar{\pi}} \E_{b} f + \E_{\bar{\pi}} \Var_{b} f
    \end{equation}
    Hence, by Lemma \ref{lem:poincare}, we have 
    \begin{align}
        \Var_{\bar{\pi}} g &\le \frac{1}{\bar{\lambda}} \bar{\cE}(g) \\
        \Var_{\pi} f &\le \frac{2A}{\bar{\lambda}} \cE_{\rm slow} (f) + \left( 1 + \frac{C}{\bar{\lambda}}\right) \E_{\bar{\pi}} \Var_{b} f \\
        &\le \frac{2A}{\bar{\lambda}} \cE_{\rm slow} (f) + \left( 1 + \frac{C}{\bar{\lambda}}\right) \frac{1}{\lambda_{\rm fast}} \cE_{\rm fast} (f)
    \end{align}
    where $\cE_{\rm fast}$ denotes the Dirichlet energy but restricts to transitions only between fast modes, i.e., $a b\to a'b$.
    The statement then follows by noting that $\cE_{\rm fast} + \cE_{\rm slow} \le \cE$.
\end{proof}

Since we will often compare the fast-state-integrated distribution (and corresponding $\bar{q}$) with the uniform distribution on slow states (and corresponding heat bath process), we collect the following lemmas.

\begin{lemma}[Uniform Distribution, \cite{wilmer2009markov}]
    \label{lem:uniform-distribution-gap}
    Let $\pi$ denote the uniform distribution on the product state space $\Omega= \F_2[\cB]$, and $q$ be the associated one-step heat bath process.
    Then its spectral gap is one for $|\cB|\geq1$.
\end{lemma}

\begin{proof}
    Note that the induced Markov generator
    \begin{equation}
        (\cL f)(x)=\frac12\sum_{e\in\cB}\big(f(x+e)-f(x)\big).
    \end{equation}
    The one-bit eigenvalues are $0,-1$. The product generator sums the one-bit generators, so its gap is one.
\end{proof}

\begin{lemma}[Comparison]
    \label{lem:compare-gaps}
    Let $q_{1},q_{2}$ be transition rates with reversible distributions $\pi_1,\pi_2$, respectively. Let 
    \begin{equation}
        \frac{1}{K} \le \frac{\pi_1}{\pi_2} \le K, \quad \frac{q_{1}}{q_{2}} \ge A
    \end{equation}
    Then
    \begin{equation}
        \gap (-\cL_{1}) \ge \frac{A}{K^2} \gap (-\cL_{2})
    \end{equation}
\end{lemma}

\begin{proof}
    Note that 
    \begin{align}
        \Var_{\pi_1} f &= \min_{c\in \R} \E_{\pi_1} (f-c)^2\\
        &\le K \min_{c\in \R} \E_{\pi_2} (f-c)^2 \\
        &\le K \Var_{\pi_2} f
    \end{align}
    Also note that 
    \begin{equation}
        \cE_{1} (f) = \frac{1}{2} \sum_{x,y} \pi_1(x)q_{1}(x,y) (f(x) -f(y))^2  \mathrel{\ge} \frac{A}{K} \cE_{2} (f)
    \end{equation}
    where we used the fact that $\pi_1(x) q_{1}(x,y) \ge A K^{-1} \pi_2(x) q_2(x,y)$.
    The statement then follows from Lemma \ref{lem:poincare}.
\end{proof}

\subsection{String Gap}
\label{sec:string-gap}

\begin{lemma}[String Gap]
    \label{lem:path-gap}
    Let $P = E \to V$ denote the cell complex of a simple path with differential $\partial$ from edges to vertices. Let $\pi_{\beta}$ denote the Gibbs measure on $E$ with energy $|\partial a + s|$ for some fixed offset $s\in V$, and $\cL_{\beta}$ denote the Markov generator of the corresponding one-step heat bath process. Then
    \begin{equation}
        \gap (-\cL_{\beta}) \ge 1-\tanh \beta
    \end{equation}
\end{lemma}

\begin{proof}
    Let $m=\dim E$ be the number of edges $e$.
    Let us consider a coupling between two Markov processes $X_t,Y_t \in E$ defined as follows.
    Consider iid rate-one Poisson clocks at each edge $e$. 
    When a clock at edge $e$ rings at time $t$, we update $X_t,Y_t$ at edge $e$ based on 
    \begin{equation}
        X_t(e) = 1\{U \le  p_e(X_{t^-}) \}, \quad Y_t(e) = 1\{U \le p_e(Y_{t^-}) \}
    \end{equation}
    where $U$ is a uniform random variable in the unit interval, chosen independently for each update time step, but we use the same $U$ for both $X_t$ and $Y_t$, and
    \begin{equation}
        p_e(x) = \frac{1}{1+ e^{\beta (E(x\cup e) - E(x\backslash e))}}
    \end{equation}
    Note that by definition, 
    \begin{equation}
        q_{\rm HB}(x,x+e) = 
        \begin{cases}
            p_e(x) & x(e) = 0 \\
            1-p_e(x) & x(e) =1
        \end{cases}
    \end{equation}
    Hence, we can prove that $X_t$ is the Markov process given by the heat bath. 
    Indeed, note that for sufficiently small $h>0$, the probability that no clock rings in interval $h$ is given by $1- mh +O(h^2)$, while only clock $e$ rings with probability $h+O(h^2)$. Hence, if $\cF_t$ denotes all events $\le t$, we see that 
    \begin{align}
        \E[f(X_{t+h})|\cF_{t}] &= (1-mh) f(X_t) + h \sum_{e} (p_e(X_t) f(X_t \cup e) + (1-p_e(X_t)) f(X_t\backslash e)) +O(h^2) \\
        &= f(X_t) + h \sum_{e} q_{\rm HB}(X_t,X_t+e) (f(X_t +e) - f(X_t)) +O(h^2) \\
        (\cL_{X} f)(x) & =\sum_{e} q_{\rm HB}(x,x+e) (f(x+e) -f(x)) \\
        &= (\cL_{\rm HB} f)(x)
    \end{align}
    % The coupling between $X_t,Y_t$ is so that if the two processes coincide at some time, then they will be identical for all later time steps.
    % Note that 
    % \begin{equation}
    %     \Pr[X_t(e) \ne Y_t(e)| X_{t^-} = x, Y_{t^-} = y, e \text{ clock rings}] = |p_e(x) -p_e(y)|
    % \end{equation}
    Consider
    \begin{equation}
        D(x,y) = \sum_{e} 1\{x(e) \ne y(e)\} = |x+y|
    \end{equation}
    Then by a similar argument, we have 
    \begin{equation}
        (\cL_{\rm coup} D)(x,y) = \sum_{e} (|p_e(x) -p_e(y)| - 1\{x(e) \ne y(e)\})
    \end{equation}
    For fixed $x,y$, we choose a path $x=x_0 \to x_1 \to \cdots \to x_n =y$ so that $x_i$ and $x_{i-1}$ only differ by a single edge $e_i$.
    Note that $n=D(x,y)$.
    Then we see that 
    \begin{align}
        |p_e(x) -p_e(y)| &\le \sum_{i} |p_e(x_{i-1}) -p_e(x_i)| \\
        &= \sum_{i} 1\{e \sim e_i\} \frac{1}{2} \tanh \beta \\
        \sum_{e} |p_e(x) - p_e(y)| &\le D(x,y) \tanh \beta  \\
        (\cL_{\rm coup} D)(x,y) &\le -(1-\tanh \beta)D(x,y)
    \end{align}
    Hence, if $p_{{\rm HB},t}$ denotes the Markov process induced by the heat-bath transition, then
    \begin{align}
        (p_{{\rm HB},t} f)(x) - (p_{{\rm HB},t} f)(y) &= \E_{\rm coup} [f(X_t) - f(Y_t)|X_0=x,Y_0=y]\\
        &\le \|f\|_{\rm Lip} \E_{\rm coup}[D(X_t,Y_t)|X_0=x,Y_0=y]\\
        &\le e^{-t(1-\tanh \beta)} \|f\|_{\rm Lip} D(x,y) \\
        \|p_{{\rm HB},t} f\|_{\rm Lip} &\le e^{-t(1-\tanh \beta)} \|f\|_{\rm Lip}
    \end{align}
    where $\|\cdot\|_{\rm Lip}$ is the Lipschitz norm, i.e.,
    \begin{equation}
        \|f\|_{\rm Lip} = \sup_{x\ne y} \frac{|f(x) - f(y)|}{D(x,y)}
    \end{equation}
    By consider eigenstates $f$ of $\cL_{\rm HB}$, we see that 
    \begin{equation}
        \gap (-\cL_{{\rm HB},\beta}) \ge 1-\tanh \beta
    \end{equation}
\end{proof}
\section{Davies Dynamics}
\label{sec:davies}

We relate passive quantum storage under local Davies dynamics to the classical heat-bath bounds of Section~\ref{sec:decoder}.
We use the weak-coupling generator of Davies~\cite{davies1974markovian}, specialized here to CSS Hamiltonians, following Refs.~\cite{temme2017thermalization,temme2015fast}.
The comparison below concerns storage in the code space, allows an arbitrary final recovery channel, and keeps the physical single-qubit update rate fixed as $N$ grows.

\subsection{General}

Write the output CSS code as $\Theta=X\xrightarrow{\delta}Q\xrightarrow{\delta}Z$, with $\partial=\delta^{\top}$, using the conventions of Definition~\ref{def:CSS-code}.
For $u\in Q$, let $\mathsf X(u)$ and $\mathsf Z(u)$ denote the corresponding products of physical Pauli operators.
The check operators and Hamiltonian are
\begin{equation}
    S_x=\mathsf X(\delta x),\quad S_z=\mathsf Z(\partial z),
    \qquad
    H=\sum_{x\in\cX}\frac{I-S_x}{2}
      +\sum_{z\in\cZ}\frac{I-S_z}{2}.
\end{equation}
An $X$ error $e_X\in Q$ has syndrome $\delta e_X\in Z$, while a $Z$ error $e_Z\in Q$ has syndrome $\partial e_Z\in X$.
Thus the joint error $e=(e_X,e_Z)\in Q\oplus Q$, represented by $W_e=\mathsf X(e_X)\mathsf Z(e_Z)$, has energy
\begin{equation}
    E(e)=E_X(e_X)+E_Z(e_Z),
    \qquad E_X(e_X)=|\delta e_X|,\quad E_Z(e_Z)=|\partial e_Z|.
    \label{eq:davies-css-energy}
\end{equation}
Here the subscripts label the error type; $E_X$ is exactly the energy used in Section~\ref{sec:decoder}, and $E_Z$ is its CSS dual.
Set $N=\dim Q$ and $m=|\cX|+|\cZ|$.

Assume independent bath couplings through $\mathsf X(q)$ and $\mathsf Z(q)$ for every physical qubit $q\in\cQ$.
Their binary update labels are $a=(q,0)$ and $a=(0,q)$, respectively; independent $Y$ couplings correspond to $a=(q,q)$ and may also be included.
For an update $a$ and energy increase $\Delta$, write
\begin{equation}
    A_{a,\Delta}=\sum_E P_{E+\Delta}W_aP_E,
    \qquad
    r_a(\Delta)=e^{-\beta\Delta}r_a(-\Delta),
    \label{eq:davies-kms}
\end{equation}
where $P_E$ is the spectral projector of $H$.
In the interaction picture, the dissipative generator is
\begin{equation}
    \mathcal D(\rho)=\sum_{a,\Delta}r_a(\Delta)
    \left(A_{a,\Delta}\rho A_{a,\Delta}^{\dagger}
    -\frac12\{A_{a,\Delta}^{\dagger}A_{a,\Delta},\rho\}\right).
    \label{eq:davies-generator}
\end{equation}
The Hamiltonian and the Lamb shift for these independent Pauli couplings are scalar on each joint syndrome sector, so they do not affect the evolution considered below.

For an encoded state $\rho$, every $W_e\rho W_e^{\dagger}$ has a definite syndrome.
A jump $A_{a,\Delta}$ acts on this state as $W_a$ precisely when $\Delta=E(e+a)-E(e)$, and vanishes otherwise.
Substituting into Eq.~\eqref{eq:davies-generator} therefore gives the exact representation
\begin{equation}
    \mathcal T_t(\rho)=\sum_{e\in Q\oplus Q}p_t(0,e)W_e\rho W_e^{\dagger},
    \qquad
    q_{\rm Dav}(e,e+a)=r_a\bigl(E(e+a)-E(e)\bigr),
    \label{eq:davies-pauli-process}
\end{equation}
where $p_t$ is the transition kernel of the classical process on $Q\oplus Q$ with rates $q_{\rm Dav}$.
The same identity holds with an arbitrary reference system entangled with the encoded state.
By Eq.~\eqref{eq:davies-kms}, the process is reversible with respect to the Gibbs distribution
\begin{equation}
    \Pi_\beta(e_X,e_Z)=\pi_{\beta,X}(e_X)\pi_{\beta,Z}(e_Z),\qquad
    \pi_{\beta,X}(u)\propto e^{-\beta|\delta u|},\quad
    \pi_{\beta,Z}(v)\propto e^{-\beta|\partial v|}.
    \label{eq:davies-error-gibbs}
\end{equation}
Each factor is the Gibbs measure of Definition~\ref{def:Gibbs} for the corresponding CSS sector.
% This process retains the logical error as well as the syndrome; mixing only the syndrome would not imply loss of the stored information.

\subsection{Mixing}

Let $A$ be the register of $k$ logical qubits and $R$ an external reference register of $k$ qubits, unaffected by the noise.
Write $\rho_{AR}$ for their joint state and $\rho_R=\operatorname{tr}_A\rho_{AR}$ for its reference marginal.
Let $V$ encode $A$ into the physical code space, and define the equilibrium error channel
\begin{equation}
    \mathcal M_\infty(\rho)=\sum_e\Pi_\beta(e)W_eV\rho V^{\dagger}W_e^{\dagger}.
\end{equation}
For each valid syndrome, all errors producing it have the same Gibbs weight.
In the $X$ sector, a syndrome fiber is a coset of $\ker(\delta:Q\to Z)$; quotienting by $\operatorname{im}(\delta:X\to Q)$ gives all logical $X$ classes.
The dual statement holds for logical $Z$ classes, so the joint conditional error is uniform over all logical Paulis.
This logical Pauli average completely depolarizes the encoded state.
Consequently, with $\rho_\beta \propto e^{-\beta H}$,
\begin{equation}
    \mathcal M_\infty(\rho)=\rho_\beta\operatorname{tr}\rho,
    \qquad
    (\mathcal M_\infty\otimes\mathrm{id}_R)(\rho_{AR})
    =\rho_\beta\otimes\rho_R.
    \label{eq:davies-logical-erasure}
\end{equation}
Thus equilibrium erases logical information even when the reference is retained.

\begin{lemma}[Memory is bounded by error mixing]
    \label{lem:davies-memory-mixing}
    Let $F_{\rm opt}(t)$ denote the maximum entanglement fidelity for storing the $k$ logical qubits, optimized over all final recovery channels.
    With the total variation convention of Definition~\ref{def:mixing},
    \begin{equation}
        F_{\rm opt}(t)\leq 4^{-k}
        +\frac12\|p_t(0,\cdot)-\Pi_\beta\|_{\rm TV}.
        \label{eq:davies-fidelity-bound}
    \end{equation}
    In particular, for $k\geq1$, the passive memory time at fidelity threshold $3/4$ satisfies
    \begin{equation}
        t_{\rm mem}^{\rm Dav}\leq t_{\rm mix}^{\rm Dav}(1/4).
        \label{eq:davies-memory-bound}
    \end{equation}
\end{lemma}
\begin{proof}
    Equations~\eqref{eq:davies-pauli-process} and~\eqref{eq:davies-logical-erasure}, followed by the triangle inequality, give
    \begin{equation}
        \|[(\mathcal T_t\circ\mathcal V-\mathcal M_\infty)
        \otimes\mathrm{id}_R](\rho_{AR})\|_1
        \leq\sum_e|p_t(0,e)-\Pi_\beta(e)|,
        \qquad \mathcal V(\rho)=V\rho V^{\dagger}.
    \end{equation}
    Trace norm contracts under any recovery channel.
    For a maximally entangled logical-reference input, the equilibrium output after recovery is $\tau_A\otimes I_R/2^k$, whose overlap with that input is $4^{-k}$.
    The change in this overlap is at most half the displayed trace norm, proving Eq.~\eqref{eq:davies-fidelity-bound} uniformly over recovery channels.
    Once the error process has mixed to accuracy $1/4$, this fidelity is at most $1/4+1/8<3/4$ and remains so thereafter.
\end{proof}

\subsection{Heat Bath Relation}

The Gibbs-reversible heat-bath rate for a single-qubit $X$ or $Z$ update is
\begin{equation}
    q_{\rm HB}(e,e+a)=\frac{1}{1+e^{\beta\Delta}},
    \qquad \Delta=E(e+a)-E(e).
    \label{eq:davies-heat-bath-rate}
\end{equation}
Assume the physical check degree is bounded and the bath rates for these updates obey
\begin{equation}
    0<r_-(\beta)\leq r_a(\Delta)\leq r_+(\beta)<\infty
    \label{eq:davies-rate-assumption}
\end{equation}
for every allowed frequency, uniformly in $N$ and the qubit index.
This includes zero-frequency transitions.
Since $|\Delta|\leq J$ for a constant physical check degree $J$, the rate ratios are bounded independently of $N$:
\begin{equation}
    c_\beta q_{\rm HB}(e,e+a)\leq q_{\rm Dav}(e,e+a)
    \leq C_\beta q_{\rm HB}(e,e+a),
    \qquad
    c_\beta=\inf_{a,\Delta}r_a(\Delta)(1+e^{\beta\Delta})>0.
    \label{eq:davies-rate-comparison}
\end{equation}
Both processes have stationary law $\Pi_\beta$.
Their Dirichlet forms therefore satisfy $\mathcal E_{\rm Dav}(f)\geq c_\beta\mathcal E_{\rm HB}(f)$, and the variational characterization of the gap gives
\begin{equation}
    \lambda_{\rm Dav}\geq c_\beta\lambda_{\rm HB}.
    \label{eq:davies-gap-comparison}
\end{equation}
Here $\lambda_{\rm Dav}$ is the gap of the classical error process in Eq.~\eqref{eq:davies-pauli-process}.
Additional $Y$ updates contribute nonnegative Dirichlet energy and preserve this lower bound.
This is the reversible-process comparison underlying the use of heat-bath estimates; related comparisons for quantum Gibbs samplers appear in Ref.~\cite{temme2015fast}.

By Eq.~\eqref{eq:davies-css-energy}, the joint heat-bath generator is the sum of the two sector generators for $E_X(u)=|\delta u|$ and $E_Z(v)=|\partial v|$.
Hence
\begin{equation}
    \lambda_{\rm HB}=\min\{\lambda_{{\rm HB},X},\lambda_{{\rm HB},Z}\}.
\end{equation}
Applying Theorem~\ref{thm:layer-code-gap} to both CSS sectors gives $\lambda_{\rm HB}=\Omega_\beta(1)$ for the Layer Codes considered here.
Since $m=O(N)$ and $\min\Pi_\beta\geq4^{-N}e^{-\beta m}$, Lemma~\ref{lem:mixing}, together with Eq.~\eqref{eq:davies-gap-comparison} and Lemma~\ref{lem:davies-memory-mixing}, gives
\begin{equation}
    t_{\rm mem}^{\rm Dav}
    \leq t_{\rm mix}^{\rm Dav}(1/4)
    \leq \frac{O_\beta(N)}{\lambda_{\rm HB}}
    =O_\beta(N).
    \label{eq:davies-final-memory}
\end{equation}
The same conclusion holds for the dense-input 3D construction under the stated bath assumptions.
For heat-bath rates with only $X/Z$ couplings, the classical error processes coincide, giving directly $t_{\rm mem}^{\rm Dav}\leq t_{\rm mix}^{\rm HB}(1/4)$.

\section{Improved Overhead}
\label{sec:finite-size}

Table~\ref{tab:intro-finite-size} combines a sparse geometric replacement with instance-dependent optimization. The former gives a guaranteed polynomial dependence on $\fw,\fd,D$ in the embedding overhead; the latter reduces the actual qubit counts for the displayed inputs. Here we sketch the distinction, with $\fD=D-2$.

\subsection{Asymptotic Savings}

The Cartesian closure in Section~\ref{sec:construct} includes all mixtures of terminal coordinates. A check of weight at most $\fw$ can therefore generate $\fw^{\fD}$ coarse vertices, giving constants exponential in dimension in the grid-size bound. This closure makes the tensor-product homology and cleaning arguments transparent, but is unnecessary for the geometric embedding.

The sparse replacement is motivated by the homotopy in Lemma~\ref{lem:coarse-SDR}: its vertex images are root paths $\phi u=P(r,u)$, and its edge images are rectangular fillings $\phi e=R(r,e)$. Instead of retaining the full Cartesian closure, retain the pieces needed by this homotopy. Fix a coordinate order and a root terminal for each check $s$. Retain the coordinate-order paths between every ordered pair of its terminals, and fill these routes by sweeping coordinates to the root in reverse order. A route segment in direction $j$ contributes at most one rectangle for each direction $k>j$; later coordinates are fixed to the root values. Include the rectangle boundaries and root paths in the curtain graph. The resulting base is preserved by the successive coordinate collapses and hence contracts to the root. Using every ordered pair ensures that a route chosen between two common terminals of an $X$ and a $Z$ check is present in both layers, independently of their roots. Thus shared defect routes are retained, whereas a root tree alone would not ensure this compatibility.

This construction uses at most
\begin{equation}
    F=\fw^2\binom{\fD}{2}
    \quad\text{rectangles},\qquad
    R=4\fw^2(\fD+1)^2
    \quad\text{supporting curtain lines}
\end{equation}
per check. These count geometric pieces before subdivision into unit cells. To obtain polynomial overhead, one must also bound the congestion of these sparse pieces directly, rather than reuse the full-hull bound.

Each supporting line has pinned coordinates supplied by at most three terminals: the route endpoints and the root. There are at most $R\fd$ such occurrences involving any given qubit. Partition the occurrences into at most $K=3R\fd+1$ classes with disjoint supplying-qubit sets. Under a uniformly random bijection to $[L]^{\fD}$, for $t$ specified occurrences in one class and a fixed line, their probability of all selecting that line is at most $8^tL^{-(\fD-1)t}$ when $3t\le n/2$. A union bound over occurrences, classes, and lines gives simultaneous congestion
\begin{equation}
    B=O\!\left(K\bigl[\fD+\log(2K\fD)\bigr]L\right)
\end{equation}
with constant success probability. In the complementary small-volume regime, the total number of occurrences gives the same bound. The placement can therefore be found by sampling and checking the line loads.

Greedy line coloring needs at most $1+RB$ colors. Within a line-color class, at most $2L$ checks can use a fixed supporting plane: each supplies a boundary line in that plane, and these lines are distinct. Plane coloring therefore needs at most $1+2FL$ colors. Consequently the transverse grid size and total qubit count satisfy
\begin{equation}
    L_{\cS}\le\poly(\fw,\fd,D)L,
    \qquad
    N\le\poly(\fw,\fd,D)n^{D/(D-2)}.
\end{equation}
This is a uniform improvement in the parameter dependence of the geometric bound, not a strict reduction for every instance. The exponent of $n$ is unchanged.

\subsection{Finite-instance Savings}

For Table~\ref{tab:intro-finite-size}, the sparse geometry is further optimized in three ways. First, a rectangular base box with $\prod_j L_j\ge n$ reduces padding compared with a rounded cube. Second, structured placements adapted to the quantum Tanner input, followed by local search, shorten routes and reduce line conflicts. Third, several greedy orders and stronger graph-coloring heuristics, including joint placement--coloring search, reduce the transverse lengths. The smallest incident qubit index specifies each check's root. These searches retain the best valid candidate, including the lexicographic cubic baseline: non-increase relative to that baseline is guaranteed, but the amount of improvement and the values below $10$ are finite-instance observations, not uniform bounds or certificates of global optimality.

The two check sectors are colored separately. If $\chi_X,\chi_Z$ are their line-color counts and $\zeta_X,\zeta_Z$ their plane-color counts, set
\begin{equation}
    L_X=\max\{\max_j L_j,\chi_X,\zeta_Z\},\qquad
    L_Z=\max\{\max_j L_j,\chi_Z,\zeta_X\}.
\end{equation}
Using these separate lengths cannot increase the count relative to using their maximum in both directions for the same placement and colorings. For a check $s$, let $v_s,e_s$ count curtain-graph vertices and edges, and let $b_s$ count base edges, including curtain-graph edges. Its degree-one cell count at transverse length $T$ is $E_s(T)=Te_s+(T-1)v_s+b_s-e_s$. The exact total used in the 4--6D columns is
\begin{equation}
    N=\sum_x E_x(L_Z)+\sum_z E_z(L_X)
      +n\bigl[L_XL_Z+(L_X-1)(L_Z-1)\bigr].
\end{equation}
Overlapping pieces within each layer are counted only once. Stored placements and colorings are checked against the line and plane conflicts, and the layers are independently rebuilt to recount their cells. The table reports these counts divided by $n^{D/(D-2)}$; its 3D column uses the original Layer Code construction.

The sparse coordinate contraction supplies the local homology needed for layer assembly. The fast-cleaning and thermal estimates for the full extended skeleton require additional arguments for this variant: swept rectangles and their intersections can be short, so the long-line estimates used in the cleaning proof do not transfer directly. Table~\ref{tab:intro-finite-size} concerns geometric size, rather than a numerical verification of those estimates.

\bibliography{refs.bib}

@article{yuan2026unified,
	title        = {{Unified framework for quantum code embedding}},
	author       = {Yuan, Andrew C.},
	year         = 2026,
	month        = {Feb},
	journal      = {Phys. Rev. A},
	publisher    = {American Physical Society},
	volume       = 113,
	pages        = {022438},
	doi          = {10.1103/gtlz-3q9d},
	url          = {https://link.aps.org/doi/10.1103/gtlz-3q9d},
	issue        = 2,
	numpages     = 23
}

@article{yuan2026quantum,
  title={Quantum Weight Reduction with Layer Codes},
  author={Yuan, Andrew C and Baspin, Nou{\'e}dyn and Williamson, Dominic J},
  journal={arXiv preprint arXiv:2603.04883},
  year={2026}
}

@article{williamson2023layer,
	author = {Williamson, Dominic J. and Baspin, Nou{\'e}dyn},
	date = {2024/11/04},
	doi = {10.1038/s41467-024-53881-3},
	id = {Williamson2024},
	isbn = {2041-1723},
	journal = {Nature Communications},
	number = {1},
	pages = {9528},
	title = {Layer codes},
	url = {https://doi.org/10.1038/s41467-024-53881-3},
	volume = {15},
	year = {2024}
}

@article{yuan20264d,
  title={4D and 5D Layer Codes through Color Routing},
  author={Yuan, Andrew C and Baspin, Nou{\'e}dyn},
  journal={arXiv preprint arXiv:2605.18961},
  year={2026}
}

@article{portnoy2023local,
  title={Local quantum codes from subdivided manifolds},
  author={Portnoy, Elia},
  journal={arXiv preprint arXiv:2303.06755},
  year={2023},
  url={https://arxiv.org/abs/2303.06755}
}

@article{li2026almost,
  title={Almost optimal geometrically local quantum LDPC codes in any dimension},
  author={Li, Xingjian and Lin, Ting-Chun and Wills, Adam and Hsieh, Min-Hsiu},
  journal={Nature Communications},
  year={2026},
  publisher={Nature Publishing Group UK London},
  url={https://doi.org/10.1038/s41467-026-69031-w}
}

@article{lin2023geometrically,
  title={Geometrically local quantum and classical codes from subdivision},
  author={Lin, Ting-Chun and Wills, Adam and Hsieh, Min-Hsiu},
  journal={arXiv preprint arXiv:2309.16104},
  year={2023},
  url={https://arxiv.org/abs/2309.16104}
}

@article{balasubramanian2026passive,
  title={A passive self-correcting quantum memory in three dimensions},
  author={Balasubramanian, Shankar and Davydova, Margarita and Lin, Ting-Chun},
  journal={arXiv preprint arXiv:2605.10943},
  year={2026}
}

@article{bravyi2010tradeoffs,
   title={Tradeoffs for Reliable Quantum Information Storage in 2D Systems},
   volume={104},
   ISSN={1079-7114},
   url={http://dx.doi.org/10.1103/PhysRevLett.104.050503},
   DOI={10.1103/physrevlett.104.050503},
   number={5},
   journal={Physical Review Letters},
   publisher={American Physical Society (APS)},
   author={Bravyi, Sergey and Poulin, David and Terhal, Barbara},
   year={2010},
   month=feb
}

@article{bravyi2009nogo,
   title={A no-go theorem for a two-dimensional self-correcting quantum memory based on stabilizer codes},
   volume={11},
   ISSN={1367-2630},
   url={http://dx.doi.org/10.1088/1367-2630/11/4/043029},
   DOI={10.1088/1367-2630/11/4/043029},
   number={4},
   journal={New Journal of Physics},
   publisher={IOP Publishing},
   author={Bravyi, Sergey and Terhal, Barbara},
   year={2009},
   month=apr, pages={043029} 
}

@inproceedings{panteleev2022asymptotically,
author = {Panteleev, Pavel and Kalachev, Gleb},
title = {Asymptotically good Quantum and locally testable classical LDPC codes},
year = {2022},
isbn = {9781450392648},
publisher = {Association for Computing Machinery},
address = {New York, NY, USA},
url = {https://doi.org/10.1145/3519935.3520017},
doi = {10.1145/3519935.3520017},
booktitle = {Proceedings of the 54th Annual ACM SIGACT Symposium on Theory of Computing},
pages = {375–388},
numpages = {14},
location = {Rome, Italy},
series = {STOC 2022}
}

@inproceedings{leverrier2022quantum,
author = { Leverrier, Anthony and Zemor, Gilles },
booktitle = { 2022 IEEE 63rd Annual Symposium on Foundations of Computer Science (FOCS) },
title = {{ Quantum Tanner codes }},
year = {2022},
volume = {},
ISSN = {},
pages = {872-883},
doi = {10.1109/FOCS54457.2022.00117},
url = {https://doi.ieeecomputersociety.org/10.1109/FOCS54457.2022.00117},
publisher = {IEEE Computer Society},
address = {Los Alamitos, CA, USA},
month =Nov}

@inproceedings{dinur2023good,
author = {Dinur, Irit and Hsieh, Min-Hsiu and Lin, Ting-Chun and Vidick, Thomas},
title = {Good Quantum LDPC Codes with Linear Time Decoders},
year = {2023},
isbn = {9781450399135},
publisher = {Association for Computing Machinery},
address = {New York, NY, USA},
url = {https://doi.org/10.1145/3564246.3585101},
doi = {10.1145/3564246.3585101},
booktitle = {Proceedings of the 55th Annual ACM Symposium on Theory of Computing},
pages = {905–918},
numpages = {14},
location = {Orlando, FL, USA},
series = {STOC 2023}
}

@article{baspin2025free,
  title={The Free Energy Barrier: An Eyring-Polanyi bound for stabilizer Hamiltonians, with applications to quantum error correction},
  author={Baspin, Nou{\'e}dyn},
  journal={arXiv preprint arXiv:2509.17356},
  year={2025}
}

@article{gu2026layer,
  title={Layer codes as partially self-correcting quantum memories},
  author={Gu, Shouzhen and Caha, Libor and Choe, Shin Ho and He, Zhiyang and Kubica, Aleksander and Tang, Eugene},
  journal={Physical Review Letters},
  volume={136},
  number={21},
  pages={210601},
  year={2026},
  publisher={APS}
}

@article{williamson2025partial,
  title={Partial Self-Correction in Layer Codes},
  author={Williamson, Dominic J},
  journal={arXiv preprint arXiv:2510.09218},
  year={2025}
}

@article{bravyi2013quantum,
  title={Quantum self-correction in the 3d cubic code model},
  author={Bravyi, Sergey and Haah, Jeongwan},
  journal={Physical review letters},
  volume={111},
  number={20},
  pages={200501},
  year={2013},
  publisher={APS}
}

@article{gu2024single,
  author = {Gu, Shouzhen and Tang, Eugene and Caha, Libor and Choe, Shin Ho and He, Zhiyang and Kubica, Aleksander},
  title = {Single-shot decoding of good quantum {LDPC} codes},
  journal = {Communications in Mathematical Physics},
  volume = {405},
  pages = {85},
  year = {2024},
  doi = {10.1007/s00220-024-04951-6},
  url = {https://arxiv.org/abs/2306.12470}
}

@article{alicki2010thermal,
  author = {Alicki, Robert and Horodecki, Michal and Horodecki, Pawel and Horodecki, Ryszard},
  title = {On Thermal Stability of Topological Qubit in {Kitaev}'s {4D} Model},
  journal = {Open Systems \& Information Dynamics},
  number = {01},
  publisher = {World Scientific},
  volume = {17},
  pages = {1--20},
  year = {2010},
  url = {https://arxiv.org/abs/0811.0033}
}

@article{yuan2026one,
  title={One-Shot any Code},
  author={Yuan, Andrew C},
  journal={arXiv preprint arXiv:2610.02137},
  year={2026}
}

@article{eggerickx2025almost,
  title={Almost linear decoder for optimal geometrically local quantum codes},
  author={Eggerickx, Quinten and Wills, Adam and Lin, Ting-Chun and De Greve, Kristiaan and Hsieh, Min-Hsiu},
  journal={Physical Review Research},
  volume={7},
  number={2},
  pages={023300},
  year={2025},
  publisher={APS}
}

@article{gustedt1998efficient,
  title={Efficient union-find for planar graphs and other sparse graph classes},
  author={Gustedt, Jens},
  journal={Theoretical computer science},
  volume={203},
  number={1},
  pages={123--141},
  year={1998},
  publisher={Elsevier}
}

@article{temme2017thermalization,
  title={Thermalization time bounds for Pauli stabilizer Hamiltonians},
  author={Temme, Kristan},
  journal={Communications in Mathematical Physics},
  volume={350},
  number={2},
  pages={603--637},
  year={2017},
  publisher={Springer}
}

@article{davies1974markovian,
  title={Markovian master equations},
  author={Davies, E Brian},
  journal={Communications in mathematical Physics},
  volume={39},
  number={2},
  pages={91--110},
  year={1974},
  publisher={Springer}
}

@article{wilmer2009markov,
  title={Markov chains and mixing times},
  author={Wilmer, Elizabeth L and Levin, David A and Peres, Yuval},
  journal={American Mathematical Soc., Providence},
  volume={107},
  year={2009}
}

@article{temme2015fast,
  title={How fast do stabilizer Hamiltonians thermalize?},
  author={Temme, Kristan and Kastoryano, Michael J},
  journal={arXiv preprint arXiv:1505.07811},
  year={2015}
}

@article{goemans1995general,
  author = {Goemans, Michel X. and Williamson, David P.},
  title = {A General Approximation Technique for Constrained Forest Problems},
  journal = {SIAM Journal on Computing},
  volume = {24},
  number = {2},
  pages = {296--317},
  year = {1995},
  doi = {10.1137/S0097539793242618}
}

@misc{yuan2026almostSC,
  author={Yuan, Andrew C.},
  title={Almost optimal self-correcting quantum memories in all dimensions},
  note={Companion manuscript},
  year={2026}
}

\end{document}